\documentclass[reqno]{amsart}
\usepackage[margin=1.2in]{geometry}
\usepackage{amssymb,url,color, booktabs,nccmath}
\usepackage{mathrsfs}
\usepackage{enumitem}
\usepackage{graphicx}

\usepackage{color}
\definecolor{linkgreen}{rgb}{0,0.42,0.22}
\usepackage[colorlinks=true]{hyperref}
\hypersetup{
	linkcolor=linkgreen,     
	citecolor=red,        
	filecolor=blue,      
	urlcolor=cyan
}

\numberwithin{equation}{section}
\def\theequation{\arabic{section}.\arabic{equation}}

\newtheorem{theorem}{Theorem}[section]
\newtheorem{lemma}[theorem]{Lemma}

\newtheorem{remark}[theorem]{Remark}

\newtheorem{proposition}[theorem]{Proposition}

\newtheorem{corollary}[theorem]{Corollary}
\newtheorem{assumption}{Assumption}[section]

\newenvironment{nouppercase}{%
\renewcommand{\uppercasenonmath}[1]{}}{}

\usepackage{etoolbox}
\makeatletter
\patchcmd{\@setauthors}{\MakeUppercase{\authors}}{\authors}{}{\errmessage{patch failed: authors}}
\patchcmd{\@setaddresses}{\scshape}{\normalfont}{}{\errmessage{patch failed: addresses}}
\def\section{\@startsection{section}{1}%
  \z@{.7\linespacing\@plus\linespacing}{.5\linespacing}%
  {\normalfont\bfseries\centering}}

\makeatother

\def\geq{\geqslant}
\def\ge{\geqslant}
\def\leq{\leqslant}
\def\le{\leqslant}
\def\dd{\mathrm{d}}
\def\rm{\mathrm}
\DeclareMathOperator{\Ent}{Ent\,}

\allowdisplaybreaks

\begin{document}	\title[Entropic Multivariate Stable CLT]{\Large Entropy Bounds for the Multivariate Stable Central Limit Theorem}
	
\author[P.~Chen]{Peng Chen}
\address[P.~Chen]{School of Mathematics, Nanjing University of Aeronautics and
Astronautics, Nanjing, 211106, China}
\email{chenpengmath@nuaa.edu.cn}

\author[Z.-Q.~Chen]{Zhen-Qing Chen}
\address[Z.-Q.~Chen]{Department of Mathematics, University of Washington, Seattle, WA 98195, USA}
\email{zqchen@uw.edu}

\author[L.~Wang]{Lin Wang}
\address[L.~Wang]{Department of Statistics and Data Science, Southern University of Science and Technology, Shenzhen, 518055, China}
\email{wanglin2021@amss.ac.cn}

\author[L.~Xu]{Lihu Xu}
\address[L.~Xu]{1. Department of Mathematics, Faculty of Science and Technology, University of Macau, Macau S.A.R., China. 2. Zhuhai UM Science \& Technology Research Institute, Zhuhai, China}
\email{lihuxu@um.edu.mo}

\begin{abstract}
This paper establishes explicit entropy bounds for the multivariate $\alpha$-stable central limit theorem with $\alpha\in(1,2)$. We consider normalized sums of independent and identically distributed random vectors that lie in the intersection of the domain of strong normal attraction of a multivariate $\alpha$-stable law and the domain of the $\alpha$-fractional relative Fisher information, and whose normalized law is at finite Wasserstein-2 distance from the limit. We derive a convergence rate of order $n^{-\frac{(2-\alpha)(\alpha+1)}{\alpha(\alpha+2)}}$ in relative entropy. The proof decomposes the relative entropy at a finite time along the stable Ornstein--Uhlenbeck semigroup. An entropy--cost inequality and a coupling estimate control the entropy after smoothing. Multivariate $\alpha$-fractional Fisher information estimates control the entropy dissipated before that time.  The earlier results of Toscani, which rely directly on Fisher information-type distances, concern symmetric stable laws in dimension one. Our result holds in every dimension $d\ge1$ and for symmetric and non-symmetric stable laws alike. In dimension one and for symmetric laws, under an additional Wasserstein-2 condition, it improves the exponent of the rate from $\frac{2-\alpha}{2\alpha}$, obtained by Toscani (J. Stat. Phys. 165 (2016), 371--389), to $\frac{(2-\alpha)(\alpha+1)}{\alpha(\alpha+2)}$. This additional Wasserstein-2 condition is satisfied by the example in the aforementioned paper.


\end{abstract}

\date{\today}

\begin{nouppercase}
\maketitle
\end{nouppercase}
\markboth{P.~Chen, Z.-Q.~Chen, L.~Wang, and L.~Xu}{Entropic Multivariate Stable CLT}
	
\setcounter{tocdepth}{2}
	
\tableofcontents
	
\section{Introduction}\label{Sec-intro}

Information-theoretic treatments of the central limit theorem (CLT) go back at least to Linnik \cite{Lin59}, who gave an entropy-based proof of the CLT under Lindeberg's condition and, in doing so, drew attention to the connections among Shannon entropy, Fisher information, and Gaussian approximation. The subject took a major step forward with Barron \cite{Bar86}, who established the entropic CLT for normalized sums of independent and identically distributed (i.i.d.) variables with finite variance, under the sole additional assumption that the relative entropy be finite for some convolution power. Barron showed that the relative entropy to the Gaussian vanishes along the normalized sums; since relative-entropy convergence is stronger than convergence in total variation \cite{Csi67,Kul67}, this result refines the classical CLT and, at the same time, launched what has since become a systematic study of entropic normal approximation.

Barron\textquoteright s theorem raises the problem of determining the rate of entropic convergence. Artstein et al.~\cite{ABBN04} and Johnson and Barron~\cite{JB04} addressed it by means of de Bruijn-type identities and Fisher-information inequalities, obtaining an $O(n^{-1})$ rate under Poincar\'e or spectral-gap assumptions. More recently, \cite{DWX26} extended the Johnson--Barron projection method to the high-dimensional setting, combined it with an Ornstein--Uhlenbeck entropy decomposition, and obtained dimension-explicit bounds that yield an $O(n^{-1})$ rate for each fixed dimension under a Poincar\'e inequality assumption. These information-theoretic methods are effective, but they rely on functional inequalities that the summands need not satisfy. A complementary perspective comes from Edgeworth-type expansions, which, assuming suitable finite moments, give an explicit asymptotic development of the relative entropy in powers of $n^{-1}$, with cumulants of the summands entering as coefficients \cite{BCG13-2}. Edgeworth expansions do not require a Poincar\'e inequality, but higher-order expansions require higher moments and rest on delicate local limit and moderate-deviation estimates.

The situation is substantially different in the heavy-tailed regime. Let $\alpha\in(1,2)$ and let $Z$ be a strictly $\alpha$-stable random vector in $\mathbb{R}^d$ (see \eqref{destable} below for the precise definition). The stable CLT describes the convergence of normalized sums to $Z$, but the limiting law has infinite variance and the classical Fisher information does not capture the stable scaling. Regarding quantitative rates, results have been obtained under several probability metrics for the stable CLT, including the Kolmogorov distance, the Wasserstein-1 distance, and the total variation distance. We refer to \cite{AH19,CNXL24,Hal81,LXY25} and the references therein for further details. In contrast, information-theoretic rates for stable convergence are less developed. For the case $\alpha\in(1,2)$, several studies have addressed the one-dimensional stable CLT using Fisher information and relative entropy \cite{BCG13,BCG14-2,Tos16-1,Tos16-2}. Notably, Toscani \cite{Tos16-1, Tos16-2} introduced the concept of $\alpha$-fractional relative Fisher information, obtaining an explicit convergence rate of order $n^{-(2-\alpha)/(2\alpha)}$ for the relative entropy  {in dimension one and for symmetric stable limit laws}.

The $\alpha$-fractional Fisher information framework of \cite{Tos16-1,Tos16-2} is a powerful information-theoretic tool for studying convergence to stable laws. This fractional variant of the classical relative Fisher information is defined via Riesz potentials and fractional derivatives. It satisfies a Stam-type inequality and decays along normalized sums at a rate determined by the stability index $\alpha$. Moreover, Toscani \cite{Tos16-2} established a logarithmic Sobolev-type inequality involving both classical and $\alpha$-fractional Fisher information, which provides a bridge between $\alpha$-fractional Fisher information decay and entropy convergence.

Despite these advances, the information-theoretic theory of the stable CLT remains considerably less developed than its Gaussian counterpart. In particular, quantitative convergence in relative entropy toward multivariate $\alpha$-stable laws has not yet been systematically understood, and the dependence of convergence rates on the stability index $\alpha$ and the spectral measure $\nu$ remains largely unexplored.
In dimension one  {and for symmetric stable laws}, explicit entropy convergence rates have been obtained under suitable assumptions \cite{Tos16-2}, while recent results have established optimal rates of convergence in total variation \cite{LXY25}. These developments raise the natural question of whether sharper entropic estimates can be established. Although the classical Csisz\'ar--Kullback--Pinsker inequality \cite{Csi67,Kul67} provides a general mechanism for transferring relative-entropy bounds to total-variation bounds, it typically entails a loss in the convergence rate and does not yield a converse estimate without additional assumptions. Obtaining sharper relative-entropy bounds therefore calls for a finer analysis that exploits the specific structure of stable laws.

In this paper, we obtain quantitative convergence rates in relative entropy for the multivariate $\alpha$-stable CLT with $\alpha\in(1,2)$.

Recall that for two Borel probability measures $\mu_1$ and $\mu_2$ on $\mathbb{R}^d$, the \emph{relative entropy} (or Kullback--Leibler divergence) of $\mu_1$ with respect to $\mu_2$ is defined by
\begin{align*}
\Ent(\mu_1 \mid \mu_2) = \int_{\mathbb{R}^d} \log \frac{\mathrm{d}\mu_1}{\mathrm{d}\mu_2} \, \mathrm{d}\mu_1
\end{align*}
 {if $\mu_1$ is absolutely continuous with respect to $\mu_2$, with Radon--Nikodym derivative $\frac{\mathrm{d}\mu_1}{\mathrm{d}\mu_2}$. Otherwise, we set $\Ent(\mu_1 \mid \mu_2) = \infty$. The relative entropy takes values in $[0,\infty]$.} For random vectors $\xi_1$ and $\xi_2$ with laws $\mu_1$ and $\mu_2$, we write $\Ent(\xi_1 \mid \xi_2) := \Ent(\mu_1 \mid \mu_2)$.  {Here and throughout, the symbol $:=$ means that the left-hand side is defined by the right-hand side.} In particular, if $\xi_1$ and $\xi_2$ admit densities $p_1$ and $p_2$ with respect to the Lebesgue measure, then
\begin{align*}
\Ent(\xi_1 \mid \xi_2) = \int_{\mathbb{R}^d} p_1(x) \log \frac{p_1(x)}{p_2(x)} \, \mathrm{d}x.
\end{align*}

 {Let $|\cdot|$ and $\langle\cdot,\cdot\rangle$ denote the Euclidean norm and inner product on $\mathbb{R}^d$.} Let \(\nu\) be a finite  {nonzero} Borel measure on the unit sphere
\(\mathbb{S}^{d-1}:=\{\theta\in\mathbb{R}^d:|\theta|=1\}\). The $d$-dimensional \emph{strictly $\alpha$-stable distribution} with \emph{spectral measure} $\nu$, denoted by $S_\alpha(\nu)$, is  {the probability measure $\mu$ on $\mathbb{R}^d$ with characteristic function}
\begin{align}\label{destable}
 {\int_{\mathbb{R}^d}e^{\rm{i}\langle\lambda,x\rangle}\,\mu(\mathrm{d}x)} = \exp\left( - \int_{\mathbb{S}^{d-1}}  \psi_{\alpha}(\langle\lambda,\theta\rangle)\,\nu(\mathrm{d}\theta) \right), \quad \lambda \in \mathbb{R}^d,
\end{align}
where, for $b \in \mathbb{R}$,
\begin{align*}
\psi_{\alpha}(b):=|b|^{\alpha}\left(1-\rm{i}\,\mathrm{sgn}(b)\tan\frac{\pi\alpha}{2}\right)
\end{align*}
 {and $\mathrm{sgn}(b)\in\{-1,0,1\}$ is the sign of $b$.} The distribution $S_\alpha(\nu)$ is said to be \emph{rotationally invariant} if $\nu$ is a constant multiple of the surface measure on $\mathbb{S}^{d-1}$. In this case, the right-hand side of \eqref{destable} reduces to $e^{-c|\lambda|^\alpha}$ for some constant $c > 0$.

Let $\{X_i\}_{i\ge 1}$ be a sequence of i.i.d.\ heavy-tailed random vectors in $\mathbb{R}^d$ satisfying the assumptions specified in Section \ref{AM}. Consider the normalized sum
\begin{equation*}
S_n := \frac{1}{\sigma n^{1/\alpha}} \sum_{i=1}^n (X_i - \mathbb{E}[X_i]),
\end{equation*}
where the normalizing constant $\sigma$ is defined in  {\eqref{sigma-def}}. We show that the law of $S_n$ converges to $S_\alpha(\nu)$ in relative entropy, and we establish an explicit rate for this convergence.

Our proof uses a finite-time entropy decomposition along the stable Ornstein--Uhlenbeck semigroup as in \cite{DWX26}. However, both parts of the estimate require arguments adapted to stable laws. We control the relative entropy after smoothing by combining an entropy--cost inequality with an estimate in the Wasserstein-2 distance (see the definition in \eqref{Was} below). Although the normalized sums and the stable limit have infinite second moments, their Wasserstein-2 distance can be finite; we bound it by coupling the summands with independent copies of the limit (Lemma \ref{lem-W2-d} and Proposition \ref{main2}). To control the entropy dissipation term, we extend Toscani's  {one-dimensional} $\alpha$-fractional Fisher information approach \cite{Tos16-1,Tos16-2} by using a vector-valued fractional gradient of order $\alpha-1$ adapted to the spectral measure. The decay of the $\alpha$-fractional relative Fisher information and a uniform bound on the classical Fisher information then yield the dissipation estimate. Optimizing the time at which the decomposition is made gives the convergence rate.

Our contributions are as follows.
\begin{enumerate}[leftmargin=2.4em]
\item[(i)] \emph{New methodology.} We develop a proof strategy based on a finite-time entropy decomposition along the stable Ornstein--Uhlenbeck semigroup. It combines an entropy--cost inequality with a Wasserstein-2 coupling, and an entropy dissipation bound that involves both the classical and the $\alpha$-fractional Fisher information.
\item[(ii)]  {\emph{All dimensions and non-symmetric laws.} To the best of our knowledge, the previous entropic rates \cite{Tos16-2} were limited to dimension one and to symmetric stable laws. Our result holds in every dimension $d\ge1$, including $d=1$, and for spectral measures $\nu$ that need not be symmetric and satisfy suitable nondegeneracy and regularity assumptions.}
\item[(iii)]  {\emph{Improved convergence rate, also for $d=1$.} For $\alpha\in(1,2)$, we establish a convergence rate of order $n^{-\frac{2-\alpha}{\alpha} \frac{\alpha+1}{\alpha+2}}$ in every dimension. The rate in \cite{Tos16-2}, which concerns $d=1$ and symmetric stable laws, is $n^{-\frac{2-\alpha}{\alpha} \frac{1}{2}}$. Since $\frac{\alpha+1}{\alpha+2}>\frac12$, our rate is sharper in the one-dimensional symmetric case whenever the assumptions of both results are satisfied. A detailed comparison for $d=1$ is given in Remark \ref{rem-Toscani}.}
\end{enumerate}

The rest of the paper is organized as follows. Section \ref{AM} outlines the main assumptions and states the main results. Section \ref{Pre} proves the Wasserstein-2 bound, the entropy--cost inequality and the Fisher information estimates used in Section \ref{Pthm}, which contains the proofs of the main results. Section \ref{example} shows that the multivariate Linnik distribution satisfies the hypotheses of Theorem \ref{main}. Appendix \ref{AppA} contains the proof of Lemma \ref{lem-bdd-FI-d}, and Appendix \ref{AppB} that of Lemma \ref{Talag}.

\bigskip\noindent
{\bf Notation.}
 {We write $\mathbb{N}:=\{1,2,\ldots\}$ and $\mathbb{N}_0:=\mathbb{N}\cup\{0\}$. All measures on $\mathbb{R}^d$ are defined on the Borel $\sigma$-algebra $\mathscr{B}(\mathbb{R}^d)$, and $\dd x$ denotes the Lebesgue measure. A \emph{density} always means a probability density with respect to the Lebesgue measure. For a measure $\mu$ and a $\mu$-integrable function $h$, we write $\mu(h):=\int h\,\dd\mu$. The convolution of two integrable functions $f$ and $g$ is $f*g(x):=\int_{\mathbb{R}^d}f(x-y)g(y)\,\dd y$, and $f^{k\ast}$ denotes the $k$-fold convolution of $f$ with itself. The indicator function of a set $D$ is $\mathbf{1}_D$.}

For any $p \ge 1$, the \emph{Wasserstein-$p$ distance} between two probability measures $\mu_1$ and $\mu_2$ on $\mathbb{R}^d$ is defined by
\begin{align}\label{Was}
W_p(\mu_1, \mu_2) = \inf_{\pi \in \mathcal{C}(\mu_1, \mu_2)} \left( \int_{\mathbb{R}^d \times \mathbb{R}^d} |x - y|^p \, \pi(\mathrm{d}x, \mathrm{d}y) \right)^{1/p},
\end{align}
where $\mathcal{C}(\mu_1, \mu_2)$ denotes the set of all couplings of $\mu_1$ and $\mu_2$ {, that is, of all probability measures on $\mathbb{R}^d\times\mathbb{R}^d$ with marginals $\mu_1$ and $\mu_2$. The value $W_p(\mu_1,\mu_2)\in[0,\infty]$ may be finite even if neither $\mu_1$ nor $\mu_2$ has a finite $p$-th moment.}

Let $\mathscr{B}_b(\mathbb{R}^d)$ denote the set of all bounded measurable functions from $ \mathbb{R}^d $ to $\mathbb{R}$. 
For any $k\in\mathbb{N}$, let $C_{b}^{k}(\mathbb{R}^{d})$ be the space of functions $f:\mathbb{R}^{d}\to\mathbb{R}$ that are $k$ times continuously differentiable and such that all partial derivatives $\partial^\beta f$ with $|\beta|\leq k$ are bounded. For $1\le p<\infty$, let $L^p(\mathbb R^d)$ denote the space of measurable functions $f:\mathbb R^d\to\mathbb R$ such that
\[
\|f\|_{L^p}
:=
\left(\int_{\mathbb R^d}|f(x)|^p\,\dd x\right)^{1/p}
<\infty.
\]
For $k\in\mathbb{N}_0$, the Sobolev space $W^{k,p}(\mathbb R^d)$ is defined by
\[
W^{k,p}(\mathbb R^d)
:=
\left\{
f\in L^p(\mathbb R^d):
\sum_{|\beta|\le k}
\int_{\mathbb R^d}|\partial^\beta f(x)|^p\,\dd x
<\infty
\right\}.
\]
Here $\beta=(\beta_1,\ldots,\beta_d)\in\mathbb{N}_0^d$ is a multi-index, $|\beta|:=\beta_1+\cdots+\beta_d$, and
\[
\partial^\beta
:=
\frac{\partial^{|\beta|}}
{\partial x_1^{\beta_1}\cdots\partial x_d^{\beta_d}}
\]
 {is understood in the weak sense. We also write $\beta!:=\beta_1!\cdots\beta_d!$ and $x^\beta:=x_1^{\beta_1}\cdots x_d^{\beta_d}$. For multi-indices $\beta$ and $\beta'$, the relation $\beta'\le\beta$ means that $\beta'_i\le\beta_i$ for $i=1,\ldots,d$, and $\binom{\beta}{\beta'}:=\prod_{i=1}^d\binom{\beta_i}{\beta'_i}$. We write $\nabla^2 f$ for the Hessian matrix of $f$ and $\|\cdot\|$ for the operator norm of a matrix.}

We denote the divergence of a vector field $\varphi$ by $\nabla\cdot \varphi$ and the gradient of a function $u$ by $\nabla u$. For $u\in L^1(\mathbb{R}^d)$, 
the \emph{total variation} of $u$ is defined by
\begin{equation*}
	\|u\|_{\rm{TV}}
	:= \sup\left\{
		\int_{\mathbb{R}^d} u(x)\, \nabla\cdot \varphi(x)\, \dd x
		:\ \varphi \in C_c^1(\mathbb{R}^d;\mathbb{R}^d),\,	\|\varphi\|_{L^\infty} \leq 1
	\right\}.
\end{equation*} Here, $C_c^1(\mathbb{R}^d;\mathbb{R}^d)$ denotes the set of continuously differentiable $\mathbb{R}^d$-valued functions with compact support, and $\|\varphi\|_{L^\infty}:=\sup_{x\in\mathbb{R}^d}|\varphi(x)|$. In particular, if $u$ admits an integrable weak gradient $\nabla u$, then $\|u\|_{\rm{TV}}=\int_{\mathbb{R}^d} |\nabla u(x)|\,\dd x$.

We denote by $\mathscr{B}(\mathbb{S}^{d-1})$ the Borel $\sigma$-algebra on $\mathbb{S}^{d-1}$ {, by $\dd\theta$ the surface measure on $\mathbb{S}^{d-1}$, and by $|\mathbb{S}^{d-1}|$ its total mass}.
Let $L^{2}(\mathbb{S}^{d-1})$ denote the space of all measurable functions on $\mathbb{S}^{d-1}$ that are square integrable with respect to $\mathrm{d}\theta$. For $k\in\mathbb{N}$, let $W^{k,2}(\mathbb{S}^{d-1})$ be the space of functions on $\mathbb{S}^{d-1}$ whose weak derivatives of order at most $k$ belong to $L^{2}(\mathbb{S}^{d-1})$.

 {All random elements are defined on a common probability space $(\Omega,\mathcal{F},\mathbb{P})$, and $\mathbb{E}$ denotes the expectation with respect to $\mathbb{P}$.} For a random vector $X$, we denote by $\mathcal{L}(X)$ its law, write $X\sim\mu$ if $\mathcal{L}(X)=\mu$, and write $X \stackrel{\mathrm{d}}{=} Y$ if $\mathcal{L}(X)=\mathcal{L}(Y)$.  {Weak convergence of probability measures means convergence of the integrals of all bounded continuous functions.} The letter $C$ denotes a positive constant independent of the sample size $n$, whose value may differ from line to line.  {Constants with a subscript, such as $C_\beta$, may depend on the subscript.}

\section{Mathematical framework and main results}\label{AM}

\subsection{Mathematical framework}
Fix $\alpha\in (1,2)$ and a finite nonzero Borel measure $\nu$ on $\mathbb{S}^{d-1}$, called the spectral measure. Let $X_{1},X_{2},\dots$ be i.i.d.\ random vectors in $\mathbb{R}^d$ belonging to the domain of strong normal attraction of the $\alpha$-stable law $S_{\alpha}(\nu)$ (see \textbf{Assumption} \ref{assump-DoA-d} below).
Define the normalized sums
\begin{align}\label{sum}
S_{n} := \frac{1}{\sigma n^{1/\alpha}}\sum_{i=1}^{n}\bigl(X_{i} - \mathbb{E}[X_{i}]\bigr),\qquad n\in\mathbb{N},
\end{align}
where $\sigma>0$ is the normalizing constant defined in  {\eqref{sigma-def}} below. Denote $\mu_n := \mathcal{L}(S_n)$. In particular, $S_1 = (X_1 - \mathbb{E}[X_1])/\sigma$.
Under \textbf{Assumption} \ref{assump-DoA-d} and {\bf Assumption} \ref{spec} below, \cite[Theorem 5]{CNXL24} shows that $\lim_{n\to\infty}\mu_n=S_\alpha(\nu)$ weakly.

Let $(Z_t)_{t \ge 0}$ be a $d$-dimensional $\alpha$-stable L\'evy process with characteristic function
\begin{align*}
\mathbb{E}\left[e^{\mathrm{i}\langle\lambda, Z_t\rangle}\right] = \exp\left(-t \int_{\mathbb{S}^{d-1}} \psi_\alpha(\langle\lambda, \theta\rangle) \, \nu(\mathrm{d}\theta)\right), \qquad \lambda \in \mathbb{R}^d,\ t\ge0.
\end{align*}
Then $Z_1 \sim S_\alpha(\nu)$ and $Z_t \stackrel{\mathrm{d}}{=} t^{1/\alpha} Z_1$ for all $t > 0$.  {Let $\Gamma$ denote the gamma function and set
\begin{equation}\label{d-alpha}
d_\alpha^{-1} := \int_0^\infty \frac{1 - \cos y}{y^{1+\alpha}} \, \mathrm{d}y = \frac{\Gamma(1-\alpha)}{\alpha} \cos\frac{\pi\alpha}{2}\in(0,\infty).
\end{equation}
A direct computation gives
\begin{equation}\label{eq-LK}
d_\alpha\int_0^\infty\frac{e^{\rm{i}br}-1-\rm{i}br}{r^{1+\alpha}}\,\dd r=-\psi_\alpha(b),\qquad b\in\mathbb{R}.
\end{equation}
Hence $(Z_t)_{t\ge0}$ is the L\'evy process without Gaussian part whose L\'evy measure is the image of $d_\alpha r^{-1-\alpha}\,\dd r\,\nu(\dd\theta)$ under the map $(r,\theta)\mapsto r\theta$.} By \cite[Theorem 3.3.3]{App09}, the infinitesimal generator of $(Z_t)_{t\ge0}$ is given by
\begin{equation}\label{fracop}
\mathcal{L}_{\alpha,\nu} f(x) = d_\alpha \int_{\mathbb{S}^{d-1}} \nu(\mathrm{d}\theta) \int_0^\infty \frac{f(x + r\theta) - f(x) -\langle \nabla f(x), r\theta \rangle}{r^{1+\alpha}} \, \mathrm{d}r, \quad f \in C_b^2(\mathbb{R}^d).
\end{equation}

Consider now the stochastic differential equation (SDE)
\begin{equation}\label{eq-OUSDE-alpha}
	\mathrm{d}Y_t^x = -\frac{1}{\alpha} Y_t^x \,\mathrm{d}t + \mathrm{d}Z_t, \qquad Y_0^x = x\in\mathbb{R}^d.
\end{equation}
 {(We write $Y$ for this process in order to avoid a conflict with the summands $X_i$.)} The solution to \eqref{eq-OUSDE-alpha} is the $\alpha$-stable Ornstein--Uhlenbeck process
\begin{equation}\label{eq-OU}
Y_t^x = x e^{-t/\alpha} + \int_0^t e^{-(t-s)/\alpha} \,\mathrm{d}Z_s \stackrel{\mathrm{d}}{=} x e^{-t/\alpha} + (1-e^{-t})^{1/\alpha} Z_1.
\end{equation}
Consequently, $S_\alpha(\nu)$ is the unique invariant probability measure of \eqref{eq-OUSDE-alpha}, and $\lim_{t\to\infty}\mathcal{L}(Y_t^x)= S_\alpha(\nu)$ weakly for every $x \in \mathbb{R}^d$.  {For a probability measure $\mu_0$ on $\mathbb{R}^d$, we write $Y_t^{\mu_0}$ for the solution of \eqref{eq-OUSDE-alpha} whose initial value has law $\mu_0$ and is independent of $(Z_t)_{t\ge0}$.}

 {Throughout the paper, $Z$ denotes a random vector with law $S_\alpha(\nu)$ that is independent of $(X_i)_{i\ge1}$.} For $t \ge 0$, define
\begin{equation}\label{eq-Snt}
S_n(t) := e^{-t/\alpha} S_n + (1-e^{-t})^{1/\alpha} Z.
\end{equation}
By \eqref{eq-OU}, $\mathcal{L}(S_n(t))=\mathcal{L}(Y_t^{\mu_n})$.
We use the decomposition
\begin{equation}\label{decomposition}
    \Ent(S_n \mid Z)=H_{n,1}(t)+H_{n,2}(t),\qquad t>0,
\end{equation}
where
\[
H_{n,1}(t):=\Ent(S_n(t) \mid Z),\qquad H_{n,2}(t):=\Ent(S_n\mid Z)-\Ent(S_n(t)\mid Z).
\]
 {Under the hypotheses of Theorem \ref{main}, $H_{n,1}(t)$ is finite for every $t>0$ (see \eqref{eq-decay-H1}), so that $H_{n,2}(t)$ is well defined with values in $(-\infty,\infty]$.} The entropy--cost inequality in Lemma \ref{Talag} controls $H_{n,1}(t)$ in terms of the Wasserstein-2 distance. The term $H_{n,2}(t)$ is the entropy dissipated on the time interval $(0,t]$; we bound it by the classical and the $\alpha$-fractional Fisher information. Both estimates are carried out in Section \ref{Pthm}. To prepare for the estimate of $H_{n,2}(t)$, we introduce some notation and operators.

The (fractional) Fokker--Planck equation associated with \eqref{eq-OUSDE-alpha} is
\begin{equation}\label{eq-FP}
	\frac{\partial f}{\partial t}=\mathcal{L}_{\alpha,\nu}^*f+\frac{1}{\alpha}\nabla\cdot(xf),
\end{equation}
where $\mathcal{L}_{\alpha,\nu}^*$ denotes the adjoint of $\mathcal{L}_{\alpha,\nu}$ in \eqref{fracop} with respect to the Lebesgue measure. For an integrable function $g$ on $\mathbb{R}^d$ with values in $\mathbb{R}$ or $\mathbb{R}^d$, we denote by $\widehat{g}$ its Fourier transform
\[
\widehat{g}(\lambda):=\int_{\mathbb{R}^d}e^{-\rm{i}\langle \lambda,x\rangle}g(x)\,\dd x,\qquad \lambda\in \mathbb{R}^d.
\]
 {Note the sign in the exponent: if $g$ is a density, then $\widehat g(\lambda)$ is the value of its characteristic function at $-\lambda$. By \eqref{eq-LK}, for every $g$ in the Schwartz space of rapidly decreasing smooth functions,
\begin{align*}
\widehat{\mathcal{L}_{\alpha,\nu}g}(\lambda)=-\widehat{g}(\lambda)\int_{\mathbb{S}^{d-1}}\psi_\alpha(\langle\lambda,\theta\rangle)\,\nu(\rm{d}\theta),
\qquad
\widehat{\mathcal{L}^*_{\alpha,\nu}g}(\lambda)=-\widehat{g}(\lambda)\int_{\mathbb{S}^{d-1}}\overline{\psi_\alpha(\langle\lambda,\theta\rangle)}\,\nu(\rm{d}\theta),
\end{align*}
where the bar denotes complex conjugation.}

 {We define the vector-valued fractional derivative operator $\mathcal{D}_{\alpha-1,\nu}$ of order $\alpha-1$ by
\begin{equation}\label{eq-D-def}
\mathcal{D}_{\alpha-1, \nu} g(x):=\frac{d_{\alpha}}{\alpha} \int_{\mathbb{S}^{d-1}} \theta \int_0^{\infty} \frac{g(x)-g(x-r\theta)}{r^{\alpha}} \,\dd r \,\nu(\rm{d}\theta),\qquad g\in W^{1,1}(\mathbb{R}^d).
\end{equation}
By \eqref{d-alpha}, $d_\alpha/\alpha=\bigl(\Gamma(1-\alpha)\cos\frac{\pi\alpha}{2}\bigr)^{-1}$. For $g\in W^{1,1}(\mathbb{R}^d)$, $r>0$ and $\theta\in\mathbb{S}^{d-1}$, we have $\|g-g(\cdot-r\theta)\|_{L^1}\le\min\{r\|\nabla g\|_{L^1},2\|g\|_{L^1}\}$. By the Tonelli theorem, the integral in \eqref{eq-D-def} therefore converges absolutely for almost every $x$, and
\begin{equation}\label{eq-D-L1}
\|\mathcal{D}_{\alpha-1,\nu} g\|_{L^1}\le \frac{d_\alpha}{\alpha}\,\nu(\mathbb{S}^{d-1})\left(\frac{\|\nabla g\|_{L^1}}{2-\alpha}+\frac{2\|g\|_{L^1}}{\alpha-1}\right).
\end{equation}
Differentiating \eqref{eq-LK} with respect to $b$ gives $\frac{d_\alpha}{\alpha}\int_0^\infty(1-e^{-\rm{i}br})r^{-\alpha}\,\dd r=\rm{i}\bigl(|b|^{\alpha-2}b+\rm{i}|b|^{\alpha-1}\tan\frac{\pi\alpha}{2}\bigr)$. Hence $\mathcal{D}_{\alpha-1,\nu}$ is the Fourier multiplier}
\begin{align}\label{eq-D-Fourier}
	\widehat{\mathcal{D}_{\alpha-1,\nu}g}(\lambda)=\rm{i}\,\widehat{g}(\lambda)\int_{\mathbb{S}^{d-1}}\left(|\langle\lambda, \theta\rangle|^{\alpha-2}\langle\lambda, \theta\rangle+\rm{i}|\langle\lambda, \theta\rangle|^{\alpha-1} \tan \frac{\pi \alpha}{2}\right) \theta \,\nu(\rm{d}\theta),
\end{align}
 {where the integrand is set to be zero if $\langle\lambda,\theta\rangle=0$. Since the Fourier transform of $\nabla\cdot F$ is $\rm{i}\langle\lambda,\widehat F(\lambda)\rangle$, we obtain, in the sense of distributions,}
\begin{equation}\label{eq-div-D}
\nabla\cdot\mathcal{D}_{\alpha-1,\nu}g=\mathcal{L}^*_{\alpha,\nu}g,\qquad g\in W^{1,1}(\mathbb{R}^d).
\end{equation}
 {The operator $\mathcal{D}_{\alpha-1,\nu}$ commutes with translations, and it is homogeneous of degree $\alpha-1$: if $g_a(x):=g(ax)$ with $a>0$, then $\mathcal{D}_{\alpha-1,\nu}g_a(x)=a^{\alpha-1}(\mathcal{D}_{\alpha-1,\nu}g)(ax)$.}

Let $f\in W^{1,1}(\mathbb{R}^d)$ be the density of a random vector $X$.  {The multiplier in \eqref{eq-D-Fourier} vanishes at $\lambda=0$ and $\widehat{\mathcal{D}_{\alpha-1,\nu}f}$ is continuous by \eqref{eq-D-L1}. Therefore}
\begin{equation}\label{eq-Expectation-D}
\int_{\mathbb{R}^d}\mathcal{D}_{\alpha-1,\nu} f(x)\,\dd x=0.
\end{equation}
Consequently, if
$\mathcal D_{\alpha-1,\nu}f=0$ almost everywhere on $\{f=0\}$, then
\begin{equation}\label{eq-score-mean}
    \mathbb E\left[\frac{\mathcal D_{\alpha-1,\nu}f(X)}{f(X)}\right]=0.
\end{equation}
 {Suppose now that $S_\alpha(\nu)$ has a density $\rho_\alpha\in W^{1,1}(\mathbb{R}^d)$; this is the case under \textbf{Assumption} \ref{spec} below.} By \eqref{destable},
\begin{align*}
\widehat{\rho_\alpha}(\lambda)=\exp {\left(-\int_{\mathbb{S}^{d-1}}|\langle\lambda,\theta\rangle|^\alpha \big(1+\rm{i}\,\rm{sgn}(\langle\lambda,\theta\rangle)\tan \frac{\pi\alpha}{2}\big)\,\nu(\rm{d}\theta)\right)},
\end{align*}
which implies that
\begin{align*}
   -\frac{1}{\alpha}\nabla\widehat{\rho_\alpha}(\lambda)=\widehat{\rho_\alpha}(\lambda)\int_{\mathbb{S}^{d-1}}\left(|\langle\lambda, \theta\rangle|^{\alpha-2}\langle\lambda, \theta\rangle+\rm{i}|\langle\lambda, \theta\rangle|^{\alpha-1} \tan \frac{\pi \alpha}{2}\right) \theta \,\nu(\rm{d}\theta).
\end{align*}
 {Since the Fourier transform of $x\rho_\alpha(x)$ is $\rm{i}\nabla\widehat{\rho_\alpha}$, comparison with \eqref{eq-D-Fourier} shows that
\begin{equation}\label{eq:frac linear score}
\mathcal{D}_{\alpha-1,\nu}\rho_\alpha(x)=-\frac{x}{\alpha}\rho_\alpha(x)\qquad\text{for almost every }x\in\mathbb{R}^d.
\end{equation}
Conversely, let $f\in W^{1,1}(\mathbb{R}^d)$ be a density with $\int_{\mathbb{R}^d}|x|f(x)\,\dd x<\infty$ and $\mathcal{D}_{\alpha-1,\nu}f=-\frac{x}{\alpha}f$ almost everywhere. Then $\widehat f$ and $\widehat{\rho_\alpha}$ solve the same linear first-order equation and $\widehat f(0)=\widehat{\rho_\alpha}(0)=1$, so $f=\rho_\alpha$ almost everywhere.}

For $d=1$ and symmetric $\nu$, Toscani~\cite{Tos16-1} introduced the $\alpha$-fractional relative Fisher information of a random variable $X$ with density $f$ as an integral over the positivity set of $f$. In our notation, it reads
\[
I_\alpha^{\mathrm T}(X\mid Z)
:=
\int_{\{f>0\}}
\left|
\frac{\mathcal D_{\alpha-1,\nu}f(x)}{f(x)}
-
\frac{\mathcal D_{\alpha-1,\nu}\rho_\alpha(x)}
{\rho_\alpha(x)}
\right|^2 f(x)\,\dd x
=
\int_{\{f>0\}}
\left|
\frac{\mathcal D_{\alpha-1,\nu}f(x)}{f(x)}
+\frac{x}{\alpha}
\right|^2 f(x)\,\dd x ,
\]
where the second equality follows from \eqref{eq:frac linear score}.
Such a restriction is harmless for the classical Fisher information. Indeed,  {the weak gradient of $f\in W^{1,1}(\mathbb{R}^d)$ vanishes almost everywhere on $\{f=0\}$.} The situation is different for a fractional derivative, which is nonlocal:  {in general, $\mathcal D_{\alpha-1,\nu}f$ need not vanish on $\{f=0\}$. The restriction to $\{f>0\}$ may then ignore a nonzero contribution, and the projection identities used in Section \ref{Pre} may fail.} We therefore adopt the following full-space definition.  {For a random vector $X$ with density $f\in W^{1,1}(\mathbb{R}^d)$, the \emph{$\alpha$-fractional relative Fisher information} of $X$ with respect to $Z$ is}
\begin{equation}\label{eq-I-alpha-def}
I_\alpha(X\mid Z)
:=
\int_{\mathbb R^d}
\frac{
\left|
\mathcal D_{\alpha-1,\nu}f(x)
+\dfrac{x}{\alpha}f(x)
\right|^2
}{f(x)}
\,\dd x\in[0,\infty].
\end{equation}
Here and below, such an integrand is defined to be zero where both the numerator and the denominator vanish, and to be $+\infty$ where the denominator vanishes while the numerator does not. Hence
\begin{equation}\label{eq-zero-set}
I_\alpha(X\mid Z)<\infty
\quad\Longrightarrow\quad
\mathcal D_{\alpha-1,\nu}f=0
\quad\text{almost everywhere on }\{f=0\}.
\end{equation}
 {If $\mathcal D_{\alpha-1,\nu}f=0$ almost everywhere on $\{f=0\}$, in particular if $f>0$ almost everywhere, then
\begin{equation}\label{eq-I-alpha-E}
I_\alpha(X\mid Z)=I_\alpha^{\mathrm T}(X\mid Z)=\mathbb{E}\left[\left|\frac{\mathcal D_{\alpha-1,\nu}f(X)}{f(X)}+\frac{X}{\alpha}\right|^2\right] .
\end{equation}}

The classical \emph{Fisher information} of a random vector $X$ with density $f\in W^{1,1}(\mathbb{R}^d)$ and its \emph{relative Fisher information} with respect to $Z$ are
\begin{equation*}
I(X) := \int_{\{f>0\}} \frac{|\nabla f(x)|^2}{f(x)} \, \mathrm{d}x,
\qquad
I(X\mid Z):=\int_{\{f>0\}}\left|\frac{\nabla f(x)}{f(x)} -\frac{\nabla \rho_\alpha(x)}{\rho_\alpha(x)}\right|^2 f(x)\,\dd x.
\end{equation*}
 {We also write $I(f):=I(X)$. Under \textbf{Assumption} \ref{spec} below, the density $\rho_\alpha$ is smooth and strictly positive, and the two-sided bounds and the gradient estimate in \cite[Theorem 1.1]{CZ18} give
\begin{equation}\label{eq-score-bdd}
c_Z:=2\sup_{x\in\mathbb{R}^d}\left|\frac{\nabla\rho_\alpha(x)}{\rho_\alpha(x)}\right|^2<\infty
\end{equation}
(compare \cite[Proposition 2.3]{BCG14-2} for $d=1$). Consequently, $I(Z)\le c_Z/2<\infty$ and}
\begin{equation}\label{eq-FI-vs-relativeFI}
    I(X\mid Z) \le 2 I(X) + c_Z.
\end{equation}
For any two independent random vectors $X$ and $Y$  {with finite Fisher information}, Stam's inequality $\frac{1}{I(X+Y)}\geq \frac{1}{I(X)}+\frac{1}{I(Y)}$ (see \cite{Stam59} and \cite{Bla65}) implies that
\begin{equation}\label{eq-stam}
I(X+Y)\leq \min \{I(X), I(Y)\}.
\end{equation}
 {The inequality \eqref{eq-stam} remains valid if only one of $I(X)$ and $I(Y)$ is finite. We also use the scaling relation $I(aX)=a^{-2}I(X)$ for $a>0$ and the invariance of $I$ under translations.}

\subsection{Assumptions}

The following assumption is \cite[Assumption I]{LXY25}. It is a multidimensional version of the domain of strong normal attraction of the $\alpha$-stable law $S_{\alpha}(\nu)$: it prescribes a regularly varying tail with a uniformly controlled remainder.

\begin{assumption}\label{assump-DoA-d}
The spectral measure $\nu$ is a probability measure on $\mathbb{S}^{d-1}$. The $d$-dimensional random vector $X$ satisfies, for every $r> 0$ and $B \in \mathscr{B}\left(\mathbb{S}^{d-1}\right)$,
\begin{equation*}
    \mathbb{P}\left(|X| \geqslant r, \frac{X}{|X|} \in B\right)=\int_B \frac{A+\epsilon(r, \theta)}{r^\alpha} \,\nu(\rm{d} \theta),
\end{equation*}
where $A>0$ is a constant and $\epsilon: (0,\infty) \times \mathbb{S}^{d-1} \rightarrow \mathbb{R}$ is a bounded measurable function such that, for some constants $K, \gamma>0$,
\begin{equation*}
\sup _{\theta \in \mathbb{S}^{d-1}}|\epsilon(r, \theta)| \leqslant K \min\{r^{-\gamma},1\},\qquad r>0.
\end{equation*}
\end{assumption}

 {Under \textbf{Assumption} \ref{assump-DoA-d}, we have $\mathbb{P}(|X|\ge r)\le (A+K)r^{-\alpha}$ for all $r>0$. Hence $\mathbb{E}[|X|^p]<\infty$ for every $p\in(0,\alpha)$, and in particular $\mathbb{E}[X]$ is well defined. The normalizing constant in \eqref{sum} is
\begin{equation}\label{sigma-def}
\sigma:=\left(\frac{A\alpha}{d_\alpha}\right)^{1/\alpha}=\left(A\alpha \int_0^\infty \frac{1-\cos y}{y^{1+\alpha}} \,\mathrm{d}y\right)^{1/\alpha},
\end{equation}
with $d_\alpha$ as in \eqref{d-alpha}. With this choice, the tails of $X/\sigma$ and of $Z\sim S_\alpha(\nu)$ have the same leading term $\frac{d_\alpha}{\alpha}r^{-\alpha}$.}

Concerning the spectral measure $\nu$, we make the following nondegeneracy assumption.

\begin{assumption}\label{spec}
The spectral measure $\nu$ is absolutely continuous with respect to the surface measure $\mathrm{d}\theta$ on $\mathbb{S}^{d-1}$, and there exists a constant $c_{0}>1$ such that its Radon--Nikodym derivative $q:=\frac{\rm{d}\nu}{\rm{d}\theta}$ satisfies $c_{0}^{-1}\le q(\theta)\le c_{0}$ for all $\theta\in\mathbb{S}^{d-1}$.
\end{assumption}

To ensure the finiteness of the Fisher-type quantities, we impose the following assumption.

\begin{assumption}\label{assinfi}
 {The random vector $X$ has a density $p_X$ and a finite first moment. Moreover:}
\begin{enumerate}
\item[(i)] the density $p_X$ has a weak gradient $\nabla p_X$ with
$\int_{\mathbb{R}^{d}}|\nabla p_{X}(x)|\,\dd x<\infty$, that is, $p_X\in W^{1,1}(\mathbb{R}^d)$;
\item[(ii)] the random vector $(X-\mathbb E[X])/\sigma$ lies in the domain of the $\alpha$-fractional relative Fisher information, that is, $I_\alpha\bigl(\frac{X-\mathbb E[X]}{\sigma}\mid Z\bigr)<\infty$.
\end{enumerate}
\end{assumption}

\begin{remark}\label{rem-density}
 {\textbf{Assumption} \ref{assinfi} does not prescribe the form of $p_X$.} A sufficient condition for the existence of a density is the following. Suppose that \textbf{Assumption}~\ref{assump-DoA-d} and \textbf{Assumption}~\ref{spec} hold and that $\epsilon(\cdot,\theta)$ is continuously differentiable for every $\theta$, with partial derivative $\partial_{1}\epsilon$ in the first variable. Then $X$ has the density
\begin{align}\label{deX}
p_{X}(x)=\frac{ q\left(\frac{x}{|x|}\right)\left(\alpha A+\alpha\epsilon\left(|x|,\frac{x}{|x|}\right)-|x|\partial_{1}\epsilon\left(|x|,\frac{x}{|x|}\right)\right)}{|x|^{\alpha+d}},\qquad x\in\mathbb{R}^d\setminus\{0\}.
\end{align}
 {Indeed, by \textbf{Assumption} \ref{assump-DoA-d} and polar coordinates, $\int_r^\infty u^{d-1}p_X(u\theta)\,\dd u=q(\theta)\bigl(A+\epsilon(r,\theta)\bigr)r^{-\alpha}$ for $r>0$ and $\theta\in\mathbb{S}^{d-1}$. Differentiating in $r$ gives \eqref{deX}.}
\end{remark}

\subsection{Main results}

We are now ready to state the main theorem.
\begin{theorem}\label{main}
Let $\alpha\in(1,2)$ and let $X_{1},X_{2},\ldots$ be i.i.d.\ random vectors in $\mathbb{R}^d$. Suppose that $X_1$ satisfies {\bf Assumption} \ref{assump-DoA-d} and {\bf Assumption} \ref{assinfi}, and that the spectral measure $\nu$ satisfies {\bf Assumption} \ref{spec}. Let $S_{n}$ be defined by \eqref{sum} with $\sigma$ given by \eqref{sigma-def}, let $Z\sim S_\alpha(\nu)$, and suppose that $W_2 (\mathcal{L}(S_{1}),S_\alpha(\nu))<\infty$. Then there exists a constant $C\in(0,\infty)$ independent of $n$ such that,  {for every $n\in\mathbb{N}$,}
\begin{equation*}
	\Ent(S_n \mid Z)\leqslant Cn^{-\frac{(2-\alpha)(\alpha+1)}{\alpha(\alpha+2)}} .
\end{equation*}
\end{theorem}
 {The proof of Theorem \ref{main} is given in Section \ref{sec-proof-main}.}
\begin{remark}
\begin{enumerate}
\item[(i)] \textbf{Assumption} \ref{assinfi}(i) states that $p_X\in W^{1,1}(\mathbb R^d)$. This does not imply $I(X)<\infty$ in general. Nevertheless, Lemma \ref{lem-bdd-FI-d} below gives $\sup_{n\ge3}I(S_n)<\infty$. We refer the reader to \cite{BCG14-1} and the references therein for equivalent characterizations of the finiteness of the Fisher information.

\item[(ii)] For $d=1$, the $\alpha$-fractional relative Fisher information and its domain were introduced in \cite{Tos16-1}, with the Linnik distribution as an example. In Section \ref{example}, we show that the multivariate Linnik distribution \cite{And92, LT10} satisfies all the hypotheses of Theorem \ref{main}.
\end{enumerate}
\end{remark}
\begin{remark}[Comparison with Toscani's results for $d=1$]\label{rem-Toscani}
 {Theorem \ref{main} holds in every dimension $d\ge1$. We compare its case $d=1$ with \cite{Tos16-1,Tos16-2}. For $d=1$, we have $\mathbb{S}^{0}=\{-1,1\}$, and \textbf{Assumption} \ref{spec} means that $\nu(\{1\})>0$ and $\nu(\{-1\})>0$.
\begin{enumerate}
\item[(i)] \emph{Limit laws.} The results of \cite{Tos16-1,Tos16-2} concern the symmetric case $\nu(\{1\})=\nu(\{-1\})$. Theorem \ref{main} covers every strictly $\alpha$-stable law on $\mathbb{R}$ that is not totally skewed. In the symmetric case, the Fourier multiplier of $\mathcal{D}_{\alpha-1,\nu}$ in \eqref{eq-D-Fourier} is $\rm{i}\,\nu(\mathbb{S}^0)|\lambda|^{\alpha-2}\lambda$. Thus $\mathcal{D}_{\alpha-1,\nu}$ is a constant multiple of the fractional derivative of order $\alpha-1$ used in \cite{Tos16-1}. Moreover, $I_\alpha(X\mid Z)\ge I_\alpha^{\mathrm T}(X\mid Z)$, with equality under the condition stated before \eqref{eq-I-alpha-E}.
\item[(ii)] \emph{Rate.} The rate in \cite[Theorem 4.2]{Tos16-2} is $n^{-\frac{2-\alpha}{2\alpha}}$, for all sufficiently large $n$. The exponent in Theorem \ref{main} is larger by the factor $\frac{2(\alpha+1)}{\alpha+2}\in\bigl(\frac43,\frac32\bigr)$, and the bound holds for every $n\in\mathbb{N}$.
\item[(iii)] \emph{Hypotheses.} Both results assume that the fractional Fisher information of the summand is finite. In \cite[Theorem 4.2]{Tos16-2}, the summand lies in the domain of normal attraction, with a remainder $o(|x|^{-\alpha})$ in the tails, and its characteristic function $\phi$ satisfies $\int_{\mathbb{R}}|\phi(\xi)|^M|\xi|^2\,\dd\xi<\infty$ for some $M>0$. No Wasserstein-type condition is required there. Theorem \ref{main} assumes the quantified remainder of \textbf{Assumption} \ref{assump-DoA-d}, the regularity $p_X\in W^{1,1}(\mathbb{R})$, and $W_2 (\mathcal{L}(S_{1}),S_\alpha(\nu))<\infty$. For $d=1$, the last condition is guaranteed by \cite[Lemma 5.1]{JS05} provided that $\gamma>1-\alpha/2$. Hence, in the one-dimensional symmetric case, neither result contains the other. Theorem \ref{main} gives the sharper rate whenever the hypotheses of both results hold.
\item[(iv)] \emph{Origin of the improvement.} The rate in \cite{Tos16-2} follows from the inequality \cite[Theorem 3.2]{Tos16-2}
\[
\Ent(X\mid Z)\le\alpha\bigl(2^{2/\alpha+1}\max\{I(X),I(Z)\}+c_Z\bigr)^{1/2}I_\alpha(X\mid Z)^{1/2},
\]
which is obtained by integrating the entropy dissipation over the whole time axis $(0,\infty)$. Our dissipation bound \eqref{eq-H-2-n} holds for every $t>0$ and does not use the Wasserstein hypothesis. The supremum over $t>0$ of its right-hand side is $\alpha C_1n^{-\frac{2-\alpha}{2\alpha}}$, which is the bound obtained from the displayed inequality. We instead stop at the time $t_n=n^{-\frac{2-\alpha}{2(\alpha+2)}}$, which satisfies $\lim_{n\to\infty}t_n=0$, and control the entropy that remains at time $t_n$ by the entropy--cost inequality. The Wasserstein hypothesis enters only at this point.
\end{enumerate}
The Wasserstein condition in dimension $d\ge2$ is addressed in Proposition \ref{main2} below.}
\end{remark}

A convergence rate for the stable approximation in the Wasserstein distance requires the tail asymptotics of the stable density $\rho_\alpha$, for which we rely on \cite[Theorem 2.1]{Zai06}. This motivates the following regularity
assumption on the spectral measure.

\begin{assumption}\label{asy}
The spectral measure $\nu$ is absolutely continuous with respect to the surface measure $\mathrm{d}\theta$ on $\mathbb{S}^{d-1}$, and its Radon--Nikodym derivative $q=\frac{\rm{d}\nu}{\rm{d}\theta}$ belongs to $W^{k,2}(\mathbb{S}^{d-1})$ for some integer $k>\alpha+\frac{d}{2}$.
\end{assumption}

The next proposition, which is of independent interest, generalizes \cite[Lemma 5.1 and Theorem 1.2]{JS05} to higher dimensions in the regime $\alpha\in(1,2)$.
\begin{proposition}\label{main2}
 Let $\alpha\in(1,2)$ and let $S_n$ be defined by \eqref{sum}. Suppose that $X_1$ satisfies
\textbf{Assumption} \ref{assump-DoA-d}, and that $\nu$ satisfies \textbf{Assumption} \ref{spec} and \textbf{Assumption} \ref{asy}. Let $\beta\in(\alpha,2]$ if $\gamma>1-\frac{\alpha}{2}$, and let $\beta\in(\alpha,\frac{\alpha}{1-\gamma})$ if $\gamma\leq1-\frac{\alpha}{2}$. Then
 \begin{align}\label{high}
 W_\beta(\mathcal{L}(S_{1}),S_\alpha(\nu))<\infty,
 \end{align}
 and there exists a constant $C>0$ independent of $n$ such that, for every $n\in\mathbb{N}$,
\begin{align}\label{eq-convergence-w-beta-d-1}
W_\beta\left(\mathcal{L}(S_n),S_\alpha(\nu)\right)\leq C n^{1 / \beta-1 / \alpha}.
\end{align}
\end{proposition}
 {The proof of Proposition \ref{main2} is given in Section \ref{sec-proof-main2}.}

\begin{corollary}\label{cor-W2}
 Let $\alpha\in(1,2)$. Suppose that $X_1$ satisfies \textbf{Assumption} \ref{assump-DoA-d} with $\gamma>1-\frac{\alpha}{2}$, and that $\nu$ satisfies \textbf{Assumption} \ref{spec} and \textbf{Assumption} \ref{asy}. Then
$W_2(\mathcal{L}(S_{1}),S_\alpha(\nu))<\infty$.  {In particular, the Wasserstein hypothesis of Theorem \ref{main} holds.}
\end{corollary}
 {Corollary \ref{cor-W2} is the case $\beta=2$ of \eqref{high} in Proposition \ref{main2}; this value of $\beta$ is admissible because $\gamma>1-\frac{\alpha}{2}$.}

\section{Preliminary estimates}\label{Pre}
In this section, we establish the estimates for the two terms in the entropy decomposition \eqref{decomposition}. To estimate $H_{n,1}(t)$, we combine the entropy--cost inequality implied by the log-Harnack inequality of \cite{WW14} with a bound on the Wasserstein-2 distance between $\mathcal{L}(S_n)$ and $S_\alpha(\nu)$.
For $H_{n,2}(t)$, we bound the entropy dissipation in terms of the classical Fisher information $I(S_n(t))$ and the $\alpha$-fractional relative Fisher information $I_\alpha(S_n(t)\mid Z)$.
We therefore need a bound on $I(S_n(t))$ that is uniform in $n\ge3$ and $t\ge0$, and a bound on $I_\alpha(S_n(t)\mid Z)$ that decays in $n$ and in $t$.
\subsection{Wasserstein-2 approximation and entropy--cost inequality}
We first prove a Wasserstein-2 estimate for normalized sums.  {The proof couples}  {the summands} with independent copies of the limiting stable random vector.
\begin{lemma}\label{lem-W2-d}
     Let $\alpha\in(1,2)$, let $X_1,X_2,\ldots$ be i.i.d.\ with $\mathbb{E}[|X_1|]<\infty$,  {let $\sigma>0$,} and let $S_n$ be defined by \eqref{sum}. If $W_2 (\mathcal{L}(S_{1}),S_\alpha(\nu))<\infty$, then, for every $n\in\mathbb{N}$,
	\begin{align}\label{eq-convergence-w-beta-d}
    W_2\left(\mathcal{L}(S_n),S_\alpha(\nu)\right) \leq  n^{1/2-1/\alpha}\, W_2(\mathcal L(S_1),S_\alpha(\nu)).
	\end{align}
 \end{lemma}
 \begin{proof}
     Suppose that $\mathbb{E}[|X_1|]<\infty$ and $W_2 (\mathcal{L}(S_{1}),S_\alpha(\nu))<\infty$. Let $(U,V)$ be a coupling of $S_1$ and $Z$ such that $\mathbb{E}[|U-V|^2]<\infty$. Since $\mathbb E[U]=\mathbb E[V]=0$, we have $\mathbb E[U-V]=0$. Let $(U_i,V_i)$, $i=1,\ldots,n$, be independent copies of $(U,V)$.  {By the definition of $S_n$ and the strict stability of $S_\alpha(\nu)$,}
     \[
    n^{-1/\alpha}\sum_{i=1}^nU_i\stackrel{\mathrm{d}}{=}S_n,
    \qquad
    n^{-1/\alpha}\sum_{i=1}^nV_i\stackrel{\mathrm{d}}{=}Z.
\]
 {The vectors $U_i-V_i$ are independent, centered and square integrable.} Consequently,
\begin{align*}
    W_2(\mathcal L(S_n),S_\alpha(\nu))^2
    \leq
    n^{-2/\alpha}\, \mathbb{E}\left[\left|\sum_{i=1}^n(U_i-V_i)\right|^2\right]= n^{1-2/\alpha}\,\mathbb{E}[|U-V|^2].
\end{align*}
Taking the infimum over all such couplings $(U,V)$ proves \eqref{eq-convergence-w-beta-d}.
 \end{proof}
To convert this Wasserstein-2 estimate into a bound for $H_{n,1}(t)$, we use a Wang-type log-Harnack inequality. Such an inequality compares a Markov semigroup at two starting points, with an explicit cost depending on their distance. The logarithmic form is well suited to relative entropy estimates; see \cite{RW10,WW14}.

The stable Ornstein--Uhlenbeck semigroup associated with \eqref{eq-OUSDE-alpha} is
\begin{equation*}
P_t f(x):=\mathbb{E} \left[f\left(Y_t^x\right)\right], \quad t \geqslant 0, \,x \in \mathbb{R}^d, \, f \in \mathscr{B}_b\left(\mathbb{R}^d\right),
\end{equation*}
where $Y_t^x$ is given by \eqref{eq-OU}.  {Suppose that \textbf{Assumption} \ref{spec} holds. Then the L\'evy measure of $(Z_t)_{t\ge0}$ has the density $d_\alpha q(z/|z|)|z|^{-d-\alpha}\ge d_\alpha c_0^{-1}|z|^{-d-\alpha}$ with respect to $\dd z$. Hence $Z_t=L_t+V_t$, where $(L_t)_{t\ge0}$ is a rotationally invariant $\alpha$-stable L\'evy process with L\'evy measure $d_\alpha c_0^{-1}|z|^{-d-\alpha}\,\dd z$ and $(V_t)_{t\ge0}$ is an independent L\'evy process. The drift $x\mapsto-x/\alpha$ of \eqref{eq-OUSDE-alpha} is Lipschitz continuous. The log-Harnack inequality \cite[Corollary 2.2(1)]{WW14} therefore applies to \eqref{eq-OUSDE-alpha}:} there exists a constant $C>0$ such that
\begin{equation}\label{eq-log-Harnack-stable}
    P_t(\log f)(x)
    \leq\log P_t f(y) + \frac{C|x-y|^2}{(\min\{t,1\})^{2/\alpha}},
    \qquad t>0,\quad x,y\in\mathbb R^d,
\end{equation}
for every $f\in\mathscr{B}_b(\mathbb{R}^d)$  {with $\inf_{x\in\mathbb{R}^d} f(x)>0$}.  {We derive from \eqref{eq-log-Harnack-stable} the following entropy--cost inequality. For densities that are bounded and bounded away from zero, an inequality of this type is derived in \cite[Corollary~1.2(3)]{RW10}. Our proof in Appendix \ref{AppB} covers general initial laws and avoids the approximation argument used there (see Remark \ref{rem-approx}).}
\begin{lemma}\label{Talag}
Let $\alpha\in(1,2)$, suppose that the spectral measure $\nu$ satisfies \textbf{Assumption} \ref{spec}, and let $\mu:=S_\alpha(\nu)$.  {Let $C$ be the constant in \eqref{eq-log-Harnack-stable}. Then, for every $t>0$ and every probability measure $\mu_0$ on $\mathbb{R}^d$,
\begin{equation}\label{eq-inverse-Talagrand}
\Ent\bigl(\mathcal{L}(Y_t^{\mu_0})\mid\mu\bigr) \leq \frac{C}{(\min \{t,1\})^{2/\alpha}}\, W_2(\mu_0, \mu)^2 .
\end{equation}}
\end{lemma}
 {The proof of Lemma \ref{Talag} is given in Appendix \ref{AppB}.}
 {If $\mu_0=g\mu$ for a density $g$ with respect to $\mu$, and $P_t^*g$ denotes the density of $\mathcal{L}(Y_t^{\mu_0})$ with respect to $\mu$, then the left-hand side of \eqref{eq-inverse-Talagrand} equals $\mu\bigl((P_t^*g)\log P_t^*g\bigr)$. This is the form of the inequality in \cite{RW10}. The formulation \eqref{eq-inverse-Talagrand} does not require $\mu_0$ to be absolutely continuous with respect to $\mu$.}

\subsection{Uniform bounds for the classical Fisher information}
We next establish a uniform bound for $I(S_n)$ and transfer it to $I(S_n(t))$.

\textbf{Assumption} \ref{assinfi}(i) gives $\|p_X\|_{\mathrm{TV}}=\int_{\mathbb R^d}|\nabla p_X(x)|
\,\mathrm{d}x<\infty$, but not $I(X)<\infty$. We therefore use a convolution estimate. The one-dimensional version was proved in \cite{BCG14-1}. Its multivariate extension \cite[Theorem 1.1]{Bob22} states that there is a constant $C>0$ depending only on $d$ such that, for independent random vectors $\xi_1,\xi_2,\xi_3$ in $\mathbb{R}^d$ with densities $p_1,p_2,p_3$ of finite total variation,
\begin{equation}\label{eq-convolution-FI-d}
I(\xi_1+\xi_2+\xi_3)
\leq C\left( \|p_1\|_{\mathrm{TV}}\|p_2\|_{\mathrm{TV}}\|p_3\|_{\mathrm{TV}}\right)^{2/3}.
\end{equation}
For comparison, if $\xi$ has density $p$ with $I(\xi)<\infty$, then the Cauchy--Schwarz inequality gives
\[
    \|p\|_{\mathrm{TV}}
    =\int_{\mathbb R^d}|\nabla p(x)|\,\mathrm{d}x
    \leq I(\xi)^{1/2}.
\]
The converse inequality fails for an individual density. The estimate \eqref{eq-convolution-FI-d} provides a partial converse after convolution.
The following lemma uses \eqref{eq-convolution-FI-d} to bound $I(S_n)$ uniformly in $n\ge n_0$.  {For $d=1$, the uniform bound on $I(S_n)$ is \cite[Lemma 8.1]{BCG14-2}, which covers general one-dimensional domains of attraction of non-extremal stable laws; its proof is written for $n_0=1$, that is, for $I(X_1)<\infty$. Lemma \ref{lem-bdd-FI-d} is the analogue in every dimension $d\ge1$ under \textbf{Assumption} \ref{assump-DoA-d}. Its proof uses $p_X\in W^{1,1}(\mathbb{R}^d)$ in place of $I(X_1)<\infty$ and treats a general $n_0$.}

\begin{lemma}\label{lem-bdd-FI-d}
Let $\alpha\in(1,2)$. Suppose that $X_1$ satisfies \textbf{Assumption} \ref{assump-DoA-d} and \textbf{Assumption} \ref{assinfi}(i), and let $S_{n}$ be defined by \eqref{sum}. Then $I(S_3)<\infty$. Moreover, for every $n_0\in\mathbb{N}$ such that $I(S_{n_0})<\infty$,
\[
    \sup_{n\geq n_0}I(S_n)<\infty.
\]
\end{lemma}
 {The proof of Lemma \ref{lem-bdd-FI-d} is given in Appendix \ref{AppA}.}
We now transfer this uniform bound to the interpolation $S_n(t)$ defined in \eqref{eq-Snt}.  {Suppose in addition that \textbf{Assumption} \ref{spec} holds, so that $I(Z)<\infty$ by \eqref{eq-score-bdd}.}
For every $t\ge0$, we have $\min\{e^{2t/\alpha},(1-e^{-t})^{-2/\alpha}\}\leq 2^{2/\alpha}$. Combining this with \eqref{eq-stam} and the scaling relation $I(aX) = a^{-2} I(X)$, we obtain
\begin{equation*}\begin{aligned}
I(S_n(t))&\leq \min \left\{I\left( e^{-t/\alpha}S_n \right),I\left((1-e^{-t})^{1/\alpha}Z\right)\right\}\\&=\min \left\{e^{2t/\alpha}I\left( S_n \right),(1-e^{-t})^{-2/\alpha}I\left(Z\right)\right\}\\&\leq 2^{2/\alpha}\max \{I(S_n), I(Z)\}.
\end{aligned}
\end{equation*}
Consequently,
\begin{equation}\label{eq-FI-unif}
    \sup_{n\geq 3}\,\sup_{t\geq0}I(S_n(t))\le 2^{2/\alpha}\max\Bigl\{\sup_{n\ge3}I(S_n),\,I(Z)\Bigr\}<\infty.
\end{equation}

\subsection{Decay of the \texorpdfstring{$\alpha$}{alpha}-fractional relative Fisher information}
We now estimate $I_\alpha(S_n(t)\mid Z)$.
We first derive a decay estimate along normalized sums, extending the one-dimensional argument of Toscani \cite{Tos16-1}  {for symmetric stable laws} to the operator $\mathcal{D}_{\alpha-1,\nu}$. We then establish a contraction estimate along the stable Ornstein--Uhlenbeck semigroup.  {Throughout this subsection, \textbf{Assumption} \ref{spec} is in force, so that $\rho_\alpha$ exists and is strictly positive.}

For $c>0$, let $\rho_{\alpha,c}(x):=c^{-d/\alpha}\rho_\alpha(c^{-1/\alpha}x)$ denote the density of $c^{1/\alpha}Z$.
The homogeneity of $\mathcal D_{\alpha-1,\nu}$ and \eqref{eq:frac linear score} imply that
\begin{equation*}
\mathcal{D}_{\alpha-1,\nu}\rho_{\alpha,c}(x)=-\frac{x}{c\alpha}\,\rho_{\alpha,c}(x).
\end{equation*}
This motivates the following definition.  {For a random vector $X$ with density $f\in W^{1,1}(\mathbb{R}^d)$, set
\begin{align*}
I_{\alpha, c}\left(X\mid c^{1/\alpha}Z\right) :=\int_{\mathbb R^d}\frac{\left|\mathcal{D}_{\alpha-1,\nu} f(x)+\dfrac{x}{c\alpha}f(x)\right|^2}{f(x)}\, \dd x,
\end{align*}
with the same convention as in \eqref{eq-I-alpha-def}.} In particular, $I_{\alpha,1}(X\mid Z)=I_\alpha(X\mid Z)$.
For every $c>0$, we have the scaling relation
\begin{equation}\label{eq-scaling-I-alpha}
    I_{\alpha, c}\left(c^{1 / \alpha} X\mid c^{1 / \alpha}Z\right)=c^{-2(1-1 / \alpha)} I_\alpha(X\mid Z).
\end{equation}
Indeed, the density of $c^{1/\alpha}X$ is $f_c(x):=c^{-d/\alpha}f(c^{-1/\alpha}x)$. Since $\mathcal D_{\alpha-1,\nu}$ is homogeneous of degree $\alpha-1$,
\[
    \mathcal D_{\alpha-1,\nu}f_c(x)
    =c^{-(d+\alpha-1)/\alpha} (\mathcal D_{\alpha-1,\nu}f)(c^{-1/\alpha}x).
\]
Substituting this into the definition of $I_{\alpha,c}$ and changing variables yields \eqref{eq-scaling-I-alpha}.

 {We next prove the projection property of the fractional score. For the ordinary gradient, it goes back to Blachman \cite{Bla65}. For $d=1$ and symmetric $\nu$, the operator $\mathcal{D}_{\alpha-1,\nu}$ is a constant multiple of the fractional derivative of order $\alpha-1$ used in \cite{Tos16-1}, and the projection property for this derivative is \cite[Lemma 1]{Tos16-1}. Lemma \ref{lem-projection} extends it to $\mathcal{D}_{\alpha-1,\nu}$ on $\mathbb{R}^d$ with a general spectral measure $\nu$.

\begin{lemma}\label{lem-projection}
Let $U$ and $V$ be independent random vectors in $\mathbb{R}^d$ with densities $u$ and $v$, and let $w:=u*v$ be the density of $U+V$. Suppose that $u\in W^{1,1}(\mathbb{R}^d)$ and that $\mathcal D_{\alpha-1,\nu}u=0$ almost everywhere on $\{u=0\}$. Then $w\in W^{1,1}(\mathbb{R}^d)$, $\mathcal D_{\alpha-1,\nu}w=0$ almost everywhere on $\{w=0\}$, and, $\mathbb{P}$-almost surely,
\begin{equation}\label{eq-projection}
    \frac{\mathcal D_{\alpha-1,\nu}w(U+V)}{w(U+V)}
    = \mathbb E\left[
        \left.\frac{\mathcal D_{\alpha-1,\nu}u(U)} {u(U)}
        \right|U+V
    \right].
\end{equation}
\end{lemma}
\begin{proof}
Suppose that $u\in W^{1,1}(\mathbb{R}^d)$ and that $\mathcal D_{\alpha-1,\nu}u=0$ almost everywhere on $\{u=0\}$. Then $w\in W^{1,1}(\mathbb{R}^d)$ with $\nabla w=(\nabla u)*v$. By \eqref{eq-D-def}, \eqref{eq-D-L1} and the Fubini theorem,
\begin{equation}\label{eq-D-convolution}
    \mathcal D_{\alpha-1,\nu}w
    = (\mathcal D_{\alpha-1,\nu}u)*v\qquad\text{almost everywhere}.
\end{equation}
Let $x$ be a point at which \eqref{eq-D-convolution} holds and $w(x)=0$. Then $u(y)v(x-y)=0$ for almost every $y$. Since $\mathcal D_{\alpha-1,\nu}u=0$ almost everywhere on $\{u=0\}$, we get $\mathcal D_{\alpha-1,\nu}u(y)v(x-y)=0$ for almost every $y$, and hence $\mathcal D_{\alpha-1,\nu}w(x)=0$.

The random vector $\mathcal D_{\alpha-1,\nu}u(U)/u(U)$ is integrable, because $\mathcal D_{\alpha-1,\nu}u\in L^1(\mathbb{R}^d)$. Let $h\in\mathscr{B}_b(\mathbb{R}^d)$. By \eqref{eq-D-convolution} and since $\mathcal D_{\alpha-1,\nu}u=0$ almost everywhere on $\{u=0\}$ and $\mathcal D_{\alpha-1,\nu}w=0$ almost everywhere on $\{w=0\}$,
\begin{align*}
\mathbb{E}\left[\frac{\mathcal D_{\alpha-1,\nu}u(U)} {u(U)}\,h(U+V)\right]
&=\int_{\mathbb{R}^d}\int_{\mathbb{R}^d}\mathcal D_{\alpha-1,\nu}u(y)\,v(x-y)\,h(x)\,\dd y\,\dd x\\
&=\int_{\mathbb{R}^d}\mathcal D_{\alpha-1,\nu}w(x)\,h(x)\,\dd x
=\mathbb{E}\left[\frac{\mathcal D_{\alpha-1,\nu}w(U+V)}{w(U+V)}\,h(U+V)\right].
\end{align*}
Since $h$ is arbitrary, this proves \eqref{eq-projection}.
\end{proof}}

The following lemma extends Toscani's one-dimensional results  {for symmetric stable laws} \cite[Theorem 2 and Theorem 4]{Tos16-1} to  {$\mathbb{R}^d$ and stable laws with a general spectral measure $\nu$}.
\begin{lemma}\label{lem-frac-decay}
   Let $\alpha\in(1,2)$ and let $S_n$ be defined by \eqref{sum}.
    Suppose that $X_{1}$ satisfies  {\textbf{Assumption} \ref{assump-DoA-d} and} \textbf{Assumption} \ref{assinfi},  {and that $\nu$ satisfies \textbf{Assumption} \ref{spec}}. Then, for every $n\geq2$,
\begin{equation}\label{eq-monotonicity-Tn}
    I_\alpha(S_n\mid Z)
    \leq
    \left(\frac{n-1}{n}\right)^{(2-\alpha)/\alpha}
    I_\alpha(S_{n-1}\mid Z).
\end{equation}
Consequently, for every $n\geq1$,
\begin{equation}\label{eq-I-alpha-n}
    I_\alpha(S_n\mid Z)
    \leq
    n^{1-2/\alpha}I_\alpha(S_1\mid Z)<\infty.
\end{equation}
Moreover, for every $n\ge1$ and $t>0$,
\begin{equation}\label{eq-decay-fRFI}
    I_\alpha(S_n(t)\mid Z)
    \leq
    e^{-2t/\alpha}I_\alpha(S_n\mid Z)
    \leq
    e^{-2t/\alpha}n^{1-2/\alpha}
    I_\alpha(S_1\mid Z).
\end{equation}
\end{lemma}
\begin{proof}
By \textbf{Assumption} \ref{assump-DoA-d} and \textbf{Assumption} \ref{assinfi}, the vector $X_1$ has a finite mean and a density in $W^{1,1}(\mathbb{R}^d)$, and $I_{\alpha}(S_{1}\mid Z)<\infty$. Let \(f_n\) denote the density of \(S_n\). Then \(f_n\in W^{1,1}(\mathbb R^d)\) for every \(n\geq1\).

 {(Proof of \eqref{eq-monotonicity-Tn}.)} We argue by induction on $n\ge2$. Fix $n\geq2$ and suppose that \(I_\alpha(S_{n-1}\mid Z)<\infty\); for $n=2$, this is \textbf{Assumption} \ref{assinfi}(ii). Put $c:=(n-1)/n$. For $k=1,\ldots,n$, define
\[
    S_n^{(k)}
    :=\frac{1}{\sigma n^{1/\alpha}}
    \sum_{\substack{1\leq j\leq n\\j\ne k}} (X_j-\mathbb E[X_j]).
\]
The vectors $S_n^{(k)}$ have a common density, denoted by $g$, and $ S_n^{(k)} \stackrel{\mathrm{d}}{=}c^{1/\alpha}S_{n-1}$.
By \eqref{eq-scaling-I-alpha},
\begin{equation}\label{eq-I-alpha-c-g}
    I_{\alpha,c}(S_n^{(k)}\mid c^{1/\alpha}Z)
    = c^{-2(1-1/\alpha)} I_\alpha(S_{n-1}\mid Z)<\infty.
\end{equation}
By \eqref{eq-zero-set}, $\mathcal D_{\alpha-1,\nu}g=0$ almost everywhere on $\{g=0\}$.  {Since $S_n=S_n^{(k)}+(X_k-\mathbb{E}[X_k])/(\sigma n^{1/\alpha})$ is a sum of two independent vectors, Lemma \ref{lem-projection} shows that $\mathcal D_{\alpha-1,\nu}f_n=0$ almost everywhere on $\{f_n=0\}$ and that}
\[
    \frac{\mathcal D_{\alpha-1,\nu}f_n(S_n)}{f_n(S_n)}
    = \mathbb E\left[
        \left.\frac{\mathcal D_{\alpha-1,\nu}g(S_n^{(k)})} {g(S_n^{(k)})}
        \right|S_n
    \right],\qquad k=1,\ldots,n.
\]
 {Define $\Phi(y):=\frac{\mathcal D_{\alpha-1,\nu}g(y)}{g(y)}+\frac{y}{c\alpha}$ for $y\in\{g>0\}$.} Averaging over $k$ and using $n^{-1}\sum_{k=1}^nS_n^{(k)}=cS_n$, we obtain
\begin{align*}
    \frac{\mathcal D_{\alpha-1,\nu}f_n(S_n)}{f_n(S_n)}
      +\frac{S_n}{\alpha}
=\mathbb E\left[
        \left.  \frac1n\sum_{k=1}^n
        \Phi\bigl(S_n^{(k)}\bigr)\right|S_n
    \right].
\end{align*}
By \eqref{eq-score-mean} and $\mathbb E[S_n^{(k)}]=0$, we have $\mathbb E\bigl[\Phi(S_n^{(k)})\bigr]=0$, and $\mathbb{E}[|\Phi(S_n^{(k)})|^2]<\infty$ by \eqref{eq-I-alpha-c-g}.
Thus  {\eqref{eq-I-alpha-E},} the conditional Jensen inequality and the variance drop inequality \cite{Hoe48} (see also
\cite[Theorem 3]{Tos16-1}) yield
\begin{align*}
    I_\alpha(S_n\mid Z)  &\leq
    \mathbb{E}\left[\left|\frac1n\sum_{k=1}^n
        \Phi\bigl(S_n^{(k)}\bigr) \right|^2\right]
    \leq \frac{n-1}{n}\, I_{\alpha,c}(S_n^{(1)}\mid c^{1/\alpha}Z)
    \\ &=
    c^{1-2(1-1/\alpha)} I_\alpha(S_{n-1}\mid Z)
    =
    \left(\frac{n-1}{n}\right)^{(2-\alpha)/\alpha} I_\alpha(S_{n-1}\mid Z).
\end{align*}
Here the scalar variance drop inequality is applied to each coordinate of $\Phi$. This proves \eqref{eq-monotonicity-Tn}. Iterating \eqref{eq-monotonicity-Tn} gives \eqref{eq-I-alpha-n}.

 {(Proof of \eqref{eq-decay-fRFI}.)} Fix $n\ge1$ and $t>0$, and set $a:=e^{-t}\in(0,1)$. Then
$S_n(t)=a^{1/\alpha}S_n+(1-a)^{1/\alpha}Z$,
where $Z$ is independent of $S_n$. Let $f_n(\cdot,t)$ denote the density of $S_n(t)$; it is strictly positive because $\rho_\alpha$ is. By \eqref{eq-I-alpha-n} and \eqref{eq-zero-set}, $\mathcal D_{\alpha-1,\nu}f_n=0$ almost everywhere on $\{f_n=0\}$. We apply Lemma \ref{lem-projection} twice, first with $U=a^{1/\alpha}S_n$ and then with $U=(1-a)^{1/\alpha}Z$. By the homogeneity of $\mathcal D_{\alpha-1,\nu}$, we obtain
\begin{align*}
    \frac{\mathcal D_{\alpha-1,\nu}f_n(S_n(t),t)}{f_n(S_n(t),t)}
    &=
    a^{1/\alpha-1}\,
    \mathbb E\left[  \left.
        \frac{\mathcal D_{\alpha-1,\nu}f_n(S_n)} {f_n(S_n)}
        \right|S_n(t)
    \right],
    \\
    \frac{\mathcal D_{\alpha-1,\nu}f_n(S_n(t),t)}  {f_n(S_n(t),t)}
    &= (1-a)^{1/\alpha-1}\,
    \mathbb E\left[ \left.
        \frac{\mathcal D_{\alpha-1,\nu}\rho_\alpha(Z)}{\rho_\alpha(Z)}
        \right|S_n(t)
    \right].
\end{align*}
We multiply these identities by $a$ and $1-a$, respectively, add them, and use $S_n(t)=\mathbb{E}[a^{1/\alpha}S_n+(1-a)^{1/\alpha}Z\mid S_n(t)]$. Since $\mathcal D_{\alpha-1,\nu}\rho_\alpha(Z)/\rho_\alpha(Z)+Z/\alpha=0$ by \eqref{eq:frac linear score}, this gives
\begin{align*}
\frac{ \mathcal D_{\alpha-1,\nu}f_n(S_n(t),t)}{f_n(S_n(t),t)}
 +\frac{S_n(t)}{\alpha} =
    a^{1/\alpha}\,  \mathbb E\left[
        \left.
        \frac{\mathcal D_{\alpha-1,\nu}f_n(S_n)} {f_n(S_n)}
        +\frac{S_n}{\alpha}
        \right|S_n(t)
    \right].
\end{align*}
Therefore, \eqref{eq-I-alpha-E} and the conditional Jensen inequality give
\[
    I_\alpha(S_n(t)\mid Z)
    \leq
    a^{2/\alpha}I_\alpha(S_n\mid Z)
    = e^{-2t/\alpha}I_\alpha(S_n\mid Z).
\]
Combining this with \eqref{eq-I-alpha-n} proves \eqref{eq-decay-fRFI}.
\end{proof}
\begin{remark}
Formally setting $\alpha=2$ in \eqref{eq-monotonicity-Tn} makes the coefficient equal to $1$. The argument then yields only monotonicity along normalized sums, with no decay rate in $n$.
Quantitative Gaussian Fisher information rates require additional input, such as the Poincar\'e inequality used in \cite{ABBN04, JB04} or the finite fourth moment condition used in \cite{BCG14-1}.
\end{remark}
\section{Proofs of the main results}\label{Pthm}

\subsection{Proof of Theorem \ref{main}}\label{sec-proof-main}
Throughout this subsection, the hypotheses of Theorem \ref{main} are in force, and $\mu:=S_\alpha(\nu)$. By \textbf{Assumption}~\ref{assinfi}(i), the law $\mu_n = \mathcal L(S_n)$ has a density $f_n\in W^{1,1}(\mathbb{R}^d)$. For $t>0$, let $f_n(\cdot,t)$ denote the density of $S_n(t)$ defined in \eqref{eq-Snt}.  {With $a:=e^{-t}$, the density $f_n(\cdot,t)$ is the convolution of the density of $a^{1/\alpha}S_n$ with $\rho_{\alpha,1-a}$.} The function $(x,t)\mapsto f_n(x,t)$ is smooth on $\mathbb{R}^d\times(0,\infty)$  {(see the proof of Lemma \ref{lem-domination})} and solves the Fokker--Planck equation \eqref{eq-FP}. Set
\[
V_n(x,t)
:=
\frac{\mathcal{D}_{\alpha-1,\nu} f_n(x,t)}
     {f_n(x,t)}
+\frac{x}{\alpha}.
\]
By \eqref{eq-div-D}, equation \eqref{eq-FP} reads
\begin{equation}\label{eq-FP-div}
\frac{\partial f_n(x,t)}{\partial t}
=
\nabla\cdot\bigl(f_n(x,t)V_n(x,t)\bigr).
\end{equation}
 {By the two-sided estimate \cite[Theorem 1.1, (1.8)]{CZ18}, there is a constant $C_0\ge1$ such that
\begin{align}\label{posi}
C_0^{-1}(1+|x|)^{-d-\alpha}\le \rho_\alpha(x)\le C_0(1+|x|)^{-d-\alpha}, \qquad x\in\mathbb{R}^d.
\end{align}
The following lemma bounds $\partial f_n/\partial u$ by an integrable function. It justifies differentiating $H_{n,1}$ under the integral sign.

\begin{lemma}\label{lem-domination}
Suppose that the hypotheses of Theorem \ref{main} hold. Let $n\in\mathbb{N}$ and $0<s<t$. Then there is a constant $C_{n,s,t}<\infty$ such that, for all $u\in[s,t]$ and $x\in\mathbb{R}^d$,
\begin{align}
\left|\log\frac{f_n(x,u)}{\rho_\alpha(x)}\right|&\le C_{n,s,t}\bigl(1+\log(1+|x|)\bigr),\label{eq-log-ratio}\\
\left|\frac{\partial f_n(x,u)}{\partial u}\right|&\le C_{n,s,t}\,\mathbb{E}\Bigl[(1+|S_n|)\bigl(1+|x-e^{-u/\alpha}S_n|\bigr)^{1-d-\alpha}\Bigr],\label{eq-dt-bound}
\end{align}
and
\begin{equation}\label{eq-dt-int}
\int_{\mathbb{R}^d}\left|\frac{\partial f_n(x,u)}{\partial u}\right|\bigl(1+\log(1+|x|)\bigr)\,\dd x\le C_{n,s,t}.
\end{equation}
Consequently,
\begin{equation}\label{eq-dH1}
H_{n,1}(t)-H_{n,1}(s)
=
\int_s^t\int_{\mathbb{R}^d}
\log\frac{f_n(x,u)}{\rho_\alpha(x)}\,
\frac{\partial f_n(x,u)}{\partial u}
\,\dd x\,\dd u,
\end{equation}
where the double integral converges absolutely.
\end{lemma}
\begin{proof}
We use the following consequences of the hypotheses. By \textbf{Assumption} \ref{assump-DoA-d}, $\mathbb{E}[|S_n|^p]<\infty$ for every $p\in(1,\alpha)$. By \textbf{Assumption} \ref{spec}, the bounds \eqref{eq-score-bdd} and \eqref{posi} hold. Throughout the proof, $u\in[s,t]$, $a:=e^{-u}$ and $c:=1-a$, so that $c$ ranges over a compact subset of $(0,1)$. The letter $C$ denotes a constant that depends only on $n$, $s$, $t$, $d$, $\alpha$ and $\nu$.

(Bounds on the stable densities.) Recall that $\rho_{\alpha,c}(z)=c^{-d/\alpha}\rho_\alpha(c^{-1/\alpha}z)$. By \eqref{posi},
\begin{equation}\label{eq-rho-c}
C^{-1}(1+|z|)^{-d-\alpha}\le \rho_{\alpha,c}(z)\le C(1+|z|)^{-d-\alpha},\qquad z\in\mathbb{R}^d.
\end{equation}
The modulus of $\widehat{\rho_\alpha}(\lambda)$ equals $\exp\bigl(-\int_{\mathbb{S}^{d-1}}|\langle\lambda,\theta\rangle|^\alpha\,\nu(\dd\theta)\bigr)$, which is at most $e^{-|\lambda|^\alpha/C}$ by \textbf{Assumption} \ref{spec}. Hence $\rho_\alpha$ is smooth, and so is $(c,z)\mapsto\rho_{\alpha,c}(z)$ on $(0,\infty)\times\mathbb{R}^d$. Differentiating the scaling relation gives
\[
\nabla\rho_{\alpha,c}(z)=c^{-(d+1)/\alpha}(\nabla\rho_\alpha)(c^{-1/\alpha}z),\qquad
\frac{\partial\rho_{\alpha,c}(z)}{\partial c}=-\frac{1}{\alpha c}\Bigl(d\,\rho_{\alpha,c}(z)+\langle z,\nabla\rho_{\alpha,c}(z)\rangle\Bigr).
\]
By \eqref{eq-score-bdd}, $|\nabla\rho_{\alpha,c}(z)|\le C\rho_{\alpha,c}(z)$. Together with \eqref{eq-rho-c}, this yields
\begin{equation}\label{eq-rho-c-der}
|\nabla\rho_{\alpha,c}(z)|\le C(1+|z|)^{-d-\alpha},\qquad
\left|\frac{\partial\rho_{\alpha,c}(z)}{\partial c}\right|\le C(1+|z|)^{1-d-\alpha}.
\end{equation}

(Proof of \eqref{eq-log-ratio}.) By \eqref{eq-Snt}, $f_n(x,u)=\mathbb{E}\bigl[\rho_{\alpha,c}(x-a^{1/\alpha}S_n)\bigr]$. Hence $f_n(x,u)\le C$ by \eqref{eq-rho-c}, and the lower bound in \eqref{posi} gives $\log\frac{f_n(x,u)}{\rho_\alpha(x)}\le C\bigl(1+\log(1+|x|)\bigr)$. Choose $M>0$ such that $\mathbb{P}(|S_n|\le M)\ge\frac12$. Since $a\le1$, \eqref{eq-rho-c} gives
\[
f_n(x,u)\ge\tfrac12\inf_{|y|\le M}\rho_{\alpha,c}(x-y)\ge C^{-1}(1+M+|x|)^{-d-\alpha}\ge C^{-1}(1+|x|)^{-d-\alpha}.
\]
With the upper bound in \eqref{posi}, this shows that $f_n(x,u)/\rho_\alpha(x)\ge C^{-1}$.

(Proof of \eqref{eq-dt-bound}.) For $y\in\mathbb{R}^d$, put $z:=x-a^{1/\alpha}y$. Since $\frac{\dd c}{\dd u}=a$ and $\frac{\partial z}{\partial u}=\frac{1}{\alpha}a^{1/\alpha}y$, the chain rule gives
\[
\frac{\partial}{\partial u}\,\rho_{\alpha,c}(x-a^{1/\alpha}y)
=a\,\frac{\partial\rho_{\alpha,c}}{\partial c}(z)+\frac{a^{1/\alpha}}{\alpha}\langle y,\nabla\rho_{\alpha,c}(z)\rangle .
\]
By \eqref{eq-rho-c-der} and $1+|y|+|z|\le(1+|y|)(1+|z|)$, the modulus of the right-hand side is at most
$C(1+|y|)(1+|z|)^{1-d-\alpha}\le C(1+|y|)$. Since $\mathbb{E}[|S_n|]<\infty$, we may differentiate $f_n(x,u)=\mathbb{E}[\rho_{\alpha,c}(x-a^{1/\alpha}S_n)]$ under the expectation, and \eqref{eq-dt-bound} follows.

(Proof of \eqref{eq-dt-int}.) Since $\alpha>1$, the function $v\mapsto(1+|v|)^{1-d-\alpha}\bigl(1+\log(1+|v|)\bigr)$ is integrable on $\mathbb{R}^d$. Using $\log(1+|v+w|)\le\log(1+|v|)+\log(1+|w|)$, we get, for every $w\in\mathbb{R}^d$,
\[
\int_{\mathbb{R}^d}(1+|x-w|)^{1-d-\alpha}\bigl(1+\log(1+|x|)\bigr)\,\dd x\le C\bigl(1+\log(1+|w|)\bigr).
\]
We apply this with $w=e^{-u/\alpha}S_n$, so that $|w|\le|S_n|$. By \eqref{eq-dt-bound} and the Tonelli theorem, the left-hand side of \eqref{eq-dt-int} is at most
$C\,\mathbb{E}\bigl[(1+|S_n|)\bigl(1+\log(1+|S_n|)\bigr)\bigr]$. This expectation is finite because $\mathbb{E}[|S_n|^p]<\infty$ for some $p>1$.

(Proof of \eqref{eq-dH1}.) Put $\Lambda_n(x,u):=\log\frac{f_n(x,u)}{\rho_\alpha(x)}$, so that $H_{n,1}(u)=\int_{\mathbb{R}^d}f_n(x,u)\Lambda_n(x,u)\,\dd x$. This integral converges absolutely by \eqref{eq-log-ratio}, because $\mathbb{E}[\log(1+|S_n(u)|)]<\infty$. For fixed $x$, the function $u\mapsto f_n(x,u)\Lambda_n(x,u)$ is continuously differentiable on $(0,\infty)$ with derivative $\bigl(1+\Lambda_n(x,u)\bigr)\frac{\partial f_n(x,u)}{\partial u}$. We integrate this derivative over $u\in[s,t]$ and then over $x\in\mathbb{R}^d$. By \eqref{eq-log-ratio} and \eqref{eq-dt-int}, the Fubini theorem applies and gives
\[
H_{n,1}(t)-H_{n,1}(s)=\int_s^t\int_{\mathbb{R}^d}\Bigl(1+\log\frac{f_n(x,u)}{\rho_\alpha(x)}\Bigr)\frac{\partial f_n(x,u)}{\partial u}\,\dd x\,\dd u .
\]
By \eqref{eq-dt-int} and the Fubini theorem,
\[
\int_s^t\int_{\mathbb{R}^d}\frac{\partial f_n(x,u)}{\partial u}\,\dd x\,\dd u=\int_{\mathbb{R}^d}\bigl(f_n(x,t)-f_n(x,s)\bigr)\,\dd x=0 .
\]
Subtracting this identity proves \eqref{eq-dH1}.
\end{proof}}

\begin{proof}[Proof of Theorem \ref{main}]
 {(Estimate of $H_{n,1}(t)$.)} Let $n\in\mathbb{N}$ and $t>0$. Since $\mathcal{L}(S_n(t))=\mathcal{L}(Y_t^{\mu_n})$, the entropy--cost inequality \eqref{eq-inverse-Talagrand} with $\mu_0=\mu_n$ and the Wasserstein estimate \eqref{eq-convergence-w-beta-d} yield
\begin{equation}\label{eq-decay-H1}
H_{n,1}(t) \leq \frac{C}{(\min \{t,1\})^{2/\alpha}}\, W_2(\mu_n, \mu)^2\le \frac{C\,W_2(\mu_1,\mu)^2}{(\min \{t,1\})^{2/\alpha}}\,n^{1-2/\alpha}.
\end{equation}

 {(Entropy dissipation.)} Fix $n\ge3$. For $u>0$, define
\[
D_n(u):=\int_{\mathbb{R}^d}
f_n(x,u)
\left(
\frac{\nabla f_n(x,u)}{f_n(x,u)}
-
\frac{\nabla\rho_\alpha(x)}{\rho_\alpha(x)}
\right)\cdot
V_n(x,u)
\,\dd x.
\]
 {By \eqref{eq-I-alpha-E}, $\int_{\mathbb{R}^d}f_n(x,u)|V_n(x,u)|^2\,\dd x=I_\alpha(S_n(u)\mid Z)$. The Cauchy--Schwarz inequality, \eqref{eq-FI-vs-relativeFI}, \eqref{eq-FI-unif} and \eqref{eq-decay-fRFI} therefore show that the integral defining $D_n(u)$ converges absolutely and that}
\begin{align}\label{eq-Cauchy-Schwartz}
|D_n(u)|
\leq I(S_n(u)\mid Z)^{1/2}\, I_\alpha(S_n(u)\mid Z)^{1/2}
\le C_1\, n^{1/2-1/\alpha}e^{-u/\alpha},
\end{align}
where
 {\[
C_1:=\Bigl(2^{1+2/\alpha}\max\Bigl\{\sup_{m\ge3}I(S_m),\,I(Z)\Bigr\}+c_Z\Bigr)^{1/2}I_\alpha(S_1\mid Z)^{1/2}<\infty .
\]}
 {We claim that, for every $u>0$,
\begin{equation}\label{eq-dissipation}
\int_{\mathbb{R}^d}
\log\frac{f_n(x,u)}{\rho_\alpha(x)}\,
\frac{\partial f_n(x,u)}{\partial u}
\,\dd x=-D_n(u).
\end{equation}
Fix $u>0$. We apply Lemma \ref{lem-domination} on the interval $[u/2,2u]$ and write $C_{n,u}$ for its constant. By \eqref{eq-log-ratio} and \eqref{eq-dt-int}, the integral in \eqref{eq-dissipation} converges absolutely.}
We insert \eqref{eq-FP-div} and integrate by parts over the ball
$B_R:=\{x\in\mathbb{R}^d:|x|<R\}$. This gives
\begin{equation}\label{eq-IBP}
\begin{aligned}
-\int_{B_R}
\log\frac{f_n(x,u)}{\rho_\alpha(x)}\,
\nabla\cdot\bigl(f_n(x,u)V_n(x,u)\bigr)
\,\dd x
=&
\int_{B_R}
f_n(x,u)
\left(
\frac{\nabla f_n(x,u)}{f_n(x,u)}
-
\frac{\nabla\rho_\alpha(x)}{\rho_\alpha(x)}
\right)
\cdot V_n(x,u)
\,\dd x
\\
&-
\int_{|x|=R}
f_n(x,u)
\log\frac{f_n(x,u)}{\rho_\alpha(x)}\,
V_n(x,u)\cdot\mathbf{n}(x)
\,\dd S(x),
\end{aligned}
\end{equation}
where $\mathbf{n}(x):=x/|x|$ is the outward unit normal vector to $\partial B_R$ and $\dd S$ denotes the surface measure on $\partial B_R$.

We next show that the boundary term in \eqref{eq-IBP} vanishes along a suitable sequence of radii.  {By \eqref{eq-log-ratio}, the Cauchy--Schwarz inequality and \eqref{eq-decay-fRFI},
\begin{align*}
&\int_{\mathbb{R}^d}
f_n(x,u)
\left|\log\frac{f_n(x,u)}{\rho_\alpha(x)}\right|
|V_n(x,u)|
\,\dd x
\\
&\qquad\le
C_{n,u}\,
\Bigl(\mathbb{E}\bigl[\bigl(1+\log(1+|S_n(u)|)\bigr)^2\bigr]\Bigr)^{1/2}
I_\alpha(S_n(u)\mid Z)^{1/2}
<
\infty.
\end{align*}
The expectation is finite because $\mathbb{E}[|S_n(u)|]<\infty$.} In polar coordinates, the left-hand side equals $\int_0^\infty h(r)\,\dd r$, where
\[
h(r)
:=
\int_{|x|=r}
f_n(x,u)
\left|\log\frac{f_n(x,u)}{\rho_\alpha(x)}\right|
|V_n(x,u)|
\,\dd S(x)
\ge 0.
\]
Since $\int_0^\infty h(r)\,\dd r<\infty$,
there exists a sequence $(R_k)_{k\ge1}$ with $\lim_{k\to\infty}R_k=\infty$ and $\lim_{k\to\infty}h(R_k)=0$. The modulus of the boundary term in \eqref{eq-IBP} with $R=R_k$ is at most $h(R_k)$.  {We take $R=R_k$ in \eqref{eq-IBP} and compute the limit $\lim_{k\to\infty}$ of both sides. The first integral on the right-hand side converges to $D_n(u)$ by dominated convergence and \eqref{eq-Cauchy-Schwartz}. By \eqref{eq-FP-div} and the absolute convergence noted above, the left-hand side converges to the negative of the left-hand side of \eqref{eq-dissipation}. This proves \eqref{eq-dissipation}.}

 {(Estimate of $H_{n,2}(t)$.) Let $0<s<t$. By \eqref{eq-dH1}, \eqref{eq-dissipation} and \eqref{eq-Cauchy-Schwartz},
\begin{equation}\label{eq-H-s-t}
H_{n,1}(s)-H_{n,1}(t)=\int_s^tD_n(u)\,\dd u\le C_1\,n^{1/2-1/\alpha}\int_s^te^{-u/\alpha}\,\dd u.
\end{equation}
By \eqref{eq-Snt}, $\lim_{s\downarrow0}S_n(s)=S_n$ almost surely, so $\lim_{s\downarrow0}\mathcal{L}(S_n(s))=\mu_n$ weakly. The relative entropy is lower semicontinuous in its first argument with respect to weak convergence \cite[Lemma 6.2.13]{DZ98}. Hence $\Ent(S_n\mid Z)\le\liminf_{s\downarrow0}H_{n,1}(s)$. Taking $\liminf_{s\downarrow0}$ in \eqref{eq-H-s-t}, we obtain}
\begin{equation}\label{eq-H-2-n}
H_{n,2}(t)=\Ent(S_n\mid Z)-H_{n,1}(t)\le \alpha\, C_1\, n^{1/2-1/\alpha}\bigl(1-e^{-t/\alpha}\bigr)\le C_1\, n^{1/2-1/\alpha}\,t.
\end{equation}

 {(Optimization in $t$.)} Let $n\ge3$ and \(t \in (0,1]\). By \eqref{decomposition}, \eqref{eq-decay-H1} and \eqref{eq-H-2-n},
\begin{equation*}
\Ent(S_n \mid Z) = H_{n,1}(t) + H_{n,2}(t)
\le C  n^{1/2 - 1/\alpha} \left( t^{-2/\alpha} n^{1/2 - 1/\alpha} + t \right).
\end{equation*}
The first term in the bracket decreases in $t$ and the second one increases. We balance them by choosing $t = t_n := n^{-\frac{2-\alpha}{2(\alpha+2)}}\in(0,1)$, which yields
\begin{equation*}
	\Ent(S_n \mid Z) \le 2C n^{-\frac{(2-\alpha)(\alpha+1)}{\alpha(\alpha+2)}},\qquad n\ge3.
\end{equation*}

 {(The cases $n=1$ and $n=2$.) It remains to show that $\Ent(S_n\mid Z)<\infty$ for $n\in\{1,2\}$. Since $f_n\in W^{1,1}(\mathbb{R}^d)$, the Gagliardo--Nirenberg--Sobolev inequality gives $f_n\in L^{d/(d-1)}(\mathbb{R}^d)$ if $d\ge2$, and $f_n$ is bounded if $d=1$. In both cases, $\int_{\mathbb{R}^d}f_n(x)\max\{\log f_n(x),0\}\,\dd x<\infty$. By \eqref{posi}, $-\log\rho_\alpha(x)\le\log C_0+(d+\alpha)\log(1+|x|)$, and $\mathbb{E}[\log(1+|S_n|)]<\infty$. Therefore
\[
\Ent(S_n\mid Z)=\int_{\mathbb{R}^d}f_n(x)\log\frac{f_n(x)}{\rho_\alpha(x)}\,\dd x<\infty .\qedhere
\]}
\end{proof}

\subsection{Proof of Proposition \ref{main2}}\label{sec-proof-main2}
 {The proof relies on the following coupling with a Pareto-type random vector. For $d=1$, the construction goes back to Major \cite{Maj78} and is used in \cite{JS05}.

\begin{lemma}\label{lem-Pareto}
Let $\nu$ be a probability measure on $\mathbb{S}^{d-1}$, and let $\alpha,a,\gamma,r_0\in(0,\infty)$ and $K_0\in[0,\infty)$. Let $Y$ be a random vector in $\mathbb{R}^d$ such that, for every $r\ge r_0$ and $B \in \mathscr{B}\left(\mathbb{S}^{d-1}\right)$,
\begin{equation}\label{eq-tail-Y}
\mathbb{P}\left(|Y| \geqslant r, \frac{Y}{|Y|} \in B\right)=\int_B \frac{a+e(r, \theta)}{r^\alpha} \,\nu(\rm{d} \theta),
\end{equation}
where $e(r,\cdot)$ is measurable and $\sup_{\theta\in\mathbb{S}^{d-1}}|e(r,\theta)|\le K_0r^{-\gamma}$. Let $\Theta$ be a random vector with law $\nu$, and let $T_0$ be a random variable independent of $\Theta$ with $\mathbb{P}(T_0>r)=\min\{ar^{-\alpha},1\}$ for $r>0$. Then, for every $\beta\ge1$ with $\beta(1-\gamma)<\alpha$,
\[
W_\beta\bigl(\mathcal{L}(Y),\mathcal{L}(T_0\Theta)\bigr)<\infty.
\]
\end{lemma}
\begin{proof}
Suppose that \eqref{eq-tail-Y} holds for $r\ge r_0$ and that $\beta\ge1$ satisfies $\beta(1-\gamma)<\alpha$. Enlarging $r_0$, we may assume that $K_0r_0^{-\gamma}\le a/2$ and $3a\le 2r_0^{\alpha}$. Set $G(r,\theta):=(a+e(r,\theta))r^{-\alpha}$. Then
\begin{equation}\label{eq-G-bounds}
\frac{a}{2r^{\alpha}}\le G(r,\theta)\le\frac{3a}{2r^{\alpha}}\le1,\qquad r\ge r_0,\ \theta\in\mathbb{S}^{d-1}.
\end{equation}

(Conditional radial law.) Let $m$ be the finite measure on $[r_0,\infty)\times\mathbb{S}^{d-1}$ given by $m(D\times B):=\mathbb{P}(|Y|\in D,\,Y/|Y|\in B)$. By \eqref{eq-tail-Y} with $r=r_0$, its marginal on $\mathbb{S}^{d-1}$ is $G(r_0,\theta)\,\nu(\dd\theta)$. By the disintegration theorem, there is a probability kernel $Q_0$ from $\mathbb{S}^{d-1}$ to $[r_0,\infty)$ such that $m(\dd r,\dd\theta)=Q_0(\theta,\dd r)\,G(r_0,\theta)\,\nu(\dd\theta)$. Define the probability kernel
\[
Q(\theta,\cdot):=G(r_0,\theta)\,Q_0(\theta,\cdot)+\bigl(1-G(r_0,\theta)\bigr)\delta_0
\]
from $\mathbb{S}^{d-1}$ to $\{0\}\cup[r_0,\infty)$, where $\delta_0$ is the Dirac measure at $0$. For each fixed $r\ge r_0$, \eqref{eq-tail-Y} gives $Q(\theta,[r,\infty))=G(r,\theta)$ for $\nu$-almost every $\theta$. Hence there is a $\nu$-null set $N\subset\mathbb{S}^{d-1}$ such that this identity holds for all $\theta\notin N$ and all $r$ in the countable set $\{r_0\}\cup(\mathbb{Q}\cap[r_0,\infty))$. Since $r\mapsto Q(\theta,[r,\infty))$ is nonincreasing, approximating $r$ by such radii from below and from above gives
\begin{equation}\label{eq-Q-bounds}
\frac{a-K_0r^{-\gamma}}{r^{\alpha}}\le Q(\theta,(r,\infty))\le Q(\theta,[r,\infty))\le \frac{a+K_0r^{-\gamma}}{r^{\alpha}},\qquad r\ge r_0,\ \theta\notin N.
\end{equation}

(Construction of the coupling.) Let $\Theta\sim\nu$, let $U$ be uniformly distributed on $(0,1)$, let $Y'$ have law $\mathcal{L}(Y\mid |Y|<r_0)$, and let $\Theta$, $U$, $Y'$ be independent. If $\mathbb{P}(|Y|<r_0)=0$, we set $Y':=0$. Define
\[
T:=\inf\{r\ge0:\ Q(\Theta,[0,r])\ge U\},\qquad T_0:=\left(\frac{a}{1-U}\right)^{1/\alpha}.
\]
Then $T_0$ is independent of $\Theta$ and $\mathbb{P}(T_0>r)=\min\{ar^{-\alpha},1\}$. The conditional law of $T$ given $\Theta$ is $Q(\Theta,\cdot)$. Hence $\mathbb{P}(T\in D,\Theta\in B)=m(D\times B)$ for Borel sets $D\subset[r_0,\infty)$ and $B\subset\mathbb{S}^{d-1}$, and $\mathbb{P}(T=0)=\mathbb{P}(|Y|<r_0)$. Define $Y^*:=T\Theta$ on $\{T>0\}$ and $Y^*:=Y'$ on $\{T=0\}$. For every Borel set $E\subset\mathbb{R}^d$,
\[
\mathbb{P}(Y^*\in E)=\mathbb{P}(Y\in E,\,|Y|\ge r_0)+\mathbb{P}(|Y|<r_0)\,\mathbb{P}(Y'\in E)=\mathbb{P}(Y\in E).
\]
Thus $(Y^*,T_0\Theta)$ is a coupling of $\mathcal{L}(Y)$ and $\mathcal{L}(T_0\Theta)$.

(Estimate of the cost.) We work on the event $\{\Theta\notin N\}$, which has probability one. On $\{T>0\}$, the definition of $T$ gives $Q(\Theta,(T,\infty))\le 1-U\le Q(\Theta,[T,\infty))$. By \eqref{eq-Q-bounds}, there is a random variable $e_*$ with $|e_*|\le K_0T^{-\gamma}\le a/2$ such that $1-U=(a+e_*)T^{-\alpha}$. Hence $T_0=T(1+e_*/a)^{-1/\alpha}$. By the mean value theorem, $|1-(1+s)^{-1/\alpha}|\le\frac{2^{1+1/\alpha}}{\alpha}|s|$ for $s\ge-\frac12$. Therefore
\[
|Y^*-T_0\Theta|=|T-T_0|\le\frac{2^{1+1/\alpha}K_0}{\alpha a}\,T^{1-\gamma}\qquad\text{on }\{T>0\}.
\]
On $\{T=0\}$, we have $U\le Q(\Theta,\{0\})=1-G(r_0,\Theta)$. By \eqref{eq-G-bounds}, $1-U\ge\frac{a}{2}r_0^{-\alpha}$, so $T_0\le 2^{1/\alpha}r_0$. Since $|Y'|<r_0$, we get $|Y^*-T_0\Theta|\le(1+2^{1/\alpha})r_0$ on $\{T=0\}$. Consequently,
\[
W_\beta\bigl(\mathcal{L}(Y),\mathcal{L}(T_0\Theta)\bigr)^\beta\le\mathbb{E}[|Y^*-T_0\Theta|^\beta]
\le C\Bigl(1+\mathbb{E}\bigl[|Y|^{\beta(1-\gamma)}\mathbf{1}_{\{|Y|\ge r_0\}}\bigr]\Bigr).
\]
By \eqref{eq-G-bounds}, $\mathbb{P}(|Y|\ge r)\le\frac{3a}{2}r^{-\alpha}$ for $r\ge r_0$. Since $\beta(1-\gamma)<\alpha$, the last expectation is finite.
\end{proof}}

\begin{proof}[Proof of Proposition \ref{main2}]
 {Suppose that $X_1$ satisfies \textbf{Assumption} \ref{assump-DoA-d}, that $\nu$ satisfies \textbf{Assumption} \ref{spec} and \textbf{Assumption} \ref{asy}, and that $\beta$ is as in the statement. In both cases $\beta\in(\alpha,2]$ and $\beta(1-\gamma)<\alpha$. Let $\Theta\sim\nu$ and let $T_0$ be independent of $\Theta$ with $\mathbb{P}(T_0>r)=\min\{Ar^{-\alpha},1\}$.

(Proof of \eqref{high}.) By \textbf{Assumption} \ref{assump-DoA-d}, Lemma \ref{lem-Pareto} applies to $Y=X_1$ with $a=A$, $e=\epsilon$, $K_0=K$ and $r_0=1$. Hence $W_\beta(\mathcal{L}(X_1),\mathcal{L}(T_0\Theta))<\infty$. Since $S_1=(X_1-\mathbb{E}[X_1])/\sigma$, a translation and a scaling give
\[
W_\beta\bigl(\mathcal{L}(S_1),\mathcal{L}(\sigma^{-1}T_0\Theta)\bigr)\le\sigma^{-1}\Bigl(W_\beta\bigl(\mathcal{L}(X_1),\mathcal{L}(T_0\Theta)\bigr)+|\mathbb{E}[X_1]|\Bigr)<\infty.
\]
By \eqref{sigma-def}, $\mathbb{P}(\sigma^{-1}T_0>r)=\min\{\frac{d_\alpha}{\alpha}r^{-\alpha},1\}$.}

Let $Z\sim S_\alpha(\nu)$. Under \textbf{Assumption} \ref{spec} and \textbf{Assumption} \ref{asy}, the density expansion in \cite[Theorem 2.1]{Zai06}  {can be integrated over cones. It yields constants $r_1\ge1$ and $C<\infty$ and a measurable function $R$ such that, for all $r\ge r_1$ and} $B \in \mathscr{B}\left(\mathbb{S}^{d-1}\right)$,
\begin{align*}
\mathbb{P}\left(|Z|\ge r,\frac{Z}{|Z|}\in B\right)
=\int_{B}\left(\frac{d_{\alpha}}{\alpha r^{\alpha}}+R(r,\theta)\right)\,\nu(\rm{d}\theta),
\qquad |R(r,\theta)|\leq Cr^{-2\alpha}.
\end{align*}
 {Thus Lemma \ref{lem-Pareto} applies to $Y=Z$ with $a=d_\alpha/\alpha$, $e(r,\theta)=r^\alpha R(r,\theta)$, $\gamma=\alpha$ and $r_0=r_1$; note that $\beta(1-\alpha)<0<\alpha$. Hence $W_{\beta}(S_\alpha(\nu),\mathcal{L}(\sigma^{-1}T_0\Theta))<\infty$.} The triangle inequality for $W_\beta$ now gives \eqref{high}.

 {(Proof of \eqref{eq-convergence-w-beta-d-1}.) Let $(U,V)$ be a coupling of $S_1$ and $Z$ with $\mathbb{E}[|U-V|^\beta]<\infty$, and let $(U_i,V_i)$, $i=1,\ldots,n$, be independent copies of $(U,V)$. As in the proof of Lemma \ref{lem-W2-d}, the vectors $U_i-V_i$ are independent and centered, and $n^{-1/\alpha}\sum_{i=1}^n(U_i-V_i)$ is the difference of a copy of $S_n$ and a copy of $Z$. Since $1\le\beta\le2$, the von Bahr--Esseen inequality \cite{vBE65}, applied to each coordinate, gives
\[
W_\beta\bigl(\mathcal{L}(S_n),S_\alpha(\nu)\bigr)^\beta
\le n^{-\beta/\alpha}\,\mathbb{E}\left[\left|\sum_{i=1}^n(U_i-V_i)\right|^\beta\right]
\le 2d^{1+\beta/2}\,n^{1-\beta/\alpha}\,\mathbb{E}[|U-V|^\beta] .
\]
Taking the infimum over all such couplings and using \eqref{high}, we obtain \eqref{eq-convergence-w-beta-d-1} with the constant
\[
C=(2d^{1+\beta/2})^{1/\beta}\,W_\beta\bigl(\mathcal{L}(S_1),S_\alpha(\nu)\bigr).\qedhere
\]}
\end{proof}

\section{Example: the multivariate Linnik distribution}\label{example}

In this section we show that the multivariate Linnik distribution \cite{And92,LT10}, which is not stable, satisfies the hypotheses of Theorem \ref{main}. In particular, the intersection of the domain of strong normal attraction of $S_\alpha(\nu)$ and the domain of the $\alpha$-fractional relative Fisher information contains non-stable distributions.

Recall the Fourier transform $\widehat f$ from Section \ref{AM}. The inverse Fourier transform is normalized by
\begin{equation*}
    h^\vee(x)
    :=\frac{1}{(2\pi)^d}\int_{\mathbb R^d}e^{\rm{i}\langle x,\lambda\rangle}h(\lambda)\,\dd\lambda,\qquad h\in L^1(\mathbb{R}^d),
\end{equation*}
 {and both transforms are extended to tempered distributions by duality.}

Let $\nu_0$ be the rotationally invariant spectral measure normalized so that
\[
    \int_{\mathbb{S}^{d-1}}
    |\langle \lambda,\theta\rangle|^\alpha\,
    \nu_0(\mathrm{d}\theta)
    =
    |\lambda|^\alpha,
    \quad \lambda\in\mathbb R^d.
\]
The density $\rho_\alpha$ of $S_\alpha(\nu_0)$ satisfies $\widehat{\rho_\alpha}(\lambda)=e^{-|\lambda|^\alpha}$.  {Since \textbf{Assumption} \ref{assump-DoA-d} requires $\nu(\mathbb{S}^{d-1})=1$, we apply Theorem \ref{main} with the normalized measure $\nu_0/\nu_0(\mathbb S^{d-1})$; see Proposition \ref{prop:linnik-example}.}
Let $p_\alpha$ denote the density of the rotationally invariant $d$-dimensional Linnik distribution, which is characterized by
\[
    \widehat{p_\alpha}(\lambda)
    =
    \frac{1}{1+|\lambda|^\alpha},
    \quad \lambda\in\mathbb{R}^d.
\]
In the notation of \cite{LT10}, $p_\alpha=p_{\alpha,1,d}$.  {If $X$ has density $p_\alpha$ and $X_1,X_2,\ldots$ are independent copies of $X$, then $\mathbb{E}[X]=0$ and the characteristic function of $n^{-1/\alpha}\sum_{i=1}^nX_i$ is $(1+|\lambda|^\alpha/n)^{-n}$, and $\lim_{n\to\infty}(1+|\lambda|^\alpha/n)^{-n}=e^{-|\lambda|^\alpha}$. Hence $\lim_{n\to\infty}\mathcal{L}\bigl(n^{-1/\alpha}\sum_{i=1}^nX_i\bigr)=S_\alpha(\nu_0)$ weakly.} For $d=1$, the finiteness of the $\alpha$-fractional relative Fisher information of the Linnik distribution was proved in \cite[Appendix]{Tos16-1}. In the remainder of this section, we assume that $d\geq2$.

We first give an elementary Fourier kernel estimate. It is a special case of the standard kernel estimates for symbols; see, for example, \cite[Chapter 7, Section 2]{Tay96}. We include the proof in order to keep track of the behavior at both zero and infinity. The proof rescales each dyadic frequency annulus to a fixed annulus. The derivative bounds below give uniform bounds on the rescaled functions and their derivatives, which allows repeated integration by parts with constants independent of the scale.  {In this section, $\omega$ denotes a point of the rescaled frequency annulus.}

\begin{lemma}\label{lem:dyadic-kernel}
Let $a\in C^\infty(\mathbb R^d\setminus\{0\})$ be a complex-valued function.
\begin{enumerate}
\item[(i)]
Suppose that $a(\lambda)=0$ for $|\lambda|\leq 1/2$ and that, for some $s\in\mathbb{R}$ and every multi-index $\beta$, there is a constant $C_\beta$ with
\begin{equation}\label{decay-1}
     |\partial^\beta a(\lambda)|
    \leq C_\beta |\lambda|^{s-|\beta|},
    \quad |\lambda|\geq 1/2.
\end{equation}
 {Then the tempered distribution $a^\vee$ coincides on $\mathbb{R}^d\setminus\{0\}$ with a continuous function, again denoted by $a^\vee$.} There exists a constant $C>0$ such that, for $0<|x|\leq1$,
\begin{align}\label{dyadic-near-zero}
    |a^\vee(x)|
    \leq C
    \begin{cases}
        |x|^{-d-s}, & d+s>0,\\
        \log(2/|x|), & d+s=0,\\
        1, & d+s<0.
    \end{cases}
\end{align}
Moreover, for every $N>0$, there exists a constant $C_{N}>0$ such that
\begin{align}\label{dyadic-high-fast}
    |a^\vee(x)|\leq C_N|x|^{-N},
    \quad |x|\geq1.
\end{align}

\item[(ii)]
Suppose that $a(\lambda)=0$ for $|\lambda|\geq2$ and that, for some $\varkappa>-d$ and every multi-index $\beta$, there is a constant $C_\beta$ with
\begin{equation}\label{decay-2}
    |\partial^\beta a(\lambda)|
    \leq C_\beta |\lambda|^{\varkappa-|\beta|},
    \quad 0<|\lambda|\leq2.
\end{equation}
 {Then $a\in L^1(\mathbb{R}^d)$,} and there exists a constant $C>0$ such that
\begin{align}\label{dyadic-low-tail}
    |a^\vee(x)|
    \leq C|x|^{-d-\varkappa},
    \quad |x|\geq1.
\end{align}
\end{enumerate}
\end{lemma}
\begin{proof}
Choose a function $\varphi_0\in C_c^\infty(\mathbb R^d\setminus\{0\})$, that is, a smooth function with compact support $\operatorname{supp}\varphi_0$ in $\mathbb R^d\setminus\{0\}$, such that
\[
    \operatorname{supp}\varphi_0
    \subset\{\lambda:\tfrac12\le|\lambda|\le2\},
    \qquad
    \sum_{k\in\mathbb Z}\varphi_0(2^{-k}\lambda)=1,
    \quad \lambda\neq0.
\]

 {(Proof of (i).)} Suppose that $a$ vanishes on $\{|\lambda|\le1/2\}$ and satisfies \eqref{decay-1}. Define
\[
    a_k(\lambda)=\varphi_0(2^{-k}\lambda)a(\lambda).
\]
Then $a_k=0$ for $k\leqslant-2$, and hence
\begin{equation*}\label{a-high-decomp}
    a(\lambda)=a_{-1}(\lambda)+\sum_{k\ge0}a_k(\lambda).
\end{equation*}
 {The series converges in the sense of tempered distributions.} The term $a_{-1}$ is smooth and compactly supported, so $a_{-1}^\vee$ is a Schwartz function. It is therefore enough to estimate the sum over $k\ge0$.

For $k\ge0$, set
\[
    b_k(\omega)=2^{-ks}\varphi_0(\omega)a(2^k\omega).
\]
Every $b_k$ is supported in $\{\frac12\le|\omega|\le2\}$. For every multi-index $\beta$, the Leibniz rule gives
\[
    \partial^\beta b_k(\omega) =
    2^{-ks}
    \sum_{\beta'\leq\beta}
    \binom{\beta}{\beta'}
    \partial^{\beta-\beta'}\varphi_0(\omega)
    2^{k|\beta'|}
    \partial^{\beta'} a(2^k\omega).
\]
On the support of $\varphi_0$, we have $2^{k-1}\leqslant|2^k\omega|\leqslant2^{k+1}$. Hence \eqref{decay-1} gives $
    |\partial^{\beta'} a(2^k\omega)|
    \leq
    C_{\beta'} 2^{k(s-|\beta'|)}.$ 
Therefore,
\begin{align*}
    \sup_{k\geq 0} \|\partial^\beta b_k\|_{L^1} <\infty,
\end{align*}
for every multi-index $\beta$. In particular, for every fixed nonnegative integer $L$,
\begin{align}\label{bk-uniform-derivatives}
    \sup_{k\geq0}
    \sum_{|\beta|\leq2L}
    \|\partial^\beta b_k\|_{L^1}<\infty.
\end{align}

Let $L\in\mathbb N_0$, and let
$\Delta_\omega
    :=
    \sum_{j=1}^d \partial_{\omega_j}^2$
denote the Laplacian with respect to the variable $\omega$.
Since
\[
    (1-\Delta_\omega)^L e^{\rm{i}\langle y,\omega\rangle}
    =
    (1+|y|^2)^L e^{\rm{i}\langle y,\omega\rangle},
\]
integration by parts, together with \eqref{bk-uniform-derivatives}, yields
\[
    b_k^\vee(y)
    = \frac{1}{(2\pi)^d} \int_{\mathbb R^d}
    e^{\rm{i}\langle y,\omega\rangle}b_k(\omega)\,\dd\omega=
    \frac{1}{(2\pi)^d(1+|y|^2)^L}
    \int_{\mathbb R^d}  e^{\rm{i}\langle y,\omega\rangle}(1-\Delta_\omega)^L b_k(\omega)\,\dd\omega.
\]
Therefore,
\[
    |b_k^\vee(y)|
    \leq C_L(1+|y|^2)^{-L}
    \leq C_L(1+|y|)^{-2L},
    \quad y\in\mathbb R^d,
\]
where $C_L$ is independent of $k$.
By the change of variables $\lambda=2^k\omega$,
\[
    a_k^\vee(x)=
    \frac{1}{(2\pi)^d} \int_{\mathbb R^d} e^{\rm{i}\langle x,\lambda\rangle}\varphi_0(2^{-k}\lambda)a(\lambda)\,\dd\lambda=2^{k(d+s)}
    \frac{1}{(2\pi)^d} \int_{\mathbb R^d} e^{\rm{i}\langle 2^kx,\omega\rangle} b_k(\omega)\,\dd\omega= 2^{k(d+s)}b_k^\vee(2^kx).
\]
 {If $2L>d+s$, the series $\sum_{k\ge0}a_k^\vee(x)$ therefore converges locally uniformly on $\mathbb{R}^d\setminus\{0\}$. Its sum is continuous and coincides there with the distribution $a^\vee-a_{-1}^\vee$.} Thus
\begin{equation}\label{eq-dyadic-sum}
    |a^\vee(x)-a_{-1}^\vee(x)| \leq
    C_L\sum_{k\geq 0} 2^{k(d+s)} (1+2^k|x|)^{-2L},\qquad x\ne0.
\end{equation}
Let $0<|x|\leq1$, and choose $k_x\geq0$ so that
\[
    2^{k_x}|x|\leq1<2^{k_x+1}|x|.
\]
For $0\leq k\leq k_x$, since $(1+2^k|x|)^{-2L}\leq1$, we have
\[
   \sum_{k=0}^{k_x}2^{k(d+s)}(1+2^k|x|)^{-2L}\leq \sum_{k=0}^{k_x}2^{k(d+s)}
    \leq C
    \begin{cases}
        |x|^{-d-s}, & d+s>0,\\
        \log(2/|x|), & d+s=0,\\
        1, & d+s<0.
    \end{cases}
\]
For $k>k_x$, we choose $2L>d+s$ and obtain
\begin{align*}
    \sum_{k>k_x}
    2^{k(d+s)}(1+2^k|x|)^{-2L}
    \leq |x|^{-2L}\sum_{k>k_x}2^{k(d+s-2L)}\leq
    C|x|^{-d-s}.
\end{align*}
If $d+s\le0$, the last quantity is bounded on $0<|x|\le1$. Since $a_{-1}^\vee$ is bounded, this proves \eqref{dyadic-near-zero}.

For $|x|\geq 1$, fix $N>0$ and choose $L$ such that $2L>\max\{d+s,N\}$. Then \eqref{eq-dyadic-sum} gives
\begin{align*}
    |a^\vee(x)-a_{-1}^\vee(x)|\leq C_L|x|^{-2L}
    \sum_{k\geq0}2^{k(d+s-2L)}
    \leq C_N|x|^{-N}.
\end{align*}
Since $a_{-1}^\vee$ is a Schwartz function, this proves \eqref{dyadic-high-fast}.

 {(Proof of (ii).)} Suppose that $a$ vanishes on $\{|\lambda|\ge2\}$ and satisfies \eqref{decay-2} with $\varkappa>-d$.  {Then $|a(\lambda)|\le C|\lambda|^{\varkappa}$ on $\{0<|\lambda|\le2\}$, so $a\in L^1(\mathbb{R}^d)$.} With the same definition of $a_k$, the support assumption gives
\begin{equation*}\label{a-low-decomp}
    a(\lambda)=a_1(\lambda)+\sum_{k\le0}a_k(\lambda).
\end{equation*}
Again, $a_1$ is smooth and compactly supported, so $a_1^\vee$ is a Schwartz function. For $k\le0$, define
\[
    b_k(\omega)=2^{-k\varkappa}\varphi_0(\omega)a(2^k\omega).
\]
As in the proof of \eqref{bk-uniform-derivatives}, \eqref{decay-2} implies, for every multi-index $\beta$,
\[
    \sup_{k\leq0}
    \|\partial^\beta b_k\|_{L^1}<\infty.
\]
Hence, for every nonnegative integer $L$,
\[
    |b_k^\vee(y)|
    \leq C_L(1+|y|)^{-2L},
\]
uniformly in $k$. Since $a_k^\vee(x)=2^{k(d+\varkappa)}b_k^\vee(2^kx)$,
\[
    |a^\vee(x)-a_1^\vee(x)|
    \leq C_L \sum_{k\leq0}
    2^{k(d+\varkappa)}(1+2^k|x|)^{-2L}.
\]

Let $|x|\geq1$ and choose $k_x\leq0$ such that
\[
    2^{k_x}|x|\leq1<2^{k_x+1}|x|.
\]
Since $d+\varkappa>0$,
\[
    \sum_{k\leq k_x}2^{k(d+\varkappa)}
    \leq C|x|^{-d-\varkappa}.
\]
For $k>k_x$, choose $2L>d+\varkappa$ and obtain
\begin{align*}
    \sum_{k_x<k\leq0}
    2^{k(d+\varkappa)}(1+2^k|x|)^{-2L}
    \leq|x|^{-2L}
    \sum_{k>k_x}2^{k(d+\varkappa-2L)}
    \leq C|x|^{-d-\varkappa}.
\end{align*}
The Schwartz function $a_1^\vee$ decays faster than $|x|^{-d-\varkappa}$, so \eqref{dyadic-low-tail} follows.
\end{proof}

 We next derive the properties of the Linnik density that are needed below. Write $p_\alpha(x)=\ell_d(|x|)$, where $\ell_D$ denotes the radial profile of the Linnik density with the same index $\alpha$ in dimension $D$; this profile is denoted by $q_{\alpha,1,D}$ in \cite{LT10}.

\begin{lemma}\label{lem:linnik-density}
Let $d\ge2$ and $1<\alpha<2$. The density $p_\alpha$ is smooth and strictly positive on $\mathbb{R}^d\setminus\{0\}$. There exist constants $c_\infty>0$ and $0<c_1\le c_2<\infty$ such that
\begin{equation}\label{p-infinity}
\bigl|p_\alpha(x)-c_\infty|x|^{-d-\alpha}\bigr|\le c_2|x|^{-d-2\alpha},\qquad |x|\ge1,
\end{equation}
and
\begin{equation}\label{p-two-sided}
c_1\min\{|x|^{\alpha-d},|x|^{-d-\alpha}\}\le p_\alpha(x)\le c_2\min\{|x|^{\alpha-d},|x|^{-d-\alpha}\},\qquad x\ne0.
\end{equation}
Moreover, $p_\alpha\in W^{1,1}(\mathbb{R}^d)$.
\end{lemma}
\begin{proof}
 The integral representation in \cite[Proposition 2.4]{LT10} shows that $p_\alpha$ is strictly positive and smooth on $\mathbb R^d\setminus\{0\}$. The expansion at infinity in \cite[Proposition 3.4]{LT10} gives \eqref{p-infinity}. Since $\alpha<d$, \cite[Corollary 3.10]{LT10} shows that $\lim_{|x|\to0}|x|^{d-\alpha}p_\alpha(x)$ exists in $(0,\infty)$. These two facts, the continuity and the positivity of $p_\alpha$ on $\mathbb{R}^d\setminus\{0\}$ give \eqref{p-two-sided}.

It remains to prove that $p_\alpha\in W^{1,1}(\mathbb{R}^d)$. The derivative identity \cite[(2.8)]{LT10} reads
\[
    \ell_d^{\,\prime}(r)
    =-2\pi r\, \ell_{d+2}(r),\qquad r>0.
\]
Since $p_\alpha$ is radial,
\begin{align*}
    \int_{\mathbb R^d\setminus\{0\}}|\nabla p_\alpha(x)|\,\dd x=
    |\mathbb S^{d-1}|\int_0^\infty
    |\ell_d^{\,\prime}(r)|r^{d-1}\,\dd r =
    2\pi|\mathbb S^{d-1}|\int_0^\infty \ell_{d+2}(r)r^d\,\dd r.
\end{align*}
 {By \eqref{p-two-sided} in dimension $d+2$, the integrand $\ell_{d+2}(r)r^d$ is bounded by a constant multiple of $r^{\alpha-2}$ for $0<r\le1$ and of $r^{-2-\alpha}$ for $r\ge1$. Both functions are integrable on the respective ranges because $1<\alpha<2$. Hence the classical gradient of $p_\alpha$ on $\mathbb{R}^d\setminus\{0\}$ is integrable. Since $d\ge2$ and $p_\alpha(x)\le c_2|x|^{\alpha-d}$ near the origin, a standard cutoff argument shows that this classical gradient is the weak gradient of $p_\alpha$ on $\mathbb{R}^d$.}
\end{proof}

The next lemma contains the main estimate needed for $I_\alpha(X\mid Z)$.
\begin{lemma}\label{lem:linnik-kernel}
 {Let $d\ge2$ and $1<\alpha<2$.} Define the vector-valued function
\[
    g_\alpha(x)
    :=\mathcal D_{\alpha-1,\nu_0}p_\alpha(x)
      +\frac{x}{\alpha}p_\alpha(x),\qquad x\in\mathbb{R}^d.
\]
 {Then $g_\alpha\in L^1(\mathbb{R}^d)$, and} there exists a constant $C>0$ such that,  {for almost every $x$,}
\begin{equation}\label{g-alpha-zero}
    |g_\alpha(x)|\leq  C|x|^{1-d},
    \quad 0<|x|\leq1,
\end{equation}
and
\begin{equation}\label{g-alpha-infinity}
    |g_\alpha(x)| \leq C|x|^{1-d-2\alpha},
    \quad |x|\geq1.
\end{equation}
\end{lemma}

\begin{proof}
 {By Lemma \ref{lem:linnik-density}, $p_\alpha\in W^{1,1}(\mathbb{R}^d)$ and $\int_{\mathbb{R}^d}|x|p_\alpha(x)\,\dd x<\infty$. Hence $g_\alpha\in L^1(\mathbb{R}^d)$ by \eqref{eq-D-L1}.}

 {(Fourier representation.)}
Since $\nu_0$ is symmetric, the term containing $\tan\frac{\pi\alpha}{2}$ in \eqref{eq-D-Fourier} vanishes.  {The normalization of $\nu_0$ gives $\int_{\mathbb{S}^{d-1}}|\langle\lambda,\theta\rangle|^{\alpha-2}\langle\lambda,\theta\rangle\theta\,\nu_0(\dd\theta)=\frac1\alpha\nabla|\lambda|^\alpha=\lambda|\lambda|^{\alpha-2}$.}
Since the Fourier transform of $xp_\alpha(x)$ is $\rm{i}\nabla\widehat{p_\alpha}$,
a direct calculation gives
\begin{align*}
    \widehat{g_\alpha}(\lambda)=
    \rm{i}\lambda|\lambda|^{\alpha-2}\,
    \widehat{p_\alpha}(\lambda)
    +\frac{\rm{i}}{\alpha}\nabla\widehat{p_\alpha}(\lambda)
    =\frac{\rm{i}\lambda|\lambda|^{2\alpha-2}}
    {(1+|\lambda|^\alpha)^2}.
\end{align*}
 {Since $g_\alpha\in L^1(\mathbb{R}^d)$, it coincides almost everywhere on $\mathbb{R}^d\setminus\{0\}$ with the inverse Fourier transform of the right-hand side.} It is enough to estimate, for $j=1,\ldots,d$, the inverse Fourier transform of
\[
    m_j(\lambda):=\frac{\rm{i}\lambda_j|\lambda|^{2\alpha-2}}{(1+|\lambda|^\alpha)^2}
    =\frac{\rm{i}\lambda_j|\lambda|^{-2}}{(1+|\lambda|^{-\alpha})^2},\qquad\lambda\ne0.
\]
Choose a radial cutoff function $\chi\in C_c^\infty(\mathbb R^d)$ satisfying
$\chi(\lambda)=1$ for $|\lambda|\le1$ and
$\chi(\lambda)=0$ for $|\lambda|\ge2$.
We use the decomposition
$m_j=\chi m_j+(1-\chi)m_j$.

 {(Derivative estimates.)
Let $\delta\in\{-\alpha,\alpha\}$ and let $\beta$ be a nonzero multi-index. By the Fa\`a di Bruno formula, $\partial^\beta(1+|\lambda|^\delta)^{-2}$ is a finite linear combination of terms of the form
\[
(1+|\lambda|^\delta)^{-2-\ell}\prod_{i=1}^{\ell}\partial^{\beta^{(i)}}|\lambda|^\delta ,
\]
where $1\le\ell\le|\beta|$ and $\beta^{(1)},\ldots,\beta^{(\ell)}$ are nonzero multi-indices with $\beta^{(1)}+\cdots+\beta^{(\ell)}=\beta$. Since $|\lambda|^\delta$ is homogeneous of degree $\delta$, we have
$|\partial^{\beta'}|\lambda|^\delta|
\leqslant C_{\beta'}|\lambda|^{\delta-|\beta'|}$. Using $t^\ell\le(1+t)^{2+\ell}$ for $t\ge0$, we obtain
\[
\left|\partial^\beta(1+|\lambda|^\delta)^{-2}\right|
\leqslant
C_\beta\sum_{\ell=1}^{|\beta|}
\frac{|\lambda|^{\ell\delta}}{(1+|\lambda|^\delta)^{2+\ell}}\,
|\lambda|^{-|\beta|}\le C_\beta|\lambda|^{-|\beta|},\qquad\lambda\ne0.
\]
The functions $\lambda_j|\lambda|^{-2}$ and $\lambda_j|\lambda|^{2\alpha-2}$ are homogeneous of degrees $-1$ and $2\alpha-1$. The Leibniz rule and the two expressions for $m_j$ therefore give, for every multi-index $\beta$,
\[
    |\partial^\beta m_j(\lambda)|\leqslant
    C_\beta\min\bigl\{|\lambda|^{-1-|\beta|},\,|\lambda|^{2\alpha-1-|\beta|}\bigr\},
    \qquad \lambda\ne0.
\]}
All derivatives of $\chi$ of positive order are bounded and supported in $\{1\leqslant|\lambda|\leqslant2\}$. Another application of the
Leibniz rule shows that $(1-\chi)m_j$ satisfies \eqref{decay-1} with $s=-1$ and that $\chi m_j$ satisfies \eqref{decay-2} with $\varkappa=2\alpha-1$.

 {(Estimates for the inverse Fourier transforms.)}
 {Since $d\ge2$, we have $d+s=d-1>0$.} Lemma \ref{lem:dyadic-kernel}(i) applied to $(1-\chi)m_j$ gives
\[
    |((1-\chi)m_j)^\vee(x)|
    \leqslant C|x|^{1-d},
    \qquad 0<|x|\leqslant1,
\]
and, for every $N>0$,
\[
    |((1-\chi)m_j)^\vee(x)|
    \leqslant C_N|x|^{-N},
    \qquad |x|\geqslant1.
\]
Since $\chi m_j\in L^1(\mathbb R^d)$, its inverse Fourier transform is bounded. Moreover, Lemma~\ref{lem:dyadic-kernel}(ii) applied to
$\chi m_j$ yields
\[
    |(\chi m_j)^\vee(x)|
    \leqslant C|x|^{1-d-2\alpha},
    \qquad |x|\geqslant1.
\]
Combining these estimates with $N=d+2\alpha-1$, and using $1\le|x|^{1-d}$ for $0<|x|\le1$, we obtain
\[
    |m_j^\vee(x)|
    \leqslant
    \begin{cases}
        C|x|^{1-d}, & 0<|x|\leqslant1,\\
        C|x|^{1-d-2\alpha}, & |x|\geqslant1.
    \end{cases}
\]
Summing over $j=1,\ldots,d$ proves
\eqref{g-alpha-zero} and \eqref{g-alpha-infinity}.
\end{proof}

We now verify the hypotheses of Theorem \ref{main}.

\begin{proposition}\label{prop:linnik-example}
Let  {$d\ge2$ and} $1<\alpha<2$, let $X$ have density $p_\alpha$, and let $Z\sim S_\alpha(\nu_0)$.  {The following assertions hold.}
\begin{enumerate}
\item[(i)] The random vector $X$ satisfies \textbf{Assumption} \ref{assump-DoA-d} with $\gamma=\alpha$, where $\nu$ is the normalized surface measure $\nu_0/\nu_0(\mathbb{S}^{d-1})$.
\item[(ii)]  {We have $p_\alpha\in W^{1,1}(\mathbb{R}^d)$ and $I_\alpha(X\mid Z)<\infty$. With $\nu$ as in (i), $X$ satisfies \textbf{Assumption} \ref{assinfi}.}
\item[(iii)]  {$W_2(\mathcal{L}(X),S_\alpha(\nu_0))<\infty$.}
\end{enumerate}
 {Consequently, Theorem \ref{main} applies with $\nu=\nu_0/\nu_0(\mathbb{S}^{d-1})$. If $X_1,X_2,\ldots$ are independent copies of $X$, there is a constant $C$ such that, for every $n\in\mathbb{N}$,
\[
\Ent\Bigl(n^{-1/\alpha}\sum_{i=1}^nX_i\Bigm| Z\Bigr)\le Cn^{-\frac{(2-\alpha)(\alpha+1)}{\alpha(\alpha+2)}} .
\]}
\end{proposition}

\begin{proof}
 {(Proof of (i).) Let $\bar\nu_0:=\nu_0/\nu_0(\mathbb{S}^{d-1})$ be the normalized surface measure. Since $p_\alpha$ is radial, for $r>0$ and $B\in\mathscr{B}(\mathbb{S}^{d-1})$,
\[
\mathbb{P}\left(|X|\ge r,\frac{X}{|X|}\in B\right)=\bar\nu_0(B)\,|\mathbb{S}^{d-1}|\int_r^\infty\ell_d(u)u^{d-1}\,\dd u .
\]
Set $A:=c_\infty|\mathbb{S}^{d-1}|/\alpha$ and $\epsilon(r):=r^\alpha\,\mathbb{P}(|X|\ge r)-A$. By \eqref{p-infinity}, $|\epsilon(r)|\le Cr^{-\alpha}$ for $r\ge1$, and $|\epsilon(r)|\le A+1$ for $0<r<1$. Thus \textbf{Assumption} \ref{assump-DoA-d} holds with $\gamma=\alpha$.

(Proof of (ii).) The density $p_\alpha$ belongs to $W^{1,1}(\mathbb{R}^d)$ by Lemma \ref{lem:linnik-density}, and $X$ has a finite first moment by \eqref{p-two-sided}. Since $p_\alpha>0$ almost everywhere, the definition \eqref{eq-I-alpha-def} gives
\[
    I_\alpha(X\mid Z)
    =\int_{\mathbb R^d}\frac{|g_\alpha(x)|^2}{p_\alpha(x)}\,\dd x.
\]
By \eqref{g-alpha-zero} and the lower bound in \eqref{p-two-sided},
\begin{align*}
    \int_{0<|x|\le 1}
    \frac{|g_\alpha(x)|^2}{p_\alpha(x)}\,\dd x
    \le C\int_0^{1}
      r^{2(1-d)}\,r^{d-\alpha}\,r^{d-1}\,\dd r
      =C\int_0^{1}r^{1-\alpha}\,\dd r
    <\infty.
\end{align*}
By \eqref{g-alpha-infinity} and the lower bound in \eqref{p-two-sided},
\begin{align*}
    \int_{|x|\ge 1}
    \frac{|g_\alpha(x)|^2}{p_\alpha(x)}\,\dd x
    \le C\int_{1}^\infty
      r^{2(1-d-2\alpha)}\,r^{d+\alpha}\,r^{d-1}\,\dd r=C\int_{1}^\infty r^{1-3\alpha}\,\dd r
    <\infty.
\end{align*}
Hence $I_\alpha(X\mid Z)<\infty$.

 {It remains to verify \textbf{Assumption} \ref{assinfi}(ii) for $\nu=\bar\nu_0$. Put $m:=\nu_0(\mathbb{S}^{d-1})$, let $\sigma$ be given by \eqref{sigma-def}, and let $\bar Z\sim S_\alpha(\bar\nu_0)$, so that $m^{1/\alpha}\bar Z\sim S_\alpha(\nu_0)$. By \cite[Theorem 5]{CNXL24}, $\sigma^{-1}n^{-1/\alpha}\sum_{i=1}^nX_i$ converges weakly to $S_\alpha(\bar\nu_0)$. On the other hand, $n^{-1/\alpha}\sum_{i=1}^nX_i$ converges weakly to $S_\alpha(\nu_0)$. Hence $\sigma=m^{1/\alpha}$. Let $f_\sigma(x):=\sigma^dp_\alpha(\sigma x)$ be the density of $X/\sigma$. Since $\mathcal{D}_{\alpha-1,\bar\nu_0}=m^{-1}\mathcal{D}_{\alpha-1,\nu_0}$ and $\mathcal{D}_{\alpha-1,\nu_0}$ is homogeneous of degree $\alpha-1$,
\[
\mathcal{D}_{\alpha-1,\bar\nu_0}f_\sigma(x)+\frac{x}{\alpha}f_\sigma(x)=\sigma^{d-1}g_\alpha(\sigma x),\qquad x\in\mathbb{R}^d .
\]
A change of variables gives $I_\alpha(X/\sigma\mid\bar Z)=\sigma^{-2}I_\alpha(X\mid Z)<\infty$, where the left-hand side is defined with $\mathcal{D}_{\alpha-1,\bar\nu_0}$.}

(Proof of (iii).) The density of $\bar\nu_0$ with respect to $\dd\theta$ is constant. Hence \textbf{Assumption} \ref{spec} and \textbf{Assumption} \ref{asy} hold. Since $\gamma=\alpha>1-\frac{\alpha}{2}$, Corollary \ref{cor-W2} gives $W_2(\mathcal{L}(X/\sigma),S_\alpha(\bar\nu_0))<\infty$. Multiplying both random vectors by $\sigma=m^{1/\alpha}$ gives (iii).

(Proof of the consequence.) By (i)--(iii), the hypotheses of Theorem \ref{main} hold with $\nu=\bar\nu_0$. The relative entropy is invariant under the map $x\mapsto\sigma x$ applied to both arguments. Hence
\[
\Ent\Bigl(n^{-1/\alpha}\sum_{i=1}^nX_i\Bigm| Z\Bigr)=\Ent(S_n\mid\bar Z),
\]
and Theorem \ref{main} gives the bound.}
\end{proof}

\appendix
\section{Proof of Lemma \ref{lem-bdd-FI-d}}\label{AppA}
\setcounter{equation}{0} 
\renewcommand{\theequation}{A.\arabic{equation}}
 {Throughout this appendix, $\alpha \in (1,2)$ and $X_1$ satisfies \textbf{Assumption} \ref{assump-DoA-d} and \textbf{Assumption} \ref{assinfi}(i). We first establish the expansion of the characteristic function of $X_1$ at the origin. It is used in the proof of Lemma \ref{lem-A.1} to bound $|\mathbb{E}[e^{\rm{i}\langle\lambda,X_1\rangle}]|$ for small $|\lambda|$. For a law on $\mathbb{R}^d$ in the domain of attraction of a stable law of order $\alpha\ne1$, \cite[Corollary 1]{AD98} gives the leading term of this expansion along each fixed direction $\lambda/|\lambda|$, with a remainder $o(|\lambda|^{\alpha})$ in the case of normal attraction. Under \textbf{Assumption} \ref{assump-DoA-d}, Lemma \ref{lem-A.0} refines this to a remainder $O(|\lambda|^{\alpha+\gamma_0})$ that is uniform in the direction. The uniformity is used in the proof of Lemma \ref{lem-A.1}.

\begin{lemma}\label{lem-A.0}
Suppose that $X_1$ satisfies \textbf{Assumption} \ref{assump-DoA-d}, let $\sigma$ be given by \eqref{sigma-def}, and put $\gamma_0:=\min\{\gamma,(2-\alpha)/2\}$. Then there exists a constant $C<\infty$ such that, for all $\lambda\in\mathbb{R}^d$ with $|\lambda|\le1$,
\begin{equation}\label{eq-chf-expansion}
\left|\mathbb{E}\left[e^{\rm{i}\langle\lambda,X_1-\mathbb{E}[X_1]\rangle}\right]-1+\sigma^\alpha\int_{\mathbb{S}^{d-1}}\psi_\alpha(\langle\lambda,\theta\rangle)\,\nu(\dd\theta)\right|\le C|\lambda|^{\alpha+\gamma_0}.
\end{equation}
\end{lemma}
\begin{proof}
Suppose that $X_1$ satisfies \textbf{Assumption} \ref{assump-DoA-d}. Then $\mathbb{E}[|X_1|]<\infty$, and $|\epsilon(r,\theta)|\le K\min\{r^{-\gamma_0},1\}$ because $\gamma_0\le\gamma$. By \textbf{Assumption} \ref{assump-DoA-d} and a monotone class argument, for every bounded measurable $h:\mathbb{S}^{d-1}\to\mathbb{C}$ and every $r>0$,
\begin{equation}\label{eq-polar}
\mathbb{E}\left[h\Bigl(\frac{X_1}{|X_1|}\Bigr)\mathbf{1}_{\{|X_1|\ge r\}}\right]=\int_{\mathbb{S}^{d-1}}h(\theta)\,\frac{A+\epsilon(r,\theta)}{r^\alpha}\,\nu(\dd\theta).
\end{equation}
Fix $\lambda$ with $|\lambda|\le1$. For $x\ne0$ and $\theta:=x/|x|$,
\[
e^{\rm{i}\langle\lambda,x\rangle}-1-\rm{i}\langle\lambda,x\rangle=\int_0^\infty\mathbf{1}_{\{|x|\ge r\}}\,\rm{i}\langle\lambda,\theta\rangle\bigl(e^{\rm{i}r\langle\lambda,\theta\rangle}-1\bigr)\,\dd r .
\]
The modulus of the integrand is at most $2|\lambda|\mathbf{1}_{\{|x|\ge r\}}$, and $\mathbb{E}\bigl[\int_0^\infty\mathbf{1}_{\{|X_1|\ge r\}}\,\dd r\bigr]=\mathbb{E}[|X_1|]<\infty$. By the Fubini theorem and \eqref{eq-polar},
\[
\mathbb{E}\left[e^{\rm{i}\langle\lambda,X_1\rangle}-1-\rm{i}\langle\lambda,X_1\rangle\right]
=\int_0^\infty\int_{\mathbb{S}^{d-1}}\rm{i}\langle\lambda,\theta\rangle\bigl(e^{\rm{i}r\langle\lambda,\theta\rangle}-1\bigr)\frac{A+\epsilon(r,\theta)}{r^\alpha}\,\nu(\dd\theta)\,\dd r .
\]
An integration by parts, \eqref{eq-LK} and \eqref{sigma-def} give, for $b\in\mathbb{R}$,
\[
A\int_0^\infty\rm{i}b\bigl(e^{\rm{i}br}-1\bigr)r^{-\alpha}\,\dd r=A\alpha\int_0^\infty\frac{e^{\rm{i}br}-1-\rm{i}br}{r^{1+\alpha}}\,\dd r=-\sigma^\alpha\psi_\alpha(b).
\]
Hence the contribution of $A$ equals $-\sigma^\alpha\int_{\mathbb{S}^{d-1}}\psi_\alpha(\langle\lambda,\theta\rangle)\,\nu(\dd\theta)$. Since $|e^{\rm{i}r\langle\lambda,\theta\rangle}-1|\le\min\{|\lambda|r,2\}$ and $\alpha+\gamma_0<2$, the modulus of the contribution of $\epsilon$ is at most
\[
K|\lambda|\left(\int_0^1\frac{|\lambda|r}{r^{\alpha}}\,\dd r+\int_1^{1/|\lambda|}\frac{|\lambda|r}{r^{\alpha+\gamma_0}}\,\dd r+\int_{1/|\lambda|}^\infty\frac{2}{r^{\alpha+\gamma_0}}\,\dd r\right)
\le C\bigl(|\lambda|^2+|\lambda|^{\alpha+\gamma_0}\bigr)\le C|\lambda|^{\alpha+\gamma_0}.
\]
Thus $\mathbb{E}[e^{\rm{i}\langle\lambda,X_1\rangle}]=1+\rm{i}\langle\lambda,\mathbb{E}[X_1]\rangle-\sigma^\alpha\int_{\mathbb{S}^{d-1}}\psi_\alpha(\langle\lambda,\theta\rangle)\,\nu(\dd\theta)+\mathcal{E}(\lambda)$ with $|\mathcal{E}(\lambda)|\le C|\lambda|^{\alpha+\gamma_0}$. Multiplying by $e^{-\rm{i}\langle\lambda,\mathbb{E}[X_1]\rangle}=1-\rm{i}\langle\lambda,\mathbb{E}[X_1]\rangle+O(|\lambda|^2)$ and using $|\psi_\alpha(b)|\le C|b|^\alpha$, we obtain \eqref{eq-chf-expansion}.
\end{proof}

(Reduction to centered summands.) Replacing $X_i$ by $X_i-\mathbb{E}[X_i]$ changes neither $S_n$ nor the hypothesis $p\in W^{1,1}(\mathbb{R}^d)$ on the density $p$ of $X_1$. \textbf{Assumption} \ref{assump-DoA-d} is not invariant under translations, but it has the following consequences for the centered vector: there exist constants $0<c_*\le C_*<\infty$ and $r_*\ge1$ such that
\begin{equation}\label{eq-tail-centered}
\mathbb{P}\bigl(|X_1-\mathbb{E}[X_1]|>r\bigr)\le C_*r^{-\alpha}\quad\text{for }r>0,\qquad \mathbb{P}\bigl(|X_1-\mathbb{E}[X_1]|>r\bigr)\ge c_*r^{-\alpha}\quad\text{for }r\ge r_*.
\end{equation}
\emph{In the remainder of this appendix, $X_i$ denotes the centered vector, so that $\mathbb{E}[X_1]=0$, and $p$ denotes its density.} The only consequences of \textbf{Assumption} \ref{assump-DoA-d} used below are \eqref{eq-tail-centered}, Lemma \ref{lem-A.0}, and the fact that $\nu$ is not supported on a proper linear subspace of $\mathbb{R}^d$ (see the proof of Lemma \ref{lem-A.1}).}

For any $n_0\in\mathbb{N}$ such that $I(S_{n_0})<\infty$,  {we write $S_n$ as the sum of $(n_0/n)^{1/\alpha}S_{n_0}$ and an independent vector. Then} \eqref{eq-stam} and the scaling property give
\[
I(S_n)
\leqslant
\left(\frac{n}{n_0}\right)^{2/\alpha}I(S_{n_0})
<\infty,
\qquad n\geqslant n_0.
\]
It therefore suffices to establish a uniform bound for all sufficiently large $n$. Let $\delta_n:=\mathbb{P}\big(|X_1|>\sigma n^{1/\alpha}\big)$.  {By \eqref{eq-tail-centered}, there exist $c_1,c_{2}>0$ and $n_*\in\mathbb{N}$ such that
\begin{equation}\label{eq:delta-n}
		\frac{c_1}{n} \leq \delta_n \leq \frac{c_2}{n}\le\frac12,\qquad n\ge n_*.
\end{equation}
In what follows, $n\ge n_*$.} Define the scaled conditional densities
\[
\tilde{p}_n(x):= \frac{\sigma^{d}n^{d/\alpha}}{1-\delta_n}\, p(\sigma n^{1/\alpha}x)\mathbf{1}_{\{|x|\leq 1\}},
\qquad
\tilde{q}_n(x):= \frac{\sigma^{d}n^{d/\alpha}}{\delta_n}\, p(\sigma n^{1/\alpha}x)\mathbf{1}_{\{|x|> 1\}}.
\]
Their characteristic functions are
\begin{align*}
\tilde\phi_n(\lambda)&:=\int_{\mathbb{R}^d}\rm{e}^{\rm{i}\langle\lambda,x\rangle}\tilde{p}_n(x)\,\dd x
=\frac{1}{1-\delta_n}\int_{|x|\leq \sigma n^{1/\alpha}}\rm{e}^{\rm{i}\big\langle\lambda,\frac{x}{\sigma n^{1/\alpha}}\big\rangle}p(x)\,\dd x,\\ \tilde\psi_n(\lambda)&:=\int_{\mathbb{R}^d}\rm{e}^{\rm{i}\langle\lambda,x\rangle}\tilde{q}_n(x)\,\dd x
=\frac{1}{\delta_n}\int_{|x|>\sigma n^{1/\alpha}}\rm{e}^{\rm{i}\big\langle\lambda,\frac{x}{\sigma n^{1/\alpha}}\big\rangle}p(x)\,\dd x.
\end{align*}
Let $f_n$ be the density of $S_n=(X_1+\cdots+X_n)/(\sigma n^{1/\alpha})$. Since the density of $X_1/(\sigma n^{1/\alpha})$ is $(1-\delta_n)\tilde p_n+\delta_n\tilde q_n$, we have
\begin{equation}\label{eq-expansion-fn}
	f_n=\left(\left(1-\delta_n\right) \tilde{p}_n+\delta_n \tilde{q}_n\right)^{n\ast}=\sum_{k=0}^n\binom{n}{k}\left(1-\delta_n\right)^k \delta_n^{n-k}\, \tilde{p}_n^{k\ast} \ast \tilde{q}_n^{(n-k)\ast},
\end{equation}
 {where a factor with exponent $0\ast$ is omitted.}
Set $\tilde{b}_n:=\int_{\mathbb{R}^d}x \tilde{p}_n(x)\,\dd x$. Then the shifted density
$r_n(x):=\tilde p_n(x+\tilde{b}_n)$ has mean zero, and its characteristic function is $\phi_n(\lambda):=\rm{e}^{-\rm{i}\langle\lambda,\tilde{b}_n\rangle}\tilde{\phi}_n(\lambda)$.

 {Our proof of the uniform bound $\sup_{n\ge n_0}I(S_n)<\infty$ in Lemma \ref{lem-bdd-FI-d} follows the strategy of the proof of \cite[Lemma 8.1]{BCG14-2}, given in \cite[Sections 7 and 8]{BCG14-2}, where the case $d=1$ is treated and the proof is written for $I(X_1)<\infty$. Lemmas \ref{lem-A.1}, \ref{lem-A.2}, \ref{lem-A.3}, \ref{lem-large-k} and \ref{lem-small-k} below are multidimensional versions of \cite[Lemma 7.2, Lemma 7.1, Corollary 7.3, Lemma 8.3 and Lemma 8.2]{BCG14-2}, respectively. The passage to $d\ge2$ requires three new ingredients: the expansion of the characteristic function of $X_1$ at the origin in Lemma \ref{lem-A.0}, which gives the bound $|\mathbb{E}[e^{\rm{i}\langle\lambda,X_1\rangle}]|\le1-c_0|\lambda|^\alpha$ for small $|\lambda|$ used in Lemma \ref{lem-A.1}; weighted $L^2$ bounds on derivatives of $\phi_n^k$ of all orders (estimate \eqref{eq-A-3-2}), which are used to control $\|r_n^{k\ast}\|_{\mathrm{TV}}$ in $\mathbb{R}^d$; and the multivariate convolution estimate \eqref{eq-convolution-FI-d} of \cite{Bob22} in place of its one-dimensional version. Since we assume only $p\in W^{1,1}(\mathbb{R}^d)$, the total variation of the truncated densities is estimated directly (see \eqref{pn-TV}) rather than through $I(p)$.}

Lemma \ref{lem-A.1} bounds $|\phi_n|^k$, and Lemma \ref{lem-A.2} bounds the derivatives of $\phi_n$. Together they give the integral bounds on $\phi_n^k$ and its derivatives in Lemma \ref{lem-A.3}. Lemma \ref{lem-A.3} in turn yields the bound in Lemma \ref{lem-large-k} on $I(\tilde p_n^{k\ast} \ast \tilde q_n^{(n-k)\ast})$, uniform in $n$ and in $k\ge\eta n$.
For $k<\eta n$, Lemma \ref{lem-small-k} bounds the same quantity by $Cn^{2+2/\alpha}$.
Combining Lemma \ref{lem-large-k} and Lemma \ref{lem-small-k} with \eqref{eq-expansion-fn} yields the uniform bound for $I(f_n)$.
\begin{lemma}\label{lem-A.1}
	Let $\eta \in(0,1)$ be fixed. Then there exist positive constants $\varepsilon, c, C$ depending on $\eta$ such that,  {for all $n\ge n_*$,}
	\begin{equation*}
	\left|\phi_n(\lambda)\right|^k \leq C \mathrm{e}^{-c|\lambda|^\alpha}, \quad \text { for } |\lambda| \leq \varepsilon n^{1/\alpha},\quad \eta n\leq k\leq  n.
	\end{equation*}
\end{lemma}
\begin{proof}
	Let $\tilde{\phi}$ be the characteristic function of $X_1$.
	 {The measure $\nu$ is not supported on any proper linear subspace $H$ of $\mathbb R^d$. Otherwise, taking $B=\mathbb S^{d-1}\setminus H$ in \textbf{Assumption}~\ref{assump-DoA-d} would show that the uncentered vector lies in $H$ almost surely. This contradicts the existence of a density.} It follows that
$\int_{\mathbb S^{d-1}}
    |\langle u,\theta\rangle|^\alpha\,\nu(\dd\theta)>0$
for every $u\in\mathbb S^{d-1}$. By continuity and the compactness of $\mathbb S^{d-1}$,
\[
    c_\nu:=\inf_{|u|=1}
    \int_{\mathbb S^{d-1}}
    |\langle u,\theta\rangle|^\alpha\,\nu(\dd\theta)>0.
\]
 {Put $z:=\sigma^\alpha\int_{\mathbb{S}^{d-1}}\psi_\alpha(\langle\lambda,\theta\rangle)\,\nu(\dd\theta)$. Its real part is at least $\sigma^\alpha c_\nu|\lambda|^\alpha$, and $|z|\le C|\lambda|^\alpha$. Since $|1-z|^2=1-2\,\mathrm{Re}\,z+|z|^2$, we have $|1-z|\le1-\mathrm{Re}\,z+|z|^2/2$. Lemma \ref{lem-A.0} yields
\[
|\tilde{\phi}(\lambda)|\le 1-\sigma^\alpha c_\nu|\lambda|^\alpha+C|\lambda|^{2\alpha}+C|\lambda|^{\alpha+\gamma_0}
\]
for all sufficiently small $|\lambda|$. Hence there exist constants $c_0,\lambda_0>0$ such that}
	\begin{equation*}
	|\tilde{\phi}(\lambda)| \leq 1 - c_0|\lambda|^{\alpha}\le e^{-c_0|\lambda|^{\alpha}}, \quad |\lambda|\leq \lambda_0.
	\end{equation*}
	Fix $\varepsilon\in(0,\sigma\lambda_0]$  {and set $c_3:=c_0\sigma^{-\alpha}$}. For $|\lambda|\leq \varepsilon n^{1/\alpha}$,
	\begin{equation*}
		\Big|\tilde{\phi}\left(\frac{\lambda}{\sigma n^{1/\alpha}}\right)\Big| 
		\leq e^{-c_3|\lambda|^{\alpha}/n}.
	\end{equation*}
	Recall that
\begin{equation*}
	\tilde{\phi}_n(\lambda)=\frac{1}{1-\delta_n}\Big(\tilde{\phi}\left(\frac{\lambda}{\sigma n^{1/\alpha}}\right)-\delta_n\tilde{\psi}_n(\lambda)\Big).
\end{equation*}
Since $|\tilde{\psi}_n(\lambda)|\leq 1$, we obtain
\begin{equation*}
	|\tilde{\phi}_n(\lambda)|
	\leq \frac{1}{1-\delta_n}\Big(e^{-c_3|\lambda|^{\alpha}/n}+\delta_n\Big).
\end{equation*}
Since $\delta_n\le\frac12$, we have $\frac{1}{1-\delta_n}\leq 1+2\delta_n$.  {Put $c_4:=2+e^{c_3\varepsilon^\alpha}$.} By the elementary inequality $1+x\leq e^x$ and $|\lambda|^\alpha/n\le\varepsilon^\alpha$,
\begin{equation*}
\frac{1}{1-\delta_n}\left( e^{-c_3|\lambda|^{\alpha}/n}+\delta_n \right) 
\leq e^{2\delta_n}\left( e^{-c_3|\lambda|^{\alpha}/n} e^{\delta_n e^{c_3|\lambda|^{\alpha}/n}} \right)
\leq e^{-c_3|\lambda|^{\alpha}/n + c_4\delta_n}.
\end{equation*}
Combining this with \eqref{eq:delta-n} yields
\begin{equation}\label{eq:tildephi-n-bound}
	|\tilde{\phi}_n(\lambda)|
	\leq \exp\left(-\frac{c_3}{n}|\lambda|^{\alpha}+c_4\delta_n\right)
	\leq \exp\left(-\frac{c_3}{n}|\lambda|^{\alpha}+\frac{c_{2}c_{4}}{n}\right).
\end{equation}
For $\eta n\leqslant k\leqslant n$, raising both sides of \eqref{eq:tildephi-n-bound} to the $k$-th power gives
\begin{equation*}
	|\tilde{\phi}_n(\lambda)|^k
	\leq \exp\left(-k\frac{c_3}{n}|\lambda|^{\alpha}+k\frac{c_{2}c_{4}}{n}\right)
	\leq\exp\left(-\eta c_3|\lambda|^{\alpha}+c_{2}c_{4}\right)
	= Ce^{-c|\lambda|^{\alpha}}.
	\end{equation*} 
	Since $|\phi_n(\lambda)|=|\tilde{\phi}_n(\lambda)|$, the assertion follows with $C=e^{c_{2}c_{4}}$ and $c=\eta c_{3}$.
\end{proof}

Recall the multi-index notation from Section \ref{Sec-intro}. If $\phi(\lambda)=\mathbb{E}[e^{\rm{i}\langle\lambda, X\rangle}]$ is the characteristic function of a random vector $X$ with $\mathbb{E}[|X|^{|\beta|}]<\infty$, then
$ \partial^\beta\phi(\lambda)
= \rm{i}^{|\beta|}\,\mathbb{E}\!\left[X^\beta \rm{e}^{\rm{i}\langle\lambda, X\rangle}\right]$.
\begin{lemma}\label{lem-A.2}
	There exists a constant $C>0$ such that, for all $n\ge n_*$ and $\lambda\in \mathbb{R}^d$,
	\begin{equation}\label{eq-nablaphi-n}
		 \left|\nabla\phi_n(\lambda)\right| \leq C \frac{|\lambda|}{n}.
	\end{equation}
For every multi-index $\beta$ with $|\beta|\geq 2$, there exists a constant $C_\beta>0$ such that, for all $n\ge n_*$ and $\lambda\in \mathbb{R}^d$,
	\begin{equation} \label{eq-betaphi-n}
\left|\partial^\beta\phi_n(\lambda)\right| \leq  \frac{C_\beta}{n}.
\end{equation}
\end{lemma}
\begin{proof}
		Since $r_n$ has mean zero, $\nabla\phi_n(0)=0$. By the fundamental theorem of calculus,
		\begin{equation*}
			\nabla\phi_n(\lambda)-\nabla\phi_n(0)=\int_0^1 \nabla^2\phi_n(t\lambda) \lambda\, \dd t,
		\end{equation*}
		so that
		\begin{equation*}
			|\nabla\phi_n(\lambda)|\leq \sup_{\xi\in\mathbb{R}^d}\|\nabla^2\phi_n(\xi)\||\lambda|.
		\end{equation*}
		Therefore \eqref{eq-betaphi-n} implies \eqref{eq-nablaphi-n}, and it suffices to prove \eqref{eq-betaphi-n}.
		
		By the definition of $\tilde{b}_n$, we have
		\begin{equation*}
			\tilde{b}_n=\frac{1}{1-\delta_n}\mathbb{E}\left[\frac{X_1}{\sigma n^{1/\alpha}}\mathbf{1}_{\{|X_1|\leq \sigma n^{1/\alpha}\}}\right].
		\end{equation*}
	By \eqref{eq-tail-centered} and $\mathbb{E}[X_1]=0$, there exists $C>0$ such that, for all $R\geq 1$,
		\begin{align*}
        \left|\mathbb{E}\left[X_1\mathbf{1}_{\{|X_1|\leq R\}}\right]\right|=\left|\mathbb{E}\left[X_1\mathbf{1}_{\{|X_1|> R\}}\right]\right|\leq&\mathbb{E}\left[|X_1|\mathbf{1}_{\{|X_1|> R\}}\right]\\
            =&\int_{R}^{\infty}\mathbb{P}(|X_1|>r)\,\dd r+R\,\mathbb{P}(|X_1|>R)\leq C R^{1-\alpha}.
		\end{align*}
		Hence, 
		\begin{equation}\label{eq-dn}
			|\tilde{b}_n|= \frac{1}{1-\delta_n}\frac{1}{\sigma n^{1/\alpha}}\left|\mathbb{E}\left[X_1\mathbf{1}_{\{|X_1|\leq \sigma n^{1/\alpha}\}}\right]\right|\leq \frac{C}{n^{1/\alpha}}n^{\frac{1-\alpha}{\alpha}}=\frac{C}{n}.
		\end{equation}
	
		For any multi-index $\beta$,
		\begin{equation*}
			\partial^\beta \tilde{\phi}_n(\lambda)=\frac{1}{1-\delta_n}\int_{|x|\leq \sigma n^{1/\alpha}}\left(\mathrm{i}\frac{x}{\sigma n^{1/\alpha}}\right)^{\beta} e^{\mathrm{i}\langle \lambda, \frac{x}{\sigma n^{1/\alpha}}\rangle}p(x)\,\dd x.
		\end{equation*}
	It follows that
		\begin{equation*}
			\big|\partial^\beta \tilde{\phi}_n(\lambda)\big|\leq \frac{C}{1-\delta_n}n^{-|\beta|/\alpha}\mathbb{E}\left[|X_1|^{|\beta|}\mathbf{1}_{\{|X_1|\leq \sigma n^{1/\alpha}\}}\right].
		\end{equation*}
  For every $m>\alpha$, \eqref{eq-tail-centered} implies that there exists $C>0$ such that, for all $R\geq 1$,
		\begin{equation*}
	 \mathbb{E}\left[|X_1|^{m}\mathbf{1}_{\{|X_1|\leq R\}}\right]=m\int_{0}^{R}r^{m-1}\mathbb{P}(|X_1|>r)\,\dd r-R^m\mathbb{P}(|X_1|>R)\leq C R^{m-\alpha}.
		\end{equation*}
		Taking $m=|\beta|\geq 2$ and $R=\sigma n^{1/\alpha}$ yields
		\begin{equation}\label{eq:partialbeta-tildephi}
			\big|\partial^\beta \tilde{\phi}_n(\lambda)\big|\leq \frac{C}{1-\delta_n}n^{-|\beta|/\alpha}n^{\frac{|\beta|-\alpha}{\alpha}}\leq\frac{C}{n}.
		\end{equation}
		Now consider $\phi_n(\lambda)=e^{-\mathrm{i}\langle \lambda,\tilde{b}_n\rangle}\tilde{\phi}_n(\lambda)$. By the Leibniz rule, for any multi-index $\beta$ with $|\beta|\ge 2$,
		\begin{equation*}
			\partial^\beta \phi_n(\lambda)
			=\sum_{\beta'\le \beta}\binom{\beta}{\beta'}\,\partial^{\beta'}\big(e^{-\mathrm{i}\langle \lambda,\tilde{b}_n\rangle}\big)\,\partial^{\beta-\beta'}\tilde\phi_n(\lambda)
			=\sum_{\beta'\le \beta}\binom{\beta}{\beta'}\,(-\mathrm{i} \tilde{b}_n)^{\beta'}e^{-\mathrm{i}\langle \lambda,\tilde{b}_n\rangle}\,\partial^{\beta-\beta'}\tilde\phi_n(\lambda).
		\end{equation*}
		We bound each summand.

		If $|\beta-\beta'|\geq 2$, then \eqref{eq:partialbeta-tildephi} and \eqref{eq-dn} give
		\begin{equation*}
			\left|(-\mathrm{i} \tilde{b}_n)^{\beta'}e^{-\mathrm{i}\langle \lambda,\tilde{b}_n\rangle}\partial^{\beta-\beta'}\tilde\phi_n(\lambda)\right|
			\leq |\tilde{b}_n|^{|\beta'|}\frac{C}{n}\leq \frac{C}{n}.
		\end{equation*}
		
		If $|\beta-\beta'|=1$, then
		\begin{equation*}
			\left|\partial^{\beta-\beta'}\tilde\phi_n(\lambda)\right|
			\leq \frac{C \mathbb{E}[|X_1|]}{n^{1/\alpha}}\leq C n^{-1/\alpha}.
		\end{equation*}
		Since $|\beta|\geq2$, we have $|\beta'|\geq1$, and \eqref{eq-dn} gives $|\tilde{b}_n|^{|\beta'|}\leq C n^{-1}$. Thus
		\begin{equation*}
			\left|(-\mathrm{i} \tilde{b}_n)^{\beta'}e^{-\mathrm{i}\langle \lambda,\tilde{b}_n\rangle}\partial^{\beta-\beta'}\tilde\phi_n(\lambda)\right|
			\leq C n^{-1}C n^{-1/\alpha}\leq \frac{C}{n}.
		\end{equation*}
		
		If $|\beta-\beta'|=0$, then
		\begin{equation*}
			\left|(-\mathrm{i} \tilde{b}_n)^{\beta'}e^{-\mathrm{i}\langle \lambda,\tilde{b}_n\rangle}\partial^{\beta-\beta'}\tilde\phi_n(\lambda)\right|
			\leq\left|\tilde{b}_n\right|^{|\beta|}\leq \frac{C}{n}.
		\end{equation*}
		
The number of terms and the binomial coefficients depend only on $\beta$. Combining the three cases proves \eqref{eq-betaphi-n}.
\end{proof}

\begin{lemma}\label{lem-A.3}
	Let $\eta \in(0,1)$ be fixed. Then there exists a constant $C$ depending on $\eta$ such that, for all sufficiently large $n$ and all $\eta n\leq k\leq n$,
	\begin{align}\label{eq-A-3-1}
		\int_{\mathbb{R}^d}(1+|\lambda|)\left|\phi_n(\lambda)\right|^k\,\dd \lambda \leq C.
	\end{align}
   For every multi-index $\beta$ with $|\beta|\geq 1$, there exists a constant $C_\beta$ depending on $\beta$ and $\eta$ such that, for all sufficiently large $n$ and all $\eta n\leq k\leq n$,
    \begin{align}\label{eq-A-3-2}
		\int_{\mathbb{R}^d}(1+|\lambda|^2)\left|\partial^\beta (\phi_n(\lambda)^k)\right|^2\,\dd \lambda  \leq C_\beta. 
	\end{align}
\end{lemma}
\begin{proof}
	 {(Proof of \eqref{eq-A-3-1}.)} Let $\varepsilon$ be as in Lemma \ref{lem-A.1}. By Lemma \ref{lem-A.1},
	\begin{equation*}
		\int_{|\lambda|\leq \varepsilon n^{1/\alpha}}(1+|\lambda|)\left|\phi_n(\lambda)\right|^k\,\dd \lambda \leq  \int_{|\lambda|\leq \varepsilon n^{1/\alpha}}(1+|\lambda|)C \mathrm{e}^{-c|\lambda|^\alpha}\,\dd \lambda\leq \int_{\mathbb{R}^d}(1+|\lambda|)C \mathrm{e}^{-c|\lambda|^\alpha}\,\dd \lambda\leq C.
	\end{equation*}
	For $|\lambda|> \varepsilon n^{1/\alpha}$, 
	\begin{align*}
	\int_{|\lambda|> \varepsilon n^{1/\alpha}}(1+|\lambda|)\left|\phi_n(\lambda)\right|^k\,\dd \lambda &=\int_{|\lambda|> \varepsilon n^{1/\alpha}}(1+|\lambda|)\left|\tilde\phi_n(\lambda)\right|^k\,\dd \lambda \\&= n^{d/\alpha}\int_{|\lambda|> \varepsilon}(1+n^{1/\alpha}|\lambda|)\left|\tilde\phi_n(n^{1/\alpha}\lambda)\right|^k\,\dd \lambda\\&\leq n^{d/\alpha}\sup_{|\lambda|>\varepsilon}\left|\tilde\phi_n(n^{1/\alpha}\lambda)\right|^{k-(d+2)}\int_{|\lambda|> \varepsilon }(1+n^{1/\alpha}|\lambda|)\left|\tilde\phi_n(n^{1/\alpha}\lambda)\right|^{d+2}\,\dd \lambda.
	\end{align*}
	 {Since $X_1$ has a density, its characteristic function $\tilde\phi$ satisfies $|\tilde\phi(\lambda)|<1$ for $\lambda\ne0$ and $\lim_{|\lambda|\to\infty}\tilde\phi(\lambda)=0$ by the Riemann--Lebesgue lemma. Since $\tilde\phi$ is continuous,} there exists $\kappa\in (0,1)$ such that
$|\tilde\phi(\lambda/\sigma)|\leq \kappa$ for all $|\lambda|>\varepsilon$. Therefore,
		\begin{equation*}
\sup_{|\lambda|>\varepsilon}\left|\tilde\phi_n(n^{1/\alpha}\lambda)\right|=\frac{1}{1-\delta_n}\sup_{|\lambda|>\varepsilon}\left|\int_{|x|\leq \sigma n^{1/\alpha}}\rm{e}^{\rm{i}\langle\lambda,x/\sigma\rangle}p(x)\,\dd x\right|\leq\frac{\kappa+ \delta_n}{1-\delta_n}.
	\end{equation*}
Since $\lim_{n\to\infty}\delta_n=0$, the right-hand side is at most $\bar\kappa:=(1+\kappa)/2<1$ for all sufficiently large $n$.
	For $k\geq \eta n$, we then have
	\begin{equation*}
		n^{\frac{d+1}{\alpha}}\sup_{|\lambda|>\varepsilon}\left|\tilde\phi_n(n^{1/\alpha}\lambda)\right|^{k-(d+2)}\leq  n^{\frac{d+1}{\alpha}} \bar\kappa^{\eta n-d-2} \leq C<\infty.
	\end{equation*} 
It remains to bound the last integral. Recall that $\|\nabla p\|_{L^1}<\infty$. To estimate the total variation of $\tilde p_n$, define $g_n(x) := \sigma^{d} n^{d/\alpha} p(\sigma n^{1/\alpha} x)$, so that $\tilde{p}_n = \frac{1}{1-\delta_n}\, g_n \mathbf{1}_{\{|x| \leq 1\}}$.
By the product rule for functions of bounded variation (see, e.g., \cite[Section 3]{AFP00}),
\begin{equation*}
	\|g_n \mathbf{1}_{\{|x| \leq 1\}}\|_{\mathrm{TV}} \leq \int_{|x| < 1} |\nabla g_n(x)| \,\dd x + \int_{|x|=1} |g_n(x)| \,\dd S(x),
\end{equation*}
where $\dd S$ is the surface measure and $g_n$ is understood as its trace on the sphere.
A change of variables shows that the first term is at most $\sigma n^{1/\alpha} \|\nabla p\|_{L^1}$.  {For the second term, put $R:=\sigma n^{1/\alpha}$. The divergence theorem on $\{|y|>R\}$, applied to the vector field $y\mapsto p(y)\,y/|y|$, yields
\begin{align*}
	\int_{|x|=1} g_n(x) \,\dd S(x) &= R \int_{|y|=R} p(y) \,\dd S(y)
	=-R\int_{|y|>R}\Bigl(\Bigl\langle\nabla p(y),\frac{y}{|y|}\Bigr\rangle+\frac{d-1}{|y|}\,p(y)\Bigr)\dd y\\
	&\leq \sigma n^{1/\alpha}\, \|\nabla p\|_{L^1} .
\end{align*}}
Consequently, we arrive at the following bound for $\|\tilde p_n\|_{\mathrm{TV}}$:
\begin{equation}\label{pn-TV}
	\|\tilde p_n\|_{\mathrm{TV}} \leq \frac{C}{1-\delta_n} n^{1/\alpha}.
\end{equation}
Let $j\in\{1,\ldots,d\}$ with $\lambda_j\neq0$. Since
$\frac{\partial}{\partial x_{j}}e^{{\rm i}\langle\lambda,x\rangle}={\rm i}\lambda_{j}e^{{\rm i}\langle\lambda,x\rangle}$, the definition of $\|\tilde p_n\|_{\rm{TV}}$ gives
\begin{align*}
\left|\tilde\phi_n(\lambda)\right|=\left|\frac{1}{{\rm i}\lambda_{j}}\int_{\mathbb{R}^d}\frac{\partial}{\partial x_{j}}e^{{\rm i}\langle\lambda,x\rangle}\tilde p_n(x)\,\dd x\right|\leq\frac{\|\tilde p_n\|_{\rm{TV}}}{|\lambda_{j}|}.
\end{align*}
Choosing $j$ such that $|\lambda_{j}|\geq|\lambda|/\sqrt{d}$, we get
$|\tilde\phi_n(\lambda)|\leq \sqrt{d}\,\|\tilde p_n\|_{\rm{TV}}/|\lambda|$ for $\lambda\ne0$.
Together with \eqref{eq:delta-n} and \eqref{pn-TV}, this gives $|\tilde\phi_n(n^{1/\alpha}\lambda)|\le C/|\lambda|$, and hence
\begin{equation}\label{eq-outer-0}
\int_{|\lambda|> \varepsilon }\left|\tilde\phi_n(n^{1/\alpha}\lambda)\right|^{d+2}\,\dd \lambda
\leq C \int_{|\lambda|> \varepsilon }|\lambda|^{-d-2}\,\dd \lambda \leq C,
\end{equation}
and similarly,
\begin{equation}\label{eq-outer-1}
\int_{|\lambda|> \varepsilon }|\lambda|\left|\tilde\phi_n(n^{1/\alpha}\lambda)\right|^{d+2}\,\dd \lambda
\leq C \int_{|\lambda|> \varepsilon }|\lambda|^{-d-1}\,\dd \lambda \leq C.
\end{equation}
	Combining the estimates on the two regions proves \eqref{eq-A-3-1}.

 {(Proof of \eqref{eq-A-3-2} for $|\beta|=1$.)} By the chain rule,
\begin{equation*}
	\partial^\beta \big(\phi_n(\lambda)^k\big)=k\phi_n(\lambda)^{k-1}\partial^\beta \phi_n(\lambda).
\end{equation*}
Using Lemma \ref{lem-A.2}, we have $|\partial^\beta \phi_n(\lambda)|\leq C n^{-1}|\lambda|$. Hence,
\begin{equation*}
	\int_{\mathbb{R}^d}(1+|\lambda|^2)\left|\partial^\beta \big(\phi_n(\lambda)^k\big)\right|^2 \,\dd \lambda
	\leq \frac{C k^2}{n^2}\int_{\mathbb{R}^d}(1+|\lambda|^2)|\lambda|^2|\phi_n(\lambda)|^{2(k-1)} \,\dd \lambda.
\end{equation*}
 {For large $n$, we have $k-1\ge\eta n/2$. By Lemma \ref{lem-A.1} with $\eta/2$ in place of $\eta$,} $|\phi_n(\lambda)|^{2(k-1)}\leq C \mathrm{e}^{-c|\lambda|^\alpha}$ for $|\lambda|\leq \varepsilon n^{1/\alpha}$, so
\begin{equation*}
	\int_{|\lambda|\leq \varepsilon n^{1/\alpha}}(1+|\lambda|^2)|\lambda|^2\,|\phi_n(\lambda)|^{2(k-1)} \,\dd \lambda
	\leq C\int_{\mathbb{R}^d}(1+|\lambda|^2)|\lambda|^2 \mathrm{e}^{-c|\lambda|^\alpha} \,\dd \lambda \leq C.
\end{equation*}
For $|\lambda| > \varepsilon n^{1/\alpha}$, we change variables $\lambda\mapsto n^{1/\alpha}\lambda$, bound $|\tilde\phi_n(n^{1/\alpha}\lambda)|^{2(k-1)-(d+5)}$ by $\bar\kappa^{2(k-1)-(d+5)}$, and bound the remaining factor $|\tilde\phi_n(n^{1/\alpha}\lambda)|^{d+5}$ by $C|\lambda|^{-d-5}$, as in the proof of \eqref{eq-outer-0}. This gives
\begin{equation*}
	\int_{|\lambda| > \varepsilon n^{1/\alpha}} (1+|\lambda|^2) |\lambda|^2 \, |\phi_n(\lambda)|^{2(k-1)} \, \mathrm{d}\lambda
	\leq C,
\end{equation*}
because $\bar\kappa^{2(k-1)-(d+5)}$ decays exponentially in $n$. Combining the two parts yields \eqref{eq-A-3-2} for $|\beta| = 1$.

 {(Proof of \eqref{eq-A-3-2} for $|\beta|\ge2$.)} Fix $\beta$ and take $n$ so large that $2\eta n\geqslant d+4|\beta|+3$. By the Fa\`a di Bruno formula, for every $\lambda\in\mathbb{R}^d$,
\begin{equation*}
	\partial^\beta\big(\phi_n(\lambda)^k\big)
	=\sum_{\ell=1}^{|\beta|} (k)_{\ell}\phi_n(\lambda)^{k-\ell}
	\sum_{\substack{\beta^{(1)}+\cdots+\beta^{(\ell)}=\beta\\ |\beta^{(j)}|\geq 1}}
	C_\beta(\beta^{(1)},\dots,\beta^{(\ell)})\prod_{j=1}^{\ell}\partial^{\beta^{(j)}}\phi_n(\lambda),
\end{equation*}
where $(k)_{\ell}:=k(k-1)\cdots(k-\ell+1)\le k^\ell$, the inner sum runs over finitely many tuples of multi-indices, and the constants $C_\beta(\beta^{(1)},\dots,\beta^{(\ell)})$ depend only on $\beta$ and on the tuple.

By Lemma \ref{lem-A.2}, if $|\beta^{(j)}| = 1$, then $|\partial^{\beta^{(j)}} \phi_n(\lambda)| \leq C n^{-1} |\lambda|$, while if $|\beta^{(j)}| \geq 2$, then $|\partial^{\beta^{(j)}} \phi_n(\lambda)| \leq C n^{-1}$. Since $\ell\le|\beta|$, we obtain
\begin{equation*}
	\left|\partial^\beta \big( \phi_n(\lambda)^k \big) \right|
	\leq \sum_{\ell=1}^{|\beta|} C_\beta \left( \frac{k}{n} \right)^{\ell} (1 + |\lambda|)^{|\beta|} |\phi_n(\lambda)|^{k - \ell}.
\end{equation*}
Hence, using the inequality $(\sum_\ell a_\ell)^2 \leq C_\beta \sum_\ell a_\ell^2$, we obtain
\begin{equation*}
	(1 + |\lambda|^2) \left| \partial^\beta \big( \phi_n(\lambda)^k \big) \right|^2
	\leq \sum_{\ell=1}^{|\beta|} C_\beta \left( \frac{k}{n} \right)^{2\ell} (1 + |\lambda|^2)(1 + |\lambda|)^{2|\beta|} |\phi_n(\lambda)|^{2(k - \ell)}.
\end{equation*}
For  $|\lambda|\leq \varepsilon n^{1/\alpha}$, Lemma \ref{lem-A.1} with $\eta/2$ in place of $\eta$ yields $|\phi_n(\lambda)|^{2(k-\ell)}\leq C \mathrm{e}^{-c|\lambda|^\alpha}$. Hence
\begin{equation*}
	\int_{|\lambda|\leq \varepsilon n^{1/\alpha}}(1+|\lambda|^2)\left|\partial^\beta\big(\phi_n(\lambda)^k\big)\right|^2\, \dd \lambda
	\leq \sum_{\ell=1}^{|\beta|} C_\beta \left(\frac{k}{n}\right)^{2\ell}
	\int_{\mathbb{R}^d}(1+|\lambda|^2)(1+|\lambda|)^{2|\beta|}\mathrm{e}^{-c|\lambda|^\alpha}\,\dd \lambda
	\leq C.
\end{equation*}
For $|\lambda| > \varepsilon n^{1/\alpha}$, we change variables $\lambda\mapsto n^{1/\alpha}\lambda$ and bound a power of $|\tilde\phi_n(n^{1/\alpha}\lambda)|$ by its supremum over $\{|\lambda|>\varepsilon\}$, as in the proof of \eqref{eq-A-3-1}:
\begin{align*}
	&\int_{|\lambda| > \varepsilon n^{1/\alpha}} (1 + |\lambda|^2)(1 + |\lambda|)^{2|\beta|} |\phi_n(\lambda)|^{2(k - \ell)} \, \mathrm{d}\lambda \\
&= \int_{|\lambda| > \varepsilon n^{1/\alpha}} (1 + |\lambda|^2)(1 + |\lambda|)^{2|\beta|} |\tilde{\phi}_n(\lambda)|^{2(k - \ell)} \, \mathrm{d}\lambda \\
&= n^{d/\alpha} \int_{|\lambda| > \varepsilon} \bigl(1 + n^{2/\alpha}|\lambda|^2\bigr) \bigl(1 + n^{1/\alpha}|\lambda|\bigr)^{2|\beta|} \left| \tilde{\phi}_n(n^{1/\alpha}\lambda) \right|^{2k - 2\ell} \, \mathrm{d}\lambda \\
&\leq n^{d/\alpha} \sup_{|\lambda| > \varepsilon} \left| \tilde{\phi}_n(n^{1/\alpha}\lambda) \right|^{2k - 2\ell - (d + 2|\beta| + 3)} \\
&\qquad \times \int_{|\lambda| > \varepsilon} \bigl(1 + n^{2/\alpha}|\lambda|^2\bigr) \bigl(1 + n^{1/\alpha}|\lambda|\bigr)^{2|\beta|} \left| \tilde{\phi}_n(n^{1/\alpha}\lambda) \right|^{d + 2|\beta| + 3} \, \mathrm{d}\lambda.
\end{align*}
Since $|\tilde\phi_n(n^{1/\alpha}\lambda)|\le C/|\lambda|$ for $|\lambda|>\varepsilon$ (see the proof of \eqref{eq-outer-0}), we have
\begin{equation*}
	\int_{|\lambda| > \varepsilon} |\lambda|^{2 + 2|\beta|} \left| \tilde{\phi}_n(n^{1/\alpha}\lambda) \right|^{d + 2|\beta| + 3} \, \mathrm{d}\lambda \leq C.
\end{equation*}
Therefore,
\begin{equation*}
	\int_{|\lambda| > \varepsilon n^{1/\alpha}} (1 + |\lambda|^2)(1 + |\lambda|)^{2|\beta|} |\phi_n(\lambda)|^{2(k - \ell)} \, \mathrm{d}\lambda
	\leq C \, n^{\frac{d + 2 + 2|\beta|}{\alpha}} \, \bar\kappa^{2(k - \ell) - (d + 2|\beta| + 3)}.
\end{equation*}
Since $k\ge\eta n$ and $\bar\kappa<1$, the right-hand side is bounded uniformly in $n$ and $k$. Summing over $\ell = 1, \dots, |\beta|$ gives
\begin{equation*}
	\int_{|\lambda| > \varepsilon n^{1/\alpha}} (1 + |\lambda|^2) \left| \partial^\beta \big( \phi_n(\lambda)^k \big) \right|^2 \, \mathrm{d}\lambda \leq C.
\end{equation*}
Combining the bounds on the two regions yields \eqref{eq-A-3-2}.
\end{proof}

\begin{lemma}\label{lem-large-k}
	For every $\eta\in (0,1)$, there exists a constant $C$ depending on $\eta$ such that, for all sufficiently large $n$ and all $\eta n\leq k \leq n$,
	\begin{equation*}
		I\left(\tilde{p}_n^{k\ast} \ast \tilde{q}_n^{(n-k) \ast}\right) \leq C.
	\end{equation*}
\end{lemma}
\begin{proof}
Recall that $r_n(x)=\tilde p_n(x+\tilde{b}_n)$.
Then $r_n^{k\ast}(x)=\tilde p_n^{k\ast}(x+k\tilde{b}_n)$ for every $k\geq 1$.
By the translation invariance of the Fisher information and \eqref{eq-stam}, we have $I(\tilde{p}_n^{k\ast} \ast \tilde{q}_n^{(n-k) \ast})\le I(r_n^{k\ast})$. It therefore suffices to bound $I\left(r_n^{k\ast}\right)$ uniformly in $n$ and $k$.

 {(Total variation bound.) We first show that $\|r_n^{k\ast}\|_{\mathrm{TV}}\le C$ for all sufficiently large $n$ and all $\eta n\le k\le n$.}
For $j=1,\dots,d$, we have
\begin{equation*}
	\partial_j r_n^{k\ast}(x)
	=\frac{1}{(2\pi)^d}\int_{\mathbb{R}^d} \mathrm{e}^{-\mathrm{i}\langle\lambda, x\rangle}(-\mathrm{i}\lambda_j)\phi_n(\lambda)^k \,\dd \lambda.
\end{equation*}
It follows from \eqref{eq-A-3-1} that
\begin{equation}\label{eq-L2-in}
	\|\nabla r_n^{k\ast}\|_{L^\infty}
	\leq \frac{1}{(2\pi)^d}\int_{\mathbb{R}^d} |\lambda||\phi_n(\lambda)|^k \,\dd \lambda
	\leq C.
\end{equation}

Fix an integer $m\geq 1$. Multiplication by $|x|^{2m}$ in the physical space corresponds to applying $(-\Delta_\lambda)^m$ in the Fourier variable. Therefore,
\begin{equation*}
	|x|^{2m}\partial_j r_n^{k\ast}(x)
	=\frac{1}{(2\pi)^d}\int_{\mathbb{R}^d} \mathrm{e}^{-\mathrm{i}\langle\lambda, x\rangle}(-\Delta_\lambda)^m\big[-\mathrm{i}\lambda_j\phi_n(\lambda)^k\big] \,\dd \lambda.
\end{equation*}
The Plancherel theorem implies that
\begin{equation*}
	\big\||x|^{2m}\partial_j r_n^{k\ast}\big\|_{L^2(\mathbb{R}^d)}
=C \big\|(-\Delta_\lambda)^m\big[\lambda_j\phi_n(\lambda)^k\big]\big\|_{L^2(\mathbb{R}^d)}.
\end{equation*}
Expanding $(-\Delta_\lambda)^m$ and applying the product rule gives a finite linear combination of terms of the form
\begin{equation*}
\lambda^{\beta'}\partial^\beta\big(\phi_n(\lambda)^k\big)\qquad \text{with} \quad |\beta|\in\{2m,2m-1\},\quad |\beta'|\leq 1.
\end{equation*}
Hence
\begin{equation*}
	\big\|(-\Delta_\lambda)^m\big[\lambda_j\phi_n^k\big]\big\|_{L^2(\mathbb{R}^d)}
	\leq C_m \sum_{|\beta|\in\{2m,2m-1\}} \big\|(1+|\lambda|)\partial^\beta\big(\phi_n(\lambda)^k\big)\big\|_{L^2(\mathbb{R}^d)}.
\end{equation*}
By \eqref{eq-A-3-2},
\begin{equation*}
	\int_{\mathbb{R}^d} (1+|\lambda|^2)\big|\partial^\beta\big(\phi_n(\lambda)^k\big)\big|^2 \,\dd \lambda \leq C
	\qquad \text{for every } |\beta|\geq 1,
\end{equation*}
which implies
\begin{equation}\label{eq-L2-out}
	\big\||x|^{2m}\partial_j r_n^{k\ast}\big\|_{L^2(\mathbb{R}^d)} \leq C_m.
\end{equation}

We now consider $\|\partial_j r_n^{k\ast}\|_{L^1(\mathbb{R}^d)}$. On $\{|x|\leq 1\}$, it follows from \eqref{eq-L2-in} that
\begin{equation*}
	\int_{|x|\leq 1} |\partial_j r_n^{k\ast}(x)| \,\dd x
	\leq C \|\nabla r_n^{k\ast}\|_{L^\infty(\mathbb{R}^d)} \leq C.
\end{equation*}
On $\{|x| > 1\}$, we choose $m$ such that $4m > d$. Applying the Cauchy--Schwarz inequality together with \eqref{eq-L2-out}, we obtain
\begin{equation*}
	\int_{|x| > 1} |\partial_j r_n^{k\ast}(x)| \, \mathrm{d}x
	= \int_{|x| > 1} |x|^{-2m} \big| |x|^{2m} \partial_j r_n^{k\ast}(x) \big| \, \mathrm{d}x
	\leq \big\| |x|^{-2m} \big\|_{L^2(|x| > 1)} \big\| |x|^{2m} \partial_j r_n^{k\ast} \big\|_{L^2(\mathbb{R}^d)}
	\leq C.
\end{equation*}
Combining the estimates on the two regions yields
\begin{equation*}
	\| \partial_j r_n^{k\ast} \|_{L^1(\mathbb{R}^d)} \leq C,
\end{equation*}
with a constant $C$ independent of $n$ and $k$. 
Summing over $j=1,\ldots,d$, we obtain
\[
\|r_n^{k\ast}\|_{\mathrm{TV}}
=
\int_{\mathbb R^d}|\nabla r_n^{k\ast}(x)|\,\mathrm dx
\leqslant
\sum_{j=1}^d
\|\partial_j r_n^{k\ast}\|_{L^1}
\leqslant C.
\]
 {(Fisher information bound.)} Let $s:=\lfloor k/3\rfloor$ be the integer part of $k/3$. For sufficiently large $n$, we have $s\geqslant\eta n/4$ and $k-2s\geqslant\eta n/4$. Applying the total variation bound with $\eta/4$ in place of $\eta$ gives
\[
\|r_n^{s\ast}\|_{\mathrm{TV}}
+
\|r_n^{(k-2s)\ast}\|_{\mathrm{TV}}
\leqslant C.
\]
Consequently, \eqref{eq-convolution-FI-d} yields
\[
I(r_n^{k\ast})=
I\left(
r_n^{s\ast}*r_n^{s\ast}*r_n^{(k-2s)\ast}
\right)\leqslant
C\left(
\|r_n^{s\ast}\|_{\mathrm{TV}}^2
\|r_n^{(k-2s)\ast}\|_{\mathrm{TV}}
\right)^{2/3}
\leqslant C. \qedhere
\]
\end{proof}

\begin{lemma}\label{lem-small-k}
There exists a constant $C>0$ such that, for all $n\ge n_*$ and all integers $0\le k \leq n-3$,
\begin{equation*}
I\left(\tilde{p}_n^{k\ast}\ast\tilde{q}_n^{(n-k)\ast}\right) \leq C\left(n^{1+\frac{1}{\alpha}}\right)^2.
\end{equation*}
\end{lemma}
\begin{proof}
By \eqref{eq-stam}, $I\left(\tilde{p}_n^{k\ast}\ast \tilde{q}_n^{(n-k)\ast}\right) \leq I\left(\tilde{q}_n^{(n-k) \ast}\right)$. Let $s:=\lfloor(n-k)/3\rfloor\ge1$. By \eqref{eq-convolution-FI-d},
\begin{equation*}
I\left(\tilde{q}_n^{(n-k)\ast}\right) \leq C\left(\left\|\tilde{q}_n^{s \ast}\right\|_{\mathrm{TV}}^2\left\|\tilde{q}_n^{(n-k-2s)\ast}\right\|_{\mathrm{TV}}\right)^{2/3} .
\end{equation*}
Since $\tilde q_n$ is a probability density, $\left\|\tilde{q}_n^{j \ast}\right\|_{\mathrm{TV}} \leq \left\|\tilde{q}_n\right\|_{\mathrm{TV}}$ for every $j\geq 1$. Hence
$
I\left(\tilde{q}_n^{(n-k) \ast}\right) \leq C\left\|\tilde{q}_n\right\|_{\mathrm{TV}}^2 .
$
Recall that $g_n(x):=\sigma^{d}n^{d/\alpha}p(\sigma n^{1/\alpha} x)$. Then $\tilde{q}_n(x)=\frac{1}{\delta_n}g_n(x)\mathbf 1_{\{|x|> 1\}}$. 
As in the proof of \eqref{pn-TV},
	\begin{equation*}
	\|\tilde q_n\|_{\mathrm{TV}}
	=\frac{1}{\delta_n}\|g_n\mathbf 1_{\{|x|> 1\}}\|_{\mathrm{TV}}
	\leq \frac{C}{\delta_n}n^{1/\alpha}.
\end{equation*}
Therefore, using \eqref{eq:delta-n}, we conclude that \begin{equation*}
	I\left(\tilde{q}_n^{(n-k)\ast}\right) \leq C\left\|\tilde{q}_n\right\|_{\mathrm{TV}}^2  \leq C\left(n^{1+\frac{1}{\alpha}}\right)^2. \qedhere
\end{equation*}
\end{proof}
\begin{proof}[Proof of Lemma \ref{lem-bdd-FI-d}]
 {Given Lemmas \ref{lem-large-k} and \ref{lem-small-k}, the argument is the same as in the one-dimensional proof of \cite[Lemma 8.1]{BCG14-2}. In addition, we treat a general $n_0$ by means of \eqref{eq-stam}, whereas the proof in \cite{BCG14-2} is written for $n_0=1$.}

 {(Finiteness of $I(S_3)$.) By \eqref{eq-convolution-FI-d} and the scaling property,
\[
I(S_3)
=
\sigma^2 3^{2/\alpha}I(X_1+X_2+X_3)
\leqslant
C\sigma^2 3^{2/\alpha}\|p\|_{\mathrm{TV}}^2
<\infty .
\]}

 {(Uniform bound.)} Fix $\eta\in(0,1)$. As explained at the beginning of this appendix, it suffices to bound $I(S_n)=I(f_n)$ for all sufficiently large $n$. Let $n$ be so large that $\eta n \leq n-3$ and that Lemma \ref{lem-large-k} applies. The functional $I$ is convex. Hence \eqref{eq-expansion-fn}, Lemma \ref{lem-small-k} for $k<\eta n$, Lemma \ref{lem-large-k} for $k\ge\eta n$, and \eqref{eq:delta-n} give
\begin{equation*}
\begin{aligned}
I\bigl(f_n\bigr) 
&\leq C \bigl(n^{1+1/\alpha}\bigr)^2 \sum_{0 \leq k < \eta n} \binom{n}{k} \bigl(1-\delta_n\bigr)^k \delta_n^{\,n-k} 
+ C \sum_{\eta n \leq k \leq n} \binom{n}{k} \bigl(1-\delta_n\bigr)^k \delta_n^{\,n-k} \\
&\leq C \bigl(n^{1+1/\alpha}\bigr)^2 \, 2^n \delta_n^{(1-\eta) n} + C 
\leq C \bigl(n^{1+1/\alpha}\bigr)^2 \, 2^n \Bigl(\frac{c_2}{n}\Bigr)^{(1-\eta) n} + C.
\end{aligned}
\end{equation*}
The right-hand side is bounded in $n$.
\end{proof}

\section{Proof of the entropy--cost inequality}\label{AppB}
\setcounter{equation}{0} 
\renewcommand{\theequation}{B.\arabic{equation}}
We derive Lemma \ref{Talag} from the log-Harnack inequality \eqref{eq-log-Harnack-stable}.

\begin{proof}[Proof of Lemma \ref{Talag}]
 {Suppose that $\nu$ satisfies \textbf{Assumption} \ref{spec}, so that \eqref{eq-log-Harnack-stable} holds, and recall that $\mu=S_\alpha(\nu)$ is invariant for $(P_t)_{t\ge0}$. Fix $t>0$ and a probability measure $\mu_0$ on $\mathbb{R}^d$ with $W_2(\mu_0,\mu)<\infty$; otherwise there is nothing to prove. Write $\mu_t:=\mathcal{L}(Y_t^{\mu_0})$, so that $\mu_t(h)=\mu_0(P_th)$ for every $h\in\mathscr{B}_b(\mathbb{R}^d)$.

Let $f\in\mathscr{B}_b(\mathbb{R}^d)$ with $\inf_{x\in\mathbb{R}^d}f(x)>0$, and let $\pi \in \mathcal{C}(\mu_0, \mu)$. Integrating \eqref{eq-log-Harnack-stable} with respect to $\pi(\mathrm{d}x,\mathrm{d}y)$ gives
\begin{equation*}
    \mu_0\bigl(P_t \log f\bigr)
    \leqslant \mu\bigl(\log P_t f\bigr)
    + \frac{C}{(\min\{t,1\})^{2/\alpha}} \int_{\mathbb{R}^d \times \mathbb{R}^d} |x-y|^2 \, \pi(\mathrm{d}x,\mathrm{d}y).
\end{equation*}
The left-hand side equals $\mu_t(\log f)$. By the Jensen inequality and the invariance of $\mu$,
$\mu\bigl(\log P_tf\bigr)\leq \log\mu(P_tf)=\log\mu(f)$.
Taking the infimum over $\pi$, we obtain
\begin{equation}\label{eq-DV-bound}
    \mu_t(\log f)-\log\mu(f) \leqslant \frac{C}{(\min\{t,1\})^{2/\alpha}} \, W_2(\mu_0, \mu)^2.
\end{equation}
By the Donsker--Varadhan variational formula \cite[Lemma 6.2.13]{DZ98},
\[
\Ent(\mu_t\mid\mu)=\sup\bigl\{\mu_t(\phi)-\log\mu(e^{\phi}):\ \phi\in\mathscr{B}_b(\mathbb{R}^d)\bigr\}.
\]
Applying \eqref{eq-DV-bound} to $f=e^{\phi}$ and taking the supremum over $\phi$ proves \eqref{eq-inverse-Talagrand}.}
\end{proof}

\begin{remark}\label{rem-approx}
 {The proof in \cite{RW10} first treats densities $g$ that are bounded and bounded away from zero and then approximates a general density. Such an approximation is delicate here: $\mu$ has an infinite second moment, and truncating and renormalizing $g$ changes the tail constant of $g\mu$, which can make the Wasserstein-2 distance to $\mu$ infinite. The variational argument above avoids this approximation.}
\end{remark}

\section*{Acknowledgements}

Peng Chen's research was supported by the National Natural Science Foundation of China
(12301176) and the International (Regional) Cooperation and Exchange Program of NSFC
under NSFC-RS Joint Program (W2521122).

\end{document}